# Coplanar-Twist-Induced Topological Transitions in the Radiation Field around a Bound State in the Continuum

*Shuangteng Lei, Li Yu[*], Tianxin Li[*], and Wei Lu[*]*

S. Lei, L. Yu, T. Li, W. Lu
State Key Laboratory of Infrared Physics, Shanghai Institute of Technical Physics, Chinese Academy of Sciences, Shanghai 200083, China
E-mail: yuli@mail.sitp.ac.cn (L. Yu), txli@mail.sitp.ac.cn (T. Li), luwei@mail.sitp.ac.cn (W. Lu)

S. Lei, L. Yu, T. Li, W. Lu
University of Chinese Academy of Sciences, Beijing 100049, China

W. Lu
School of Physical Science and Technology, ShanghaiTech University, Shanghai 201210, China

[*] These authors contributed equally as corresponding authors.

## Abstract

Around a symmetry-protected bound state in the continuum (BIC), how loss anisotropy governs rapid polarization rotation and singularity motion remains unclear. Here, coplanar twisting of concentric silicon split rings reshapes the radiation field of a single collective resonant mode while preserving its $\Gamma$-point BIC. Combining single-mode temporal coupled-mode theory with full-wave simulations, we decompose this complex field into circular polarization components to connect directional loss with major-axis rotation. Twisting rotates the weak-leakage direction, concentrates polarization rotation near low-loss azimuths, and shifts off-$\Gamma$ high-$Q$ peaks outward. As circular polarization singularities (C points) cross a fixed loop around $\Gamma$, the polarization winding number evolves from $+1$ through $0$ to $-1$. We also predict and verify two oppositely handed $+1/2$ C points near an off-$\Gamma$ high-$Q$ peak. With arc-length asymmetry, twisting tunes normal-incidence linewidth and polarization selectivity for spatial filtering and joint wavelength–azimuth retrieval. Single-mode complex radiative coupling thus unites loss anisotropy, polarization topology, and driven channel control.

# 1. Introduction

High-index all-dielectric nanostructures support low-loss electromagnetic resonances with geometric tunability,[1,2] and extended modes in periodic dielectric metasurfaces shape both spectral and angular responses.[3,4,5] When material absorption is low, radiation leakage becomes an important factor limiting the resonant lifetime, and coupling between resonant modes and the external radiation continuum gives open optical systems their non-Hermitian character.[6] Bound states in the continuum (BICs) are special eigenstates whose radiative coupling vanishes completely; although their frequencies lie within the radiation continuum, they possess theoretically infinite radiative quality factors ($Q$ factors).[7,8] The far-field polarization around a BIC can form a polarization vortex in momentum space carrying a quantized topological charge.[9] Because the radiation zero and the surrounding polarization vortex belong to the same eigenmode, BICs provide a natural setting for studying how radiative loss and far-field polarization evolve together.

Recent studies on BICs have moved from realizing dark eigenstates to controlling their radiative loss, far-field polarization, and topological charge.[10,11,12] In coupled multi-element systems, relative orientation and spatial separation tune modal coupling and radiative interference.[13,14] Qin et al. used interlayer twisting to tune the polarization state around a BIC while leaving its topological charge unchanged,[15] whereas Wang et al. used interlayer destructive interference to induce topological charge transitions[16] and modify the loss scaling of a BIC. Interlayer degrees of freedom have also been applied to control multichannel radiation[13] and the distribution of polarization singularities.[17,18] However, interlayer coupling requires an additional out-of-plane degree of freedom and precise layer-to-layer alignment. Coplanar coupled geometries avoid this layer-to-layer alignment. For instance, varying the ring widths of concentric split-ring resonators allows branch selection of Friedrich–Wintgen BICs.[19] More recently, Chen et al. rotated coplanar metallic double rings relative to each other to tune the coupling between distinct resonant modes, merging an exceptional point (EP) with a BIC.[20] In those coplanar designs, however, tuning relies on width detuning or multimode coupling. Can relative twisting alone reshape the radiation field of a single collective resonant mode without breaking the symmetry that protects its BIC?

Topological transitions between BICs and circular polarization singularities have been investigated,[21,22,23,24] and Li et al. further used structural shear deformation to drive the polarization winding number around an isolated BIC from $-1$ through $0$ to $+1$.[25] However, tuning radiative loss and polarization winding separately does not explain their joint evolution. Non-Hermitian perturbation theory[26] connects the asymptotic scaling of $Q$ near a BIC to the far-field polarization, but $Q$ scaling alone does not specify where the polarization major axis rotates most rapidly or how finite-amplitude loss minima relate to circular polarization singularities (C points). In particular, can strongly suppressed radiation leakage and rapid polarization rotation occur in the same momentum-space sector? The scalar $Q$ factor omits interchannel relative phase, and a loop winding number does not locate individual singularities. Resolving their joint evolution therefore requires tracking the two circular polarization components and their zeros along a single continuous mode branch while preserving its $\Gamma$-point BIC.

Here, we apply coplanar twisting to a single collective resonant mode within one dielectric layer, separating $\Gamma$-point BIC symmetry protection from control of the surrounding radiation field. Unlike schemes based on interlayer radiative interference or multimode coupling, relative twisting of coplanar dielectric elements directly tunes the complex coupling of their shared collective mode to the external radiation continuum. Specifically, we construct an all-dielectric metasurface whose unit cell comprises two coplanar concentric silicon split rings (double concentric split rings, DCSR). When the two arcs of each ring have equal length, the structure preserves in-plane two-fold rotational symmetry at any twist angle. The target mode therefore remains a symmetry-protected BIC at the $\Gamma$ point while the coherent superposition of radiation from the inner and outer rings varies strongly with twist.

Combining non-Hermitian single-mode temporal coupled-mode theory (TCMT)[27,28] with full-wave simulations, we construct a two-dimensional effective radiation field and decompose its upper far-field response into two circular polarization components. Near $\Gamma$, directional radiative loss depends on the sum of the two component intensities, whereas the local angular rate of the polarization major axis depends on the difference between their phase rotation rates. Suppressing a component's amplitude along a given azimuth can therefore accelerate its phase variation, although the two phase-rate contributions may partially cancel. As the inner ring rotates, the first-order radiative response turns the weak-leakage direction continuously and concentrates polarization rotation around the weak-leakage sector near $60°$, while interference with higher-order radiation terms drives off-$\Gamma$ high-$Q$ peaks outward. As zeros of the two circular polarization components successively cross a fixed loop around $\Gamma$, the polarization winding number evolves from $+1$ through $0$ to $-1$ while the $\Gamma$-point BIC persists. Refined full-wave simulations at $60°$ confirm the zero-winding intermediate state and the accompanying redistribution of topological charge. Near an off-$\Gamma$ high-$Q$ peak, we further predict and verify two oppositely handed C points of identical topological index $+1/2$, showing that finite-amplitude loss minima and single-component C-point zeros arise from distinct amplitude conditions of the same complex radiation field.

Introducing arc-length asymmetry further converts the $\Gamma$-point BIC into a quasi-BIC (qBIC) that can be excited by external illumination.[29,30] At fixed arc-length asymmetry, coplanar twisting tunes both the linewidth and the polarization selectivity of the normal-incidence resonance, which we apply in numerical demonstrations of polarization-selective spatial filtering and joint wavelength–azimuth retrieval. Together, these results unify near- and off-$\Gamma$ radiative loss, momentum-space polarization topology, and externally driven channel control through the complex radiative coupling of a single collective mode.

# 2. Results

## 2.1. BIC in Coplanar Double Rings and Unified Radiation-Field Model

The unit cell of the DCSR metasurface consists of two concentric silicon split rings lying in the same plane, each comprising two opposing circular arcs (Figure 1a). An asymmetry angle $\theta$ lengthens one arc of each ring while shortening the opposite arc by the same amount (inset of Figure 1b). The twist angle $\varphi$ defines the rotation of the inner ring relative to the aligned-gap configuration (inset of Figure 1c). When the two arcs have equal length ($\theta = 0$), rotating the inner ring preserves the in-plane two-fold rotational symmetry of the structure. Under a two-fold rotation, the target $\Gamma$-point mode is even, whereas the tangential electric fields of the normal-incidence zeroth-order radiation channels are odd; the two therefore cannot couple. Consequently, the mode remains a symmetry-protected BIC at the $\Gamma$ point for any twist angle. Away from the $\Gamma$ point, the mode can radiate into the continuum. Relative twisting modifies the spatial distribution of polarization currents in the inner and outer rings as well as the coherent superposition of their radiated fields. These changes tune modal coupling to the open channels (Supplementary Information S1).

We describe modal decay and channel-resolved radiation using non-Hermitian single-mode temporal coupled-mode theory (TCMT). With the modal amplitude $a$ normalized such that $|a|^2$ represents the stored modal energy, the free-decay dynamics and complex eigenfrequency of the mode are

$$\frac{\mathrm{d}a}{\mathrm{d}t} = -(\mathrm{i}\omega_0 + \gamma)a, \quad \widetilde{\omega} = \omega_0 - \mathrm{i}\gamma \tag{1}$$

where $\omega_0$ is the resonant angular frequency and $\gamma$ is the total amplitude decay rate. Each side of the structure (upper and lower) supports two power-normalized orthogonal polarization channels. Collecting the coupling coefficients into a complex outgoing coupling vector $\mathbf{d}$, we denote its upper and lower components by $\mathbf{d}_\uparrow$ and $\mathbf{d}_\downarrow$, respectively. For the in-plane wavevector $\mathbf{k}_\parallel$ and lattice period $p$, the normalized wavevector is $\boldsymbol{\kappa} = p\mathbf{k}_\parallel/(2\pi)$. For the equal-arc structure, the outgoing amplitude vanishes at the $\Gamma$ point. At a fixed twist angle, the outgoing coupling vector can be expanded to first order around $\Gamma$ as

$$\mathbf{d}(\theta, \varphi, \boldsymbol{\kappa}) \simeq \theta\mathbf{u}(\varphi) + \kappa_x\mathbf{v}_x(\varphi) + \kappa_y\mathbf{v}_y(\varphi) \tag{2}$$

where $\mathbf{u}$ describes the first-order radiative response induced by arc-length asymmetry, and $\mathbf{v}_x$ and $\mathbf{v}_y$ describe the first-order radiative responses along the two in-plane wavevector directions away from $\Gamma$. All three coefficients are derivatives evaluated at the $\Gamma$ point of the equal-arc structure, with $\theta$ measured in radians. Radiation can be activated either by introducing arc-length asymmetry or by moving the wavevector of the equal-arc structure away from $\Gamma$. Relative twisting alters the complex amplitudes of these expansion coefficients and thus controls the radiative coupling in both regimes.

For unit stored modal energy, energy conservation requires that the radiative energy decay rate equal the sum of radiated powers into all open channels:

$$2\gamma_{\mathrm{r}} = \|\mathbf{d}_\uparrow\|^2 + \|\mathbf{d}_\downarrow\|^2, \quad Q = \frac{\omega_0}{2\gamma} \tag{3}$$

where $\gamma_{\mathrm{r}}$ is the radiative amplitude decay rate, and the total decay rate $\gamma$ includes both radiative and internal losses.[31] At normal incidence ($\boldsymbol{\kappa} = 0$), Equation (2) retains only the first-order term from arc-length asymmetry, so $\gamma_{\mathrm{r}} \propto \theta^2$ for small perturbations. As the arc-length difference increases, coupling to external light strengthens and the resonant transmission dip broadens (Figure 1b). When the arcs have equal length, the wavevector-dependent terms determine the radiation field, and relative twisting alters both the orientation and spatial distribution of high-$Q$ regions in momentum space (Figure 1c).

The imaginary part of the complex eigenfrequency quantifies the total modal decay but does not distinguish the amplitudes and phases of individual radiation channels. For a joint description of the modal $Q$ and the upper far-field polarization, we combine the total decay rate from full-wave simulations with the power-normalized complex amplitude of the upper outgoing field and define a dimensionless two-dimensional effective radiation field at calibration points where the upper outgoing field is nonzero:

$$\mathbf{g} = \sqrt{\frac{2\gamma}{\gamma_{\mathrm{s}}}} \frac{\mathbf{d}_{\uparrow}}{\|\mathbf{d}_{\uparrow}\|}, \quad 2\gamma = \gamma_{\mathrm{s}} \|\mathbf{g}\|^2 \tag{4}$$

where $\gamma_{\mathrm{s}} = 10^9\ \mathrm{s}^{-1}$ is a reference decay rate. This definition sets the magnitude of the effective field from the total decay rate and takes the amplitude ratio and relative phase of its two components from the actual upper outgoing field. For the equal-arc structure, under a smooth single-mode phase gauge compatible with in-plane two-fold rotational symmetry, the actual outgoing field is an odd function of the in-plane wavevector, whereas the resonant frequency is an even function. Accordingly, we fit the calibration data for each twist angle with odd-order and even-order polynomials in the wavevector to obtain continuous effective radiation fields and resonant frequencies, with the $\Gamma$ point set by the dark-state limit (Supplementary Information S2). Converting the effective field to the tangential electric-field components $E_x$ and $E_y$ in the laboratory frame gives the complex Stokes field:[32]

$$Z = |E_x|^2 - |E_y|^2 + 2\mathrm{i}\mathrm{Re}(E_x^* E_y), \quad \psi = \frac{\arg Z}{2} \tag{5}$$

where $\psi$ is the azimuthal orientation of the polarization ellipse major axis relative to the $x$ axis. Whenever $Z \neq 0$, this orientation has a period of 180°. Along a counterclockwise closed loop $\mathcal{C}$ in momentum space on which the complex Stokes field $Z$ never vanishes, the polarization winding number is[9]

$$q_{\mathcal{C}} = \frac{\Delta_{\mathcal{C}} \arg Z}{4\pi} \tag{6}$$

Decomposing the upper tangential electric field into two unnormalized circular polarization components, $c_{\pm} = E_x \pm \mathrm{i}E_y$, connects the rotation of the major axis directly to the complex radiation amplitudes. The complex Stokes field and polarization winding number then read:[33]

$$Z = c_+ c_-^*, \quad q_{\mathcal{C}} = \frac{w_+ - w_-}{2} \tag{7}$$

where $w_+$ and $w_-$ are the phase winding numbers of the two circular polarization components around the same loop. At points where one component vanishes while the other remains nonzero, the tangential polarization major axis is undefined; such singularities are C points. When a C point crosses the loop, the phase winding number of the corresponding circular component jumps and changes the polarization winding number of the loop. Throughout the remainder of this paper, polarization major axes and C points are evaluated in the laboratory tangential electric-field basis of Equation (5). The winding number measures the net rotation around a closed loop, whereas local polarization variation is characterized by the angular rate of the major axis. With $\beta$ denoting the wavevector azimuth, Equation (7) gives, along any fixed-radius loop where both circular components remain nonzero,

$$\frac{\partial \psi}{\partial \beta} = \frac{1}{2} \mathrm{Im}(\frac{\partial_\beta c_+}{c_+} - \frac{\partial_\beta c_-}{c_-}) \tag{8}$$

These polarization relations hold for the full complex radiation field. To establish a direct link between loss anisotropy and local polarization rotation near $\Gamma$, we expand the effective complex radiation field of Equation (4) for the equal-arc structure as an odd series in the in-plane wavevector:

$$\mathbf{g}(\varphi, \boldsymbol{\kappa}) = \mathbf{A}(\varphi)\boldsymbol{\kappa} + \mathbf{g}^{(3)}(\varphi, \boldsymbol{\kappa}) + O(|\boldsymbol{\kappa}|^5) \tag{9}$$

where the coefficient matrix $\mathbf{A}$ describes the first-order complex radiative response along the two wavevector directions and $\mathbf{g}^{(3)}$ denotes the third-order wavevector term. In the near-Γ regime where the first-order response dominates, substituting Equation (9) into Equation (4) gives the quadratic loss form

$$2\gamma \simeq \boldsymbol{\kappa}^{\mathrm{T}}\mathbf{G}\boldsymbol{\kappa}, \qquad \mathbf{G} = \gamma_{\mathrm{s}}\mathrm{Re}(\mathbf{A}^{\dagger}\mathbf{A}) \tag{10}$$

The smaller eigenvalue of the real symmetric matrix $\mathbf{G}$ sets the minimum growth coefficient of near-Γ loss, and its corresponding eigenvector defines the weak-leakage direction. At the same order of approximation, setting $r = |\boldsymbol{\kappa}|$ and $\mathbf{n} = (\cos\beta, \sin\beta)^{\mathrm{T}}$ allows the two circular polarization components to be written as $c_{\pm} = rL_{\pm} + O(r^3)$, where $L_{\pm} = a_{\pm}\cos\beta + b_{\pm}\sin\beta$ has complex coefficients determined by the first-order matrix. For each component, the first-order response forms a real linear map from the two-dimensional wavevector plane to the complex plane, with Jacobian matrix and determinant[34]

$$\mathbf{J}_{\pm} = \begin{pmatrix} \mathrm{Re}a_{\pm} & \mathrm{Re}b_{\pm} \\ \mathrm{Im}a_{\pm} & \mathrm{Im}b_{\pm} \end{pmatrix}, \qquad D_{\pm} = \det\mathbf{J}_{\pm} = \mathrm{Im}(a_{\pm}^{*}b_{\pm}) \tag{11}$$

Because the power-normalized basis coincides with the laboratory tangential electric-field basis at Γ, the first-order circular polarization components satisfy $|L_{+}|^2 + |L_{-}|^2 = 2 \parallel \mathbf{A}\mathbf{n} \parallel^2$, while $|L_{\pm}|^2 = \mathbf{n}^{\mathrm{T}}\mathbf{J}_{\pm}^{\mathrm{T}}\mathbf{J}_{\pm}\mathbf{n}$. The loss matrix of Equation (10) can therefore be written in terms of the same pair of Jacobian matrices as

$$\mathbf{G} = \frac{\gamma_{\mathrm{s}}}{2}(\mathbf{J}_{+}^{\mathrm{T}}\mathbf{J}_{+} + \mathbf{J}_{-}^{\mathrm{T}}\mathbf{J}_{-}) \tag{12}$$

The corresponding near-Γ decay rate is $\gamma = \gamma_{\mathrm{s}}r^2(|L_{+}|^2 + |L_{-}|^2)/4 + O(r^4)$, so the weak-leakage direction minimizes the sum of the two circular component intensities. On the other hand, at azimuths where the first-order term dominates and both first-order circular components are nonzero, using $\mathrm{Im}(L_{\pm}^{*}\partial_{\beta}L_{\pm}) = D_{\pm}$ reduces the exact angular rate of Equation (8) to

$$\frac{\partial\psi}{\partial\beta} \simeq \frac{1}{2}\left(\frac{D_{+}}{|L_{+}|^2} - \frac{D_{-}}{|L_{-}|^2}\right) \tag{13}$$

Equations (12) and (13) give the directional loss and the angular rate of the polarization major axis, respectively, both determined by the same pair of circular-polarization maps. The former depends on the sum of the two component intensities, whereas the latter depends on the difference between their phase rotation rates. If a component's amplitude is suppressed along a given direction, its phase can vary rapidly, although the contributions of the two components to the major-axis rotation rate may also partially cancel. The first-order response describes the local behavior in the immediate vicinity of Γ; at finite wavevectors, higher-order terms interfere coherently with the first-order term and shift the locations of radiation minima and polarization singularities. Sections 2.2 and 2.3 analyze radiative loss and polarization topology for equal-arc rings, and Sections 2.4 and 2.5 incorporate the arc-length asymmetry term in Equation (2) to examine normal-incidence polarization selectivity and angular-spectrum transmission.

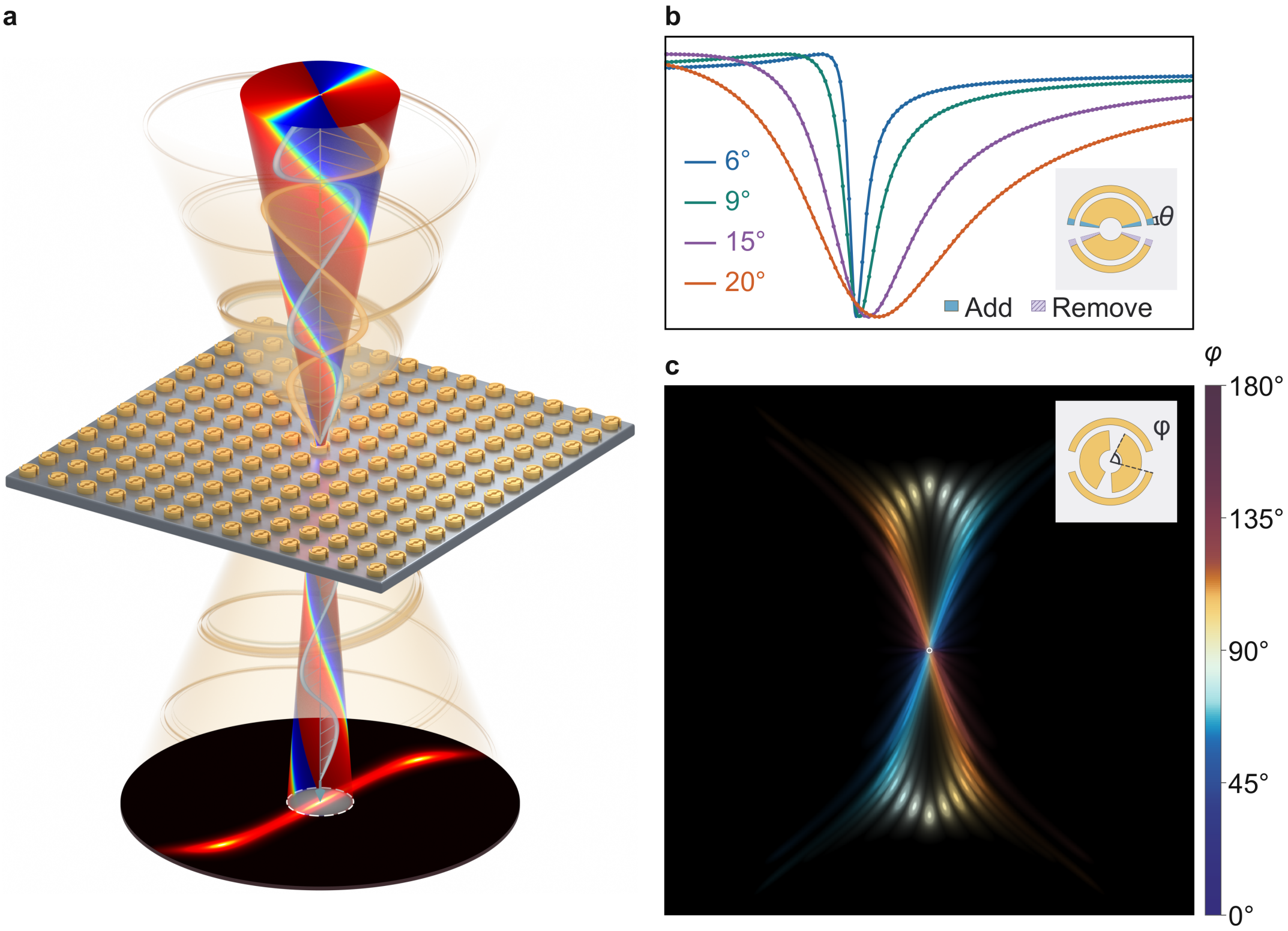

**Figure 1.** Two geometric degrees of freedom of the coplanar double rings and their radiative responses. (a) Square array of coplanar silicon double split rings. The two orthogonal linear polarizations along the axes indicate normal incidence, and the light cone marks oblique incidence. The period is $p = 1320$ nm, the silicon thickness is 250 nm, and the surrounding medium is air on both sides. The inner ring spans radii from 100 to 270 nm and the outer ring from 320 to 380 nm, each with two $30^\circ$ gaps. The upper and lower disks illustrate the polarization major-axis orientation near $\Gamma$ and the modal $Q$ over a wider wavevector range, both for $\theta = 0$ and $\varphi = 78^\circ$. (b) Normal-incidence transmission spectra under $x$-polarized illumination for aligned rings as a function of the asymmetry angle $\theta$. The horizontal axis shows the wavelength detuning (nm) relative to each pole wavelength, and the vertical axis shows the transmittance. Circles denote full-wave simulation results, and solid curves are Fano fits. The inset overlays unit-cell outlines for asymmetry angles of 0° and 9°; relative to the equal-arc geometry, blue and purple hatched regions mark added and removed silicon at the arc ends, while gold marks silicon shared by both configurations. (c) Overlay of regions with model $Q > 5 \times 10^5$ in in-plane wavevector space across twist angles for equal-arc rings. Color encodes the twist angle, with overlapping regions blended by weighted display intensity. The inset shows the inner ring rotated by 78° relative to the outer ring, where two radial lines along corresponding gap edges indicate the twist angle.

## 2.2. Rotation of the Weak-Leakage Direction and Migration of Off-Γ High-Q Peaks

For equal-arc rings, coplanar twisting reshapes the radiative loss distribution around the Γ-point BIC. In the $Q$ maps reconstructed from the effective field, a high-$Q$ ridge extends along the $\kappa_x$ axis when the inner and outer ring gaps are aligned. As the inner ring rotates, this ridge turns gradually, bends into an S-shaped profile at 60° and 69°, and develops two distinct off-Γ high-$Q$ peaks on its flanks at 78°. When the gaps are orthogonal, two off-Γ high-$Q$ peaks sit symmetrically on opposite sides of the central BIC along the $\kappa_y$ axis (Figure 2a–f).

The rotation of the high-$Q$ ridge reflects a change in the directional radiative coupling near Γ. From Equation (10), the two principal axes of the loss matrix correspond to the directions of fastest and slowest loss growth. Because the off-diagonal element depends on the real part of the complex inner product between the first-order radiative responses along the two wavevector axes, changing their relative amplitude and phase through twisting tilts the principal loss axes away from the lattice axes. Figure 2g shows that at a normalized wavevector radius $r = 0.01$, the weak-leakage direction rotates continuously from the $\kappa_x$ axis to the $\kappa_y$ axis as the twist angle increases. At $\varphi = 60^\circ$, the ratio of maximum to minimum decay rate reaches $7.62 \times 10^3$, reflecting strong loss anisotropy. The weak-leakage azimuth predicted by the first-order loss matrix is 70.71°, closely matching the 70.59° obtained from the full effective field at the same radius. The orientation of the near-Γ high-$Q$ ridge is thus determined primarily by the first-order radiative response.

The first-order response, however, only captures the near-Γ loss directionality and cannot account for the local high-$Q$ peaks emerging on the flanks of the ridge. Along any direction with a nonzero first-order loss coefficient, the decay rate grows quadratically with wavevector radius and cannot form an isolated minimum at finite radius. As the wavevector increases, higher-order radiation amplitudes in Equation (9) enter the coherent superposition, and partial destructive interference with the first-order term produces local loss minima away from Γ. Relative twisting further alters the relative magnitudes and phases of different orders and shifts the destructive-interference condition in momentum space. The radial $Q$ profiles in Figure 2h show that as the twist angle increases from 66° to 90°, the radial position of the high-$Q$ peak on the positive $\kappa_y$ side moves outward from 0.0666 to 0.0932. Time-domain decay fits from finite-difference time-domain (FDTD) simulations reproduce this outward shift across all six twist configurations.

The first-order radiative response thus sets the near-Γ weak-leakage direction, whereas coherent interference with higher-order terms shifts the off-Γ high-$Q$ peaks at finite wavevectors. Loss distributions alone, however, do not determine the relative phase between the two radiation components, which governs the orientation and winding of the polarization major axis.

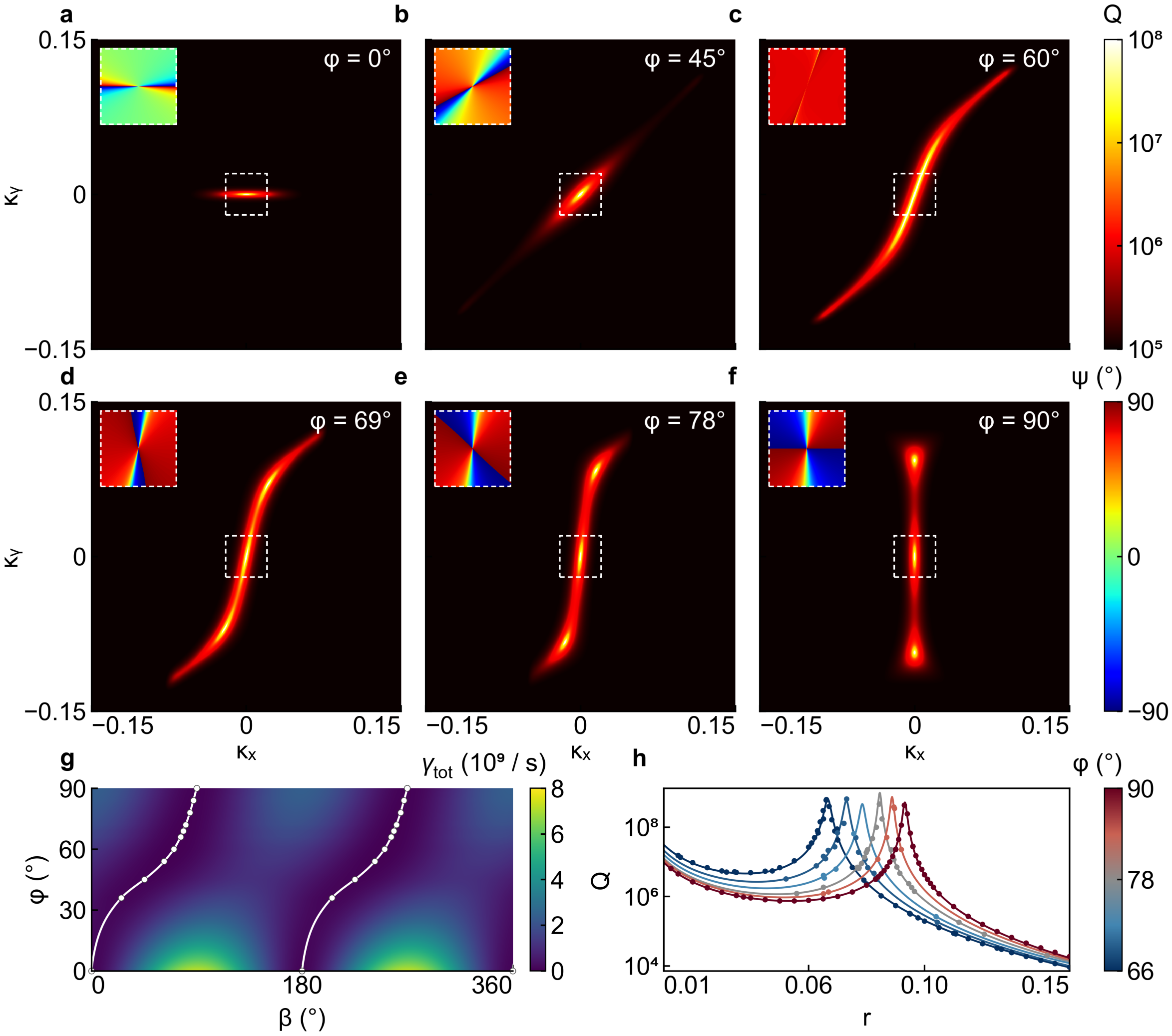

**Figure 2.** Weak-leakage direction and far-field polarization winding of equal-arc double rings. (a–f) Modal $Q$ distributions for twist angles of 0°, 45°, 60°, 69°, 78°, and 90°. Upper-left insets show the azimuthal orientation $\psi$ of the major axis of the upper-side far-field polarization within the central white dashed box. Both main panels and insets are computed from the same two-dimensional effective field. (g) Total modal amplitude decay rate $\gamma$ (labeled $\gamma_{\text{tot}}$) on the $r = 0.01$ circle computed from the full expansion of the same two-dimensional field, with wavevector azimuth $\beta$ measured from the positive $\kappa_x$ axis. White dots mark the minimum-decay azimuths at 11 calibration twist angles, and the white curve traces the weak-leakage direction obtained by linear interpolation of phase-aligned complex fields between adjacent calibration angles. (h) Radial $Q$ profiles passing through the positive off-$\Gamma$ peak for twist angles of 66°, 69°, 72°, 78°, 84°, and 90°. Solid curves show model results and circles show values from FDTD time-domain decay fits.

## 2.3. Polarization Winding Reversal and Topological Charge Redistribution

When the inner and outer ring gaps are aligned or orthogonal, the two configurations obey the same polarization selection rules along the lattice axes: moving away from $\Gamma$ along the $\kappa_x$ axis yields *y*-polarized far-field radiation, and moving along the $\kappa_y$ axis yields *x*-polarized radiation. Between these axial states, however, the major-axis orientation winds in opposite senses. Along a counterclockwise loop around $\Gamma$, the polarization major axis rotates counterclockwise in the aligned-gap configuration but clockwise in the orthogonal-gap configuration (insets of Figure 2a,f). On the same $\Gamma$-centered loop of normalized radius $r = 0.01$, full-wave simulations give polarization winding numbers of +1 at 0° and −1 at 90°. The polarization winding number on this finite loop thus reverses despite identical axial polarization selection rules and an intact $\Gamma$-point BIC.

To examine the winding reversal, we use Equation (7) to track the phase winding and zeros of the two circular polarization components in the full complex radiation field as a function of twist angle. The model identifies two critical twist angles at approximately 59.5° and 61.2°. At these two critical configurations, the two circular components successively pass through zero on the loop, where C points related by in-plane two-fold rotational symmetry cross the loop and change the corresponding phase winding numbers (Supplementary Information S3). For the 60° calibration configuration between the two critical angles, we sampled 65 wavevectors on the same loop in refined full-wave simulations. The resulting polarization winding number is 0. This result agrees with the model and supports a two-stage topological transition from +1 through 0 to −1 on the finite loop. As the twist angle increases, regions of nearly uniform major-axis orientation first expand and then shrink, whereas the two opposing sectors of fastest rotation first narrow and then broaden, forming a narrow polarization transition band across the $\Gamma$ neighborhood near 60° (inset of Figure 2c). We quantify this concentration through $W_{1/2}$, defined as the width of the narrowest continuous azimuthal interval containing half of the cumulative absolute rotation over a half-circle. Near the two critical twist angles, the model shows that this interval contracts sharply around rapid-rotation azimuths of 69.62° and 72.23° (and their diametrically opposite azimuths). In the refined full-wave data at 60°, half of the cumulative absolute rotation over a half-circle falls within an interval only 2.33° wide, from 69.27° to 71.60°. This 2.33° interval encloses the weak-leakage azimuth of 70.59° identified in Section 2.2.

Equations (12) and (13) explain why rapid polarization rotation occurs near the weak-leakage direction. In the first-order effective-field model at 60°, the magnitudes of the two circular polarization components reach their minima at azimuths of 70.39° and 71.07°, with the total loss minimum lying between them. Because both components are suppressed along nearly the same direction, low loss and rapid phase variation become concentrated in the same narrow angular sector. The component minima occur at slightly different azimuths, so the component with the larger absolute phase rotation rate changes across the loss trough. The polarization major axis in the model therefore rotates in opposite directions on the two sides (Supplementary Information S4).

Enlarging the integration loop to enclose both the $\Gamma$ point and the weak-leakage regions on either side yields a constant outer model winding number of +1 across all six twist configurations examined (Figure 3a). On a small central loop of normalized radius 0.0004, the winding number is +1 at 0° and 45°. It drops to 0 at 60° as one model C point of index +1/2 appears on each flank. At 66°, 72°, and 90°, the winding number reaches −1, with two model C points of index +1/2 on each flank (Figure 3a,b). These off-$\Gamma$ C points supply total charges of +1 at 60° and +2 at 66°, 72°, and 90°, compensating for the central-loop reversal from +1 to −1 while keeping the outer-loop winding number at +1.

We next inspect the high-$Q$ peak on the positive $\kappa_y$ side in the orthogonal-gap configuration using the full effective field of Equation (9) to determine which singularities carry this positive off-Γ topological charge. As shown in Figure 3c, the amplitude surfaces of $|E_x|$ and $|E_y|$ intersect along an equal-amplitude contour, along which the phase difference of $E_y$ relative to $E_x$ reaches −90° and +90° on opposite sides of the high-$Q$ peak. By the circular-polarization zero condition in Equation (7), the model predicts two oppositely handed C points (labeled C− and C+ in Figure 3c,f) near the high-$Q$ peak, corresponding to zeros of $c_-$ and $c_+$, respectively.

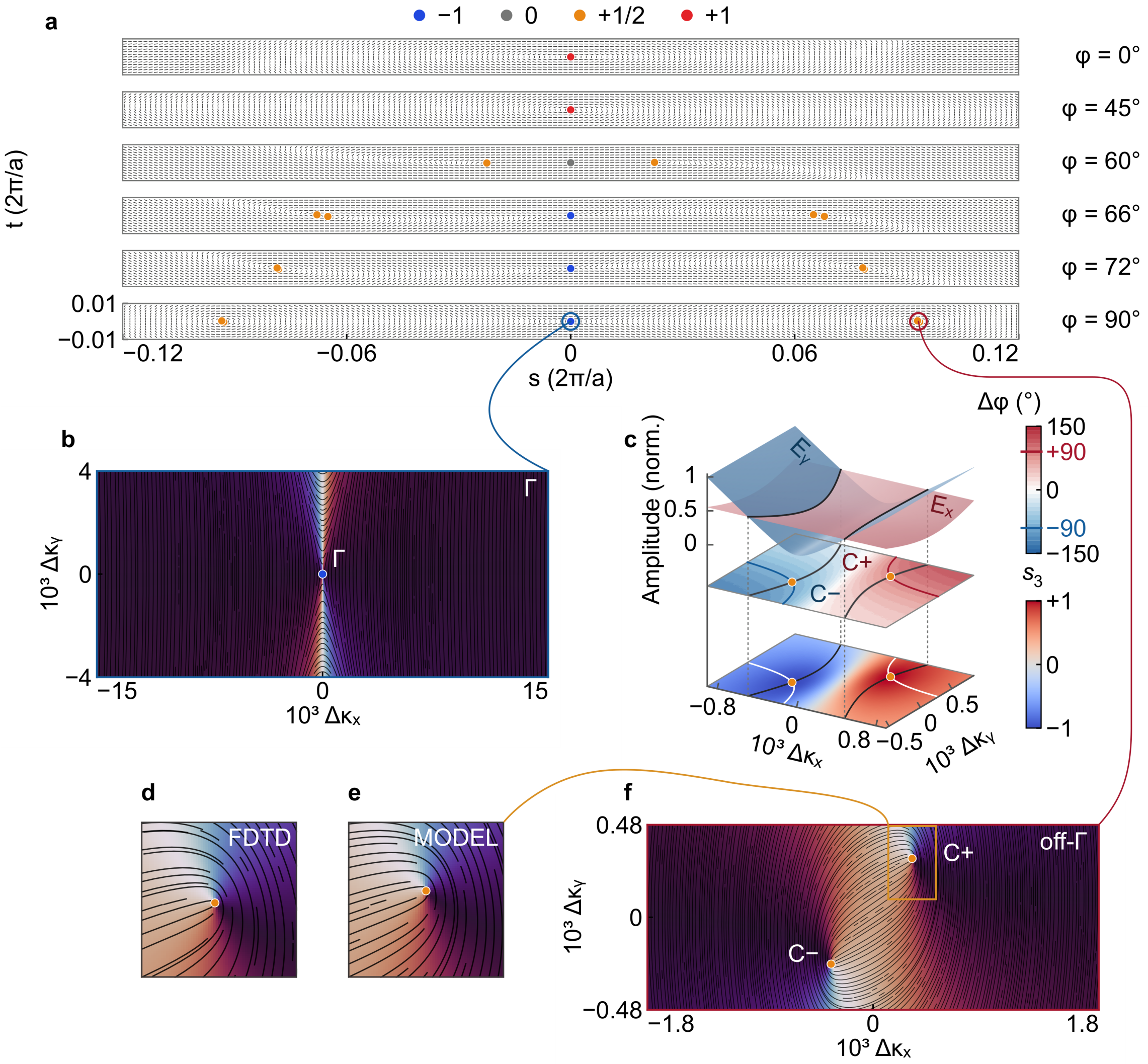

**Figure 3.** Central and peripheral winding-number distributions and C points near the off-Γ peak. (a) Polarization major axes for upper-side radiation and model winding numbers for twist angles of 0°, 45°, 60°, 66°, 72°, and 90°. The $s$ and $t$ axes lie parallel and perpendicular to the high-$Q$ ridge, respectively, and the lattice constant $a$ equals the period $p$. Central labels give the winding number on a small loop of radius 0.0004. (b) Polarization major-axis texture around Γ for the 90° configuration, corresponding to the blue circle in (a). (c) Amplitude surfaces of $|E_x|$ and $|E_y|$ on a common normalized scale in the positive $\kappa_y$ peak region, with the phase difference $\Delta\varphi$ and normalized Stokes parameter $s_3$ shown in the two lower layers. On the bottom layer, black and white curves trace the equal-amplitude and ±90° phase-difference contours, whose intersections locate the C points. Orange dots on both layers mark the same C-point pair, labeled C+ and C− on the $\Delta\varphi$ layer according to handedness. (d,e) Independent FDTD and two-dimensional model major-axis textures within the same window around the positively handed C point (C+). (f) Model texture in the positive $\kappa_y$ peak region corresponding to the red circle in (a), with the orange box marking the zoomed region of (d,e). The local wavevector origins of (c) and (f) are (0, 0.09300) and (0, 0.09315), respectively.

Independent refined full-wave simulations around the two candidate C-point coordinates test this prediction directly. Under the circular-component definition in Equation (7), the normalized Stokes parameter is $s_3 = \frac{|c_-|^2 - |c_+|^2}{|c_-|^2 + |c_+|^2}$, whose sign indicates the polarization handedness. At the two candidate locations, $s_3$ reaches −0.999990 and +0.999442. These values indicate that the fields approach pure circular polarization states of opposite handedness. Local field interpolation of the full-wave data gives a C-point separation of $8.41 \times 10^{-4}$, which differs by about 0.65% from the model prediction of $8.47 \times 10^{-4}$.

Separate 32-point closed-loop calculations around each C point give a local polarization winding number of +1/2 for both singularities, and their sum matches the +1 winding number of the outer loop enclosing the entire high-$Q$ peak region. The local polarization textures from full-wave simulations also agree closely with the model (Figure 3d,e). These full-wave results confirm that the +1 topological charge enclosing the off-Γ high-$Q$ peak arises from two oppositely handed C points of identical topological index +1/2. We use the nonzero circular component at each C point as the phase reference. Along a counterclockwise loop around the negatively handed C point (C−), there is a net phase change of $-2\pi$ in $c_-$ and zero net winding in $c_+$. Along a counterclockwise loop around the positively handed C point (C+), there is a net phase change of $+2\pi$ in $c_+$ and zero net winding in $c_-$. At the off-Γ high-$Q$ peak itself, both circular polarization components remain nonzero: the high-$Q$ peak corresponds to a finite minimum in the summed component intensities, whereas each neighboring C point requires one circular polarization component to vanish.

## 2.4. Opening of the Γ-Point Radiation Channel and Resonant Polarization Control

Whereas equal-arc double rings keep the Γ-point mode dark, introducing a length difference between opposing arcs opens the normal-incidence radiation channel at Γ. At normal incidence ($\boldsymbol{\kappa} = 0$), the first-order expansion in Equation (2) retains only the arc-length asymmetry term, whose complex coupling coefficient varies with relative twisting. By Equation (3), the magnitude of the net outgoing coupling sets the radiative decay rate. In a reciprocal system, outgoing coupling corresponds directly to resonant excitation from the matching incident channel, so the polarization components of the complex coupling vector also determine which incident polarizations excite the resonance. Relative twisting can therefore tune both the linewidth and the polarization selectivity of the Γ-point resonance without changing the arc-length asymmetry.

Figure 4a,b shows the normal-incidence transmission spectra for two orthogonal linear polarizations at a fixed asymmetry angle $\theta = 9^\circ$. When the gaps are aligned, the arc-length asymmetries of the inner and outer rings point in the same direction; the structure retains an in-plane mirror symmetry, so the target mode couples only to the $x$-polarized normal-incidence channel. As the inner ring rotates, this mirror symmetry is generally broken and both polarization channels participate in coupling. The relative dip depths change gradually. The deeper resonant dip occurs first under $x$-polarized incidence and later under $y$-polarized incidence. At a twist angle of 108°, the dip transmittance under $y$-polarized incidence drops to 0.006, whereas the transmittance under $x$-polarized incidence near the same resonance is 0.948. When the inner ring reaches 180°, the arc-length asymmetries of the two rings point in opposite directions, the mirror-symmetry axes realign, and the resonance regains $x$-polarization selectivity, with the magnitude of the arc-length asymmetry unchanged throughout.

In single-mode TCMT, let $\mathbf{J}$ denote the zeroth-order Jones matrix from upper incidence to lower transmission, $\mathbf{b}_\uparrow$ and $\mathbf{d}_\downarrow$ the upper incident and lower outgoing coupling vectors, $\mathbf{C}_\mathrm{t}$ the direct transmission background, and $\omega$ the incident angular frequency. The steady-state transmission response of the driven resonance is

$$\mathbf{J} = \mathbf{C}_{\mathrm{t}} + \frac{\mathbf{d}_{\downarrow}\mathbf{b}_{\uparrow}^{\mathrm{T}}}{\gamma - \mathrm{i}(\omega - \omega_0)} \tag{14}$$

As the twist angle increases, the dip wavelengths for the two incident polarizations shift almost synchronously. Across the 23 configurations in which both polarizations exhibit discernible dips, their dip wavelengths differ by no more than 0.21 nm (Figure 4c). Shared-pole fits to 25 dual-input complex spectra give approximately rank-one residue matrices (Supplementary Information S5), consistent with Equation (14). Time-domain decay results also support assigning both responses to the same modal branch. The dip depths depend on interference between resonant radiation and the direct background, with the deep $y$-polarized dip at 108° corresponding to near-complete destructive interference. Rotating the gaps from aligned to orthogonal redshifts the $x$-polarized dip by about 47 nm and raises its apparent $Q$ (evaluated from the full width at half prominence) from 616 to 1316 (Figure 4c,f). Near 180°, the spectral line narrows further because the opposing arc-length asymmetries of the two rings provide the condition for destructive radiative interference within the same polarization channel, in line with the reduced net coupling described by Equations (2) and (3).

Twisting also redistributes transmitted power between the two orthogonal polarization channels. We analyze the Jones matrix at a common resonant comparison wavelength $\lambda_*$ for each configuration. Let $\sigma_1$ denote the largest singular value of the Jones matrix and $\psi$ the angle between the dominant output polarization axis and the $x$ axis. When the strong channel dominates and the input and output states are nearly linear with almost coincident major axes, the two absolute cross-polarized transmittances are approximated by

$$T_{x \to y} \simeq T_{y \to x} \simeq \frac{\sigma_1^2}{4} \sin^2(2\psi) \tag{15}$$

As the inner ring rotates, the dominant output axis turns from near the $y$ axis in the aligned-gap configuration toward the $x$ axis at 108°. At a twist angle of 63°, the dominant output axis lies close to the lattice diagonal, and the two absolute cross-polarized transmittances reach 0.236 and 0.237, whereas both drop below 1% at 108° (Figure 4d,e), in agreement with Equation (15). Across all 26 twist configurations, the angle between the input and output major axes of the strongly transmitting channel remains below 0.25°. Near the respective Γ-point resonances of the 18° and 90° configurations, the polarization ellipse major axes of the weakly transmitting states are oriented at 9.72° and 69.84° from the $x$ axis, differing by about 60°. Combined with the anisotropic wavevector response around Γ, this resonant polarization selectivity allows the angular-spectrum transmission to be switched through the incident polarization.

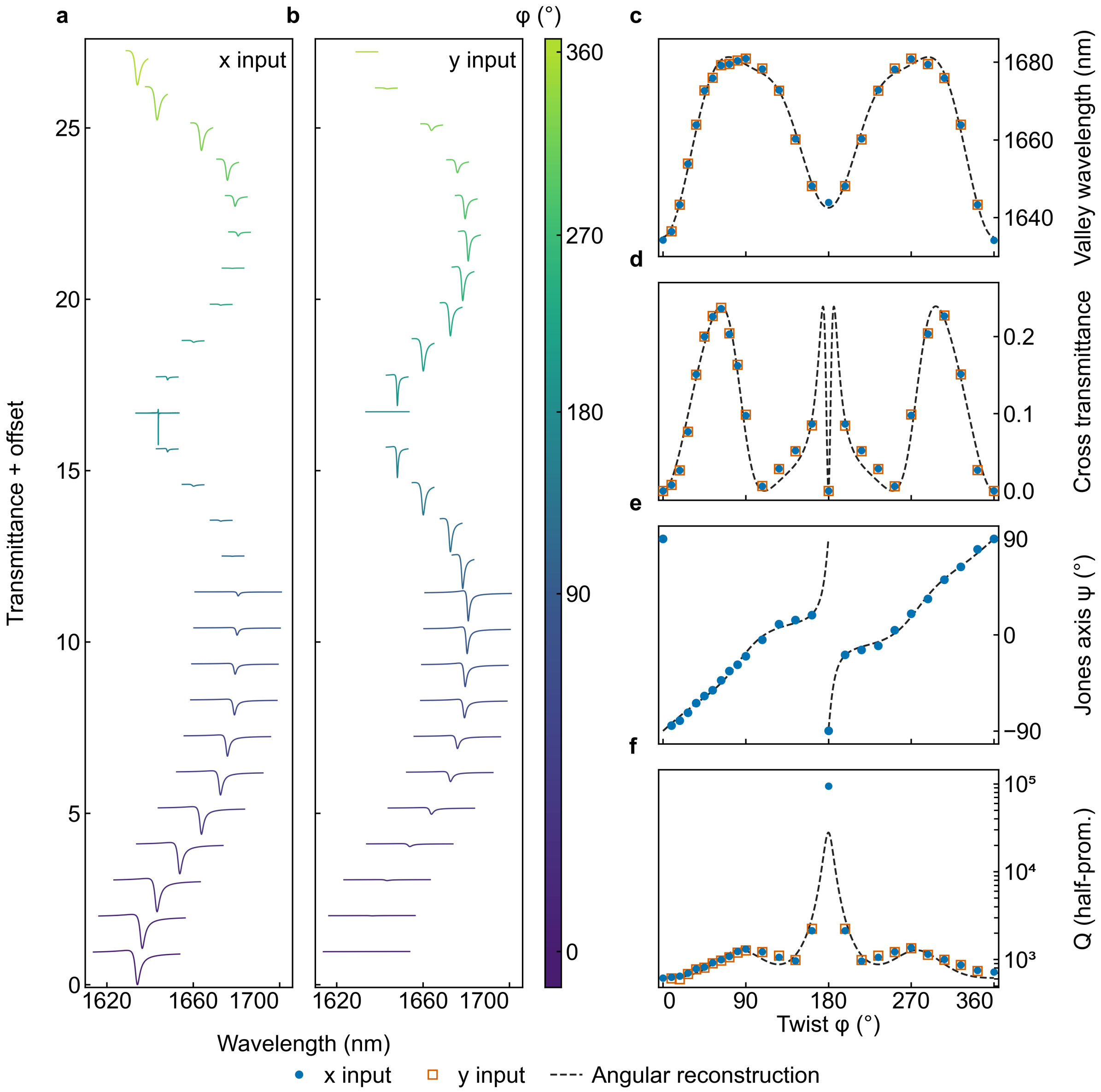

**Figure 4.** Normal-incidence transmission spectra and polarization conversion. (a,b) Total normal-incidence transmission spectra under $x$- and $y$-polarized illumination at $\theta = 9^\circ$. Spectra are shown for 26 twist angles between 0° and 360°, vertically offset and color-coded by the twist angle $\varphi$. (c) Dip wavelengths for the two incident polarizations. (d) Absolute cross-polarized transmittances evaluated at the common comparison wavelength for each twist angle. (e) Azimuthal angle $\psi$ of the dominant output polarization axis of the transmission Jones matrix at the common wavelength. (f) Apparent $Q$ calculated from the full width at half prominence of each dip. For aligned and orthogonal gaps, the $x$-polarized dip widths are 2.65 nm and 1.28 nm, respectively; for orthogonal gaps, the apparent $Q$ under $y$-polarized incidence is 1271. Symbols represent FDTD results: in (c,d,f), blue circles and orange open squares correspond to x- and $y$-polarized incidence, while blue circles in (e) show the dominant output-axis azimuth determined jointly from both inputs. Black dashed curves show angular-harmonic reconstructions (labeled "Angular reconstruction") calibrated using 16 angles from 0° to 180°.

## 2.5. Potential Applications and Proof-of-Concept Demonstrations

Control over the anisotropic loss distribution, momentum-space polarization singularities, and resonant channel selectivity of qBICs suggests applications in spatial beam shaping[35] and optical readout. Here, we simulate polarization-selective spatial filtering and joint wavelength–azimuth retrieval in unequal-arc double rings (Supplementary Information S6).

A beam of finite transverse width comprises wavevector components along different directions, and its transmitted angular spectrum is determined by the zeroth-order Jones matrix $\mathbf{J}_{\parallel}(\boldsymbol{\kappa}, \lambda)$ obtained from full-wave simulations, where $\lambda$ is the incident wavelength. Denoting the incident and transmitted angular spectra by $\tilde{\mathbf{E}}_{\text{in}}$ and $\tilde{\mathbf{E}}_{\text{out}}$, respectively, we have[36]

$$\tilde{\mathbf{E}}_{\text{out}}(\boldsymbol{\kappa}) = \mathbf{J}_{\parallel}(\boldsymbol{\kappa}, \lambda)\tilde{\mathbf{E}}_{\text{in}}(\boldsymbol{\kappa}) \tag{16}$$

Figure 5a,b compares the two angular responses of the $\theta = 9^\circ$, $\varphi = 18^\circ$ configuration at 1643.0 nm, where the weakly and strongly transmitting axes are oriented at 9.72° and 99.72°, respectively. Under weak-axis illumination, low spatial frequencies around Γ are strongly suppressed; at a normalized wavevector radius of 0.02, the transmittance reaches 0.635 along the positive $\kappa_y$ direction compared with 0.050 along the positive $\kappa_x$ direction. Rotating the incident polarization by 90° gives nearly uniform transmission across the sampled angular range. We used Equation (16) to reconstruct the transmitted fields for the two equal-power E-shaped inputs. Weak-axis illumination accentuates the horizontal stroke edges that vary rapidly along the $y$ direction, whereas strong-axis illumination preserves the complete letter and increases the total beam transmittance from 0.289 to 0.956 (Figure 5c,d). With both the structure and wavelength fixed, rotating the incident polarization switches directly between these two spatial responses.

We next examine whether the wavelength- and azimuth-dependent transmitted polarization at oblique incidence can be used to retrieve both parameters simultaneously. For an unequal-arc double-ring configuration ($\theta = 6^\circ$, $\varphi = 63^\circ$) under $y$-polarized incidence at a fixed normalized in-plane wavevector radius of 0.03, Figure 5e shows that the normalized Stokes parameter $s_3$ changes sign with wavelength, while its zero-crossing wavelength shifts with the incident azimuth $\beta$. Single-wavelength calibration is therefore sensitive to wavelength detuning.

We combine the three normalized Stokes parameters with the total transmittance $T$ to calibrate wavelength and incident azimuth jointly. Evaluating four azimuths excluded from calibration across 11 calibration wavelengths gives 44 simulated test points. The mean absolute azimuthal error drops from 38.22° under single-wavelength calibration (1679.2 nm) to 3.47° under joint retrieval, accompanied by a mean absolute wavelength error of 0.0090 nm (Figure 5f). Combining transmitted polarization with intensity thus mitigates the azimuthal readout error caused by wavelength detuning.

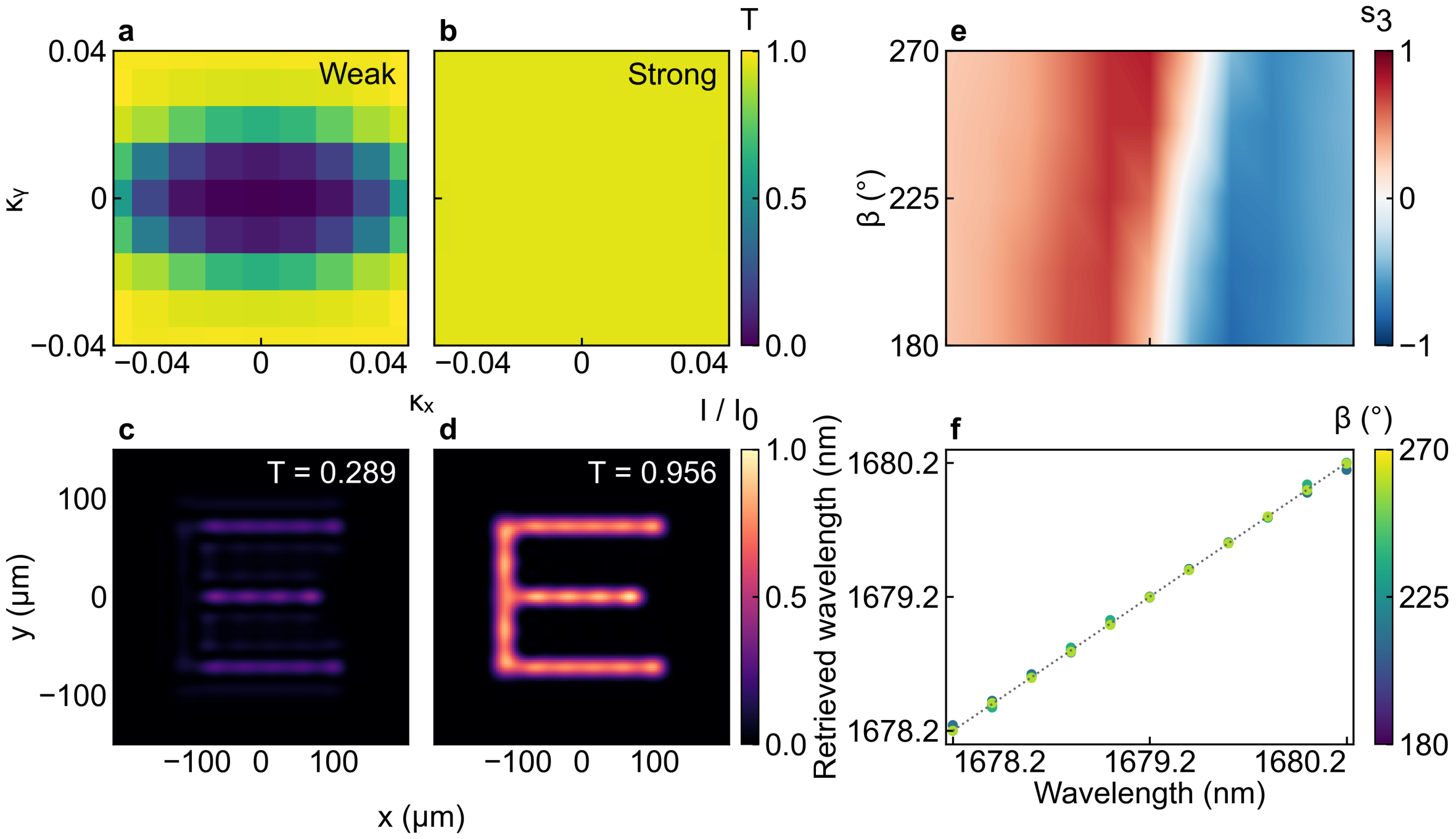

**Figure 5.** Polarization-selective spatial filtering and joint wavelength–azimuth retrieval. (a,b) Total transmittance $T$ for linear polarization incident along the weak and strong axes of the $\theta = 9^\circ$, $\varphi = 18^\circ$ configuration at 1643.0 nm, with input-axis azimuths of 9.72° and 99.72°, respectively. Weak-axis input yields a transmittance of $4.86 \times 10^{-4}$ at the $\Gamma$ point, whereas strong-axis input maintains a transmittance of 0.954 to 0.957 across the sampled angular spectrum. (c,d) Transmitted intensity reconstructed from the angular spectrum for the same E-shaped incident beam polarized along the weak (c) and strong (d) axes. The intensity is normalized to the incident peak intensity $I_0$. $T$ denotes total beam transmittance. For strong-axis input, the complex vector-field overlap between transmitted and incident beams reaches 0.9999. (e) Calibration surface of the normalized Stokes parameter $s_3$ under $y$-polarized incidence for $\theta = 6^\circ$, $\varphi = 63^\circ$, and $|\boldsymbol{\kappa}| = 0.03$, spanning wavelengths from 1678.2 to 1680.2 nm and incident azimuths $\beta$ from 180° to 270°. (f) Wavelength retrieval results for four held-out azimuths across 11 calibration wavelengths; color denotes the true azimuth, and the dotted line marks equality of the retrieved and true wavelengths.

## 3. Discussion

At the wavevector of a symmetry-protected BIC, symmetry forbids coupling to open radiation channels, yet the surrounding radiation field remains tunable. Previous studies have modified the radiative loss and topological properties of BICs using geometric deformation,[37] interlayer radiative interference,[16,17] or multimode coupling.[20] Here, relative twisting of two coplanar silicon split rings controls the radiation of a single collective resonant mode within one dielectric layer. Because in-plane two-fold rotational symmetry is preserved at every twist angle, the $\Gamma$-point coupling remains zero while the wavevector-dependent interference between radiation from the two rings varies continuously. Other single-layer coupled resonators can similarly tune the vector radiation field around a BIC whenever relative rotation of their constituent elements preserves the protecting symmetry of the target mode.

Resonant frequency and $Q$ are standard scalar parameters for characterizing an open mode, yet modes with similar decay rates can possess very different complex radiation fields. Decomposing the radiation field into circular polarization components relates directional loss to the sum of their intensities and local major-axis rotation to the difference between their phase rotation rates. Suppressing a component's amplitude along a given direction can enhance the sensitivity of its phase to wavevector variations when its local complex mapping remains nondegenerate, whereas the two phase-rate contributions may either reinforce or partially cancel each other. Low radiative loss and rapid polarization rotation can therefore coexist in the same momentum-space sector without being in one-to-one correspondence. Across wavevector scales, the first-order radiative response sets the near-$\Gamma$ weak-leakage direction, while coherent interference with higher-order terms governs the formation and migration of off-$\Gamma$ high-$Q$ peaks and C points. For metasurface devices requiring directional selectivity, polarization sensitivity, or tailored angular transmission, the direct design target is therefore the wavevector-dependent complex coupling into each open channel rather than scalar resonant parameters alone. In systems where material absorption cannot be neglected, radiative and internal losses must be separated explicitly in this description.

Global topological constraints and local tunability of the radiation field can coexist. A loop winding number records only the net rotation of the polarization major axis along the integration boundary,[38] leaving the positions, separations, and local polarization gradients of interior singularities free to evolve. In our equal-arc double rings, zeros of the two circular polarization components successively cross the central loop and drive its winding number from $+1$ through 0 to $-1$. Off-$\Gamma$ C points of index $+1/2$ compensate for this reversal, keeping the enclosing outer-loop winding number at $+1$. Circular-polarization decomposition further distinguishes low-loss peaks from polarization singularities: an off-$\Gamma$ high-$Q$ peak occurs where the sum of the two component intensities reaches a nonzero minimum, whereas a C point requires one circular polarization component to vanish while the other remains nonzero. Consequently, a fixed outer-loop winding number neither freezes the local polarization texture nor requires low-loss peaks to coincide with C points.

By reciprocity, outgoing modal coupling into a given radiation channel governs resonant excitation from the matching incident channel. Both wavevector perturbations[39] and geometric asymmetry can open radiation channels,[40] and radiation amplitudes induced by distinct geometric perturbations can interfere coherently.[41] Previous studies have shown that mutual compensation of odd-parity perturbations can restore a BIC without recovering the original structural symmetry.[42] In our unequal-arc double rings, the pronounced spectral narrowing near $180^\circ$ at fixed arc-length asymmetry is consistent with destructive radiative interference between the opposing asymmetries of the two rings within the same polarization channel. Even after the symmetry protecting the $\Gamma$-point BIC is broken, the relative orientation of coplanar elements retains an independent geometric handle on radiative loss, polarization selectivity, and angular-spectrum transmission, supporting the spatial filtering and joint wavelength–azimuth retrieval demonstrated here.

In summary, coplanar twisting of concentric silicon split rings unifies dark-state symmetry protection and radiation-field reconfiguration within a single collective resonant mode of one dielectric layer. In the circular-polarization basis of this effective complex field, the same two component maps govern near-$\Gamma$ loss anisotropy and rapid major-axis rotation while driving the two-stage winding reversal and off-$\Gamma$ $+1/2$ C-point pairs at finite wavevectors. When arc-length asymmetry opens the $\Gamma$-point channel, this coplanar degree of freedom further controls resonant linewidth, polarization selectivity, and angular-spectrum transmission, offering a unified route to tailor complex vector radiation fields in dielectric metasurfaces.

# 4. Methods

## 4.1. Double-Ring Geometry and Full-Wave Simulations

Each unit cell consists of two concentric silicon split rings arranged in a square lattice with period $p = 1320$ nm. Both rings have a thickness of 250 nm. The inner ring has inner and outer radii of 100 and 270 nm, and the outer ring has inner and outer radii of 320 and 380 nm. Two 30° gaps divide each ring into two circular arcs with central angles of $150^\circ + 2\theta$ and $150^\circ - 2\theta$. With the outer ring fixed, the inner ring is rotated within the silicon plane, taking the aligned-gap configuration as $\varphi = 0^\circ$.

We performed three-dimensional time-domain simulations of a single periodic unit cell using FDTD with silicon dispersion from Si (Silicon) - Palik, a substrate refractive index of 1, and a non-uniform conformal mesh. Periodic and Bloch boundary conditions were applied along the $x$ and $y$ directions at normal incidence and finite in-plane wavevectors, respectively, with perfectly matched layers along the $z$ direction. In-plane wavevectors are expressed in units of $2\pi/p$, and the azimuth $\beta$ is measured counterclockwise from the positive $x$ axis.

## 4.2. Mode Tracking and Radiation-Field Reconstruction

Equal-arc double rings were excited by interior broadband electric-dipole pulses; after source turn-off, we jointly fitted the time-domain electric fields from multiple point probes to extract the resonant angular frequency $\omega_0$ and amplitude decay rate $\gamma$, tracked the target branch across wavevectors via frequency continuity and Bloch-dephased field overlap, and computed the modal $Q$ from Equation (3). Zeroth-order outgoing modal amplitudes on monitor planes above and below the silicon layer were obtained through Bloch-phase removal, traveling-wave separation, and finite-window pole fitting (Supplementary Information S2).

For each twist angle, the upper outgoing field in the power-normalized basis was scaled to magnitude $\sqrt{\frac{2\gamma}{\gamma_{\mathrm{s}}}}$ via Equation (4). We fitted the complex field with odd-order wavevector polynomials and the resonant frequency with even-order wavevector polynomials (Supplementary Information S2). First-order derivatives at $\Gamma$ gave the matrix $\mathbf{G}$ in Equation (10). Using all orders, we obtained the decay rate in Figure 2g from Equation (4) and the modal $Q$ in Figure 2a–f,h from Equation (3). We obtained the laboratory-frame polarization major axis from Equation (5). Radial profiles in Figure 2h were taken along rays from $\Gamma$ through the positive off-$\Gamma$ peak centers. Circular markers show full-wave results, including calibration points.

### 4.3. Polarization Winding Numbers and Off-Γ C Points

Polarization winding numbers were evaluated from the laboratory-frame complex Stokes field $Z = S_1 + iS_2$ via Equations (5) and (6) by summing principal-value phase increments around each counterclockwise closed loop (Supplementary Information S3). The Γ-centered loop of radius 0.01 used 32 full-wave points at 0° and 90° (Figure 2) and 65 refined full-wave points at 60°. In Figure 3a, model central and outer winding numbers were obtained by integration along a circle of radius 0.0004 and an 8192-point ellipse aligned with the weak-leakage band, respectively. The half-rotation width $W_{1/2}$ on the positive semicircle was obtained by linear interpolation of the periodically extended cumulative absolute rotation (Supplementary Information S4).

To determine the weak-leakage trajectory in Figure 2g and the critical twist angles, upper effective fields across the 11 calibrated twist angles were phase-aligned over 4096 equally spaced azimuths on the $r = 0.01$ semicircle, linearly interpolated, and mapped to the laboratory basis (Supplementary Information S2 and S3). Within 54°–60° and 60°–66°, we solved for the simultaneous real and imaginary zeros of $c_+$ or $c_-$ (with the other component nonzero) and evaluated the one-sided limits of $W_{1/2}$ across each root (Supplementary Information S3 and S4).

For the orthogonal configuration, model C points were located from isolated zeros of $c_+$ or $c_-$, with handedness set by the phase of $E_y$ relative to $E_x$. Around the two candidate roots, independent full-wave calculations on two 5 × 5 grids (step 0.0001) and two 32-point circles (radius 0.00024) were used for local quadratic root interpolation and winding-number verification, respectively. Winding was also evaluated on an enclosing 64-point circle of radius 0.003 centered at (0, 0.093) (Supplementary Information S3).

### 4.4. Normal-Incidence Transmission Spectra and Output Polarization

At normal incidence, $x$- or $y$-polarized plane waves propagated along the $-z$ direction from above the silicon layer, and the transmitted power was normalized to the incident power. Figure 1b uses aligned-gap rings at $\theta = 6°$, 9°, 15°, and 20°; Figure 4 fixes $\theta$ at 9° across twist angles sampled every 9° over 0°–90° and every 18° over 108°–360°. Apparent $Q$ values were extracted from the full width at half prominence of the main interior dip and left blank when no discernible dip existed (Supplementary Information S5).

To evaluate cross-polarized transmittances and dominant output axes, the two zeroth-order transmitted columns were referenced to a common power basis and phase plane, and $\lambda_*$ was chosen within ±4 nm of the main summed-transmittance dip to minimize the Frobenius norm of $\mathbf{J}$. The squared moduli of the off-diagonal elements of $\mathbf{J}$ gave the cross-polarized transmittances, and its singular value decomposition identified the dominant singular channels. The angular-harmonic curves in Figure 4c–f were calibrated across 16 twist angles (0°–180°) alongside Equation (15) (Supplementary Information S5).

### 4.5. Angular-Spectrum Filtering and Wavelength–Azimuth Retrieval

For spatial filtering ($\theta = 9°$, $\varphi = 18°$, 1643.0 nm), the zeroth-order transmission Jones matrix was computed on a grid with $\kappa_x$ and $\kappa_y$ spanning −0.04 to 0.04 in steps of 0.01. Equal-power band-limited E-shaped beams polarized along the weak and strong Γ-point singular-vector major axes were propagated through bilinearly interpolated Jones matrices via Equation (16). For each input, the transmitted angular-spectrum components were superposed to obtain the real-space intensities, beam transmittances, and vector-field overlap in Figure 5a–d (Supplementary Information S6).

Joint wavelength–azimuth retrieval used unequal-arc double rings ($\theta = 6^\circ,\ \varphi = 63^\circ$) under $y$-polarized incidence at a normalized wavevector magnitude of 0.03. Calibration covered 1678.2–1680.2 nm (0.2 nm step) and 180°–270° (22.5° step). Equal-weight nearest-point projection onto the triangulated calibration surface of the three normalized Stokes parameters and total transmittance yielded simultaneous wavelength and azimuth estimates at 44 held-out test points across the four azimuthal midpoints. We compared these estimates with single-wavelength readout along the 1679.2 nm curve (Supplementary Information S6).

### 4.6. Statistical Analysis

The local C-point analysis used 114 wavevectors excluded from the global field calibration, comprising two $5 \times 5$ grids and two 32-point loops. Dip wavelengths for the two incident polarizations were compared at the 23 twist angles for which both spectra showed a discernible dip. For joint wavelength–azimuth retrieval, 55 wavelength–azimuth pairs defined the calibration surface. Mean absolute errors in wavelength and azimuth were calculated separately over 44 independently simulated pairs at four held-out azimuths and the 11 calibration wavelengths. Retrieval errors were calculated in Python using NumPy and pandas.

## Acknowledgements

The simulations were performed on the robotic AI-Scientist platform of the Chinese Academy of Sciences.

## Funding

This work was financially supported by the National Natural Science Foundation of China (Grant Nos. 12393833, U2241219, 12227901, and 12174416) and the Chinese Academy of Sciences (Grant No. XDB0580000).

## Conflict of Interest

The authors declare no competing interests.

## Author Contributions

Li Yu, Tianxin Li, and Wei Lu conceived the study. Shuangteng Lei and Li Yu performed the simulations. Li Yu and Wei Lu conducted the theoretical analysis. All four authors analyzed the results and wrote the manuscript.

## Data Availability Statement

The data that support the findings of this study are available from the corresponding authors upon reasonable request.

# Supplementary Information

## S1 Single-mode decay and symmetry protection at the Γ point

### *S1.1 Stored energy, open channels, and leakage rate*

We adopt the harmonic time dependence $\exp(-i\omega t)$. The unit-cell period is $p = 1320\ \mathrm{nm}$, and the normalized in-plane wavevector is $\boldsymbol{\kappa} = p\mathbf{k}_{\parallel}/(2\pi)$. Over the frequency and wavevector ranges studied here, only the zeroth-order diffraction wave propagates in air. The upper and lower sides each have two power-normalized orthogonal polarization channels, with incident and outgoing wave amplitudes $\mathbf{s}_+$ and $\mathbf{s}_-$ in units of $\mathrm{W}^{1/2}$ such that the squared modulus equals the power passing through one unit cell. The modal amplitude $a$ has units of $\mathrm{J}^{1/2}$, and the stored modal energy is $U = |a|^2$. The driven single-mode equations read

$$\dot{a} = (-i\omega_0 - \gamma)a + \mathbf{b}^{\mathsf{T}}\mathbf{s}_+, \qquad \mathbf{s}_- = \mathbf{C}\mathbf{s}_+ + \mathbf{d}a. \tag{S1-1}$$

Here $\mathbf{C}$ is the direct scattering matrix, and $\mathbf{d}$ and $\mathbf{b}$ describe modal coupling to the outgoing and incident channels, respectively, in units of $\mathrm{s}^{-1/2}$. After the excitation is turned off, $a(t) = a(0)\exp[-(i\omega_0 + \gamma)t]$, and the stored energy decays at rate $2\gamma$. The total outgoing power into all open channels is $\|\mathbf{d}a\|^2$, and the internal dissipation power is $2\gamma_{\mathrm{i}}U$. Energy conservation relates the radiative amplitude decay rate $\gamma_{\mathrm{r}}$ to the total amplitude decay rate $\gamma$, with $\omega_0 = 2\pi f_0$ and all decay rates expressed in $\mathrm{s}^{-1}$:

$$-\dot{U} = 2\gamma U = \|\mathbf{d}\|^2 U + 2\gamma_{\mathrm{i}}U, \qquad 2\gamma_{\mathrm{r}} = \|\mathbf{d}_{\uparrow}\|^2 + \|\mathbf{d}_{\downarrow}\|^2, \qquad Q = \frac{\omega_0}{2\gamma} = \frac{\pi f_0}{\gamma_{\mathrm{r}}+\gamma_{\mathrm{i}}}. \tag{S1-2}$$

At a given twist angle and wavevector, the double concentric split rings (DCSR) share one collective mode, with polarization currents in both coplanar silicon rings. For a mode normalized to unit stored energy, the volume overlap between the reciprocal background field of the $m$th channel and the polarization current in each ring gives $d_{m,\alpha} \propto \int_{V_\alpha} \mathbf{E}_m^{\mathrm{rec}} \cdot \mathbf{J}_\alpha \, \mathrm{d}V$, where $\alpha$ labels the inner or outer ring and both contributions share the same channel normalization factor. The net channel amplitude $d_m = d_{m,\mathrm{in}} + d_{m,\mathrm{out}}$ sets the radiated power, with the interference term $2\mathrm{Re}(d_{m,\mathrm{in}}^{*}d_{m,\mathrm{out}})$ determined by their relative phase. Coplanar twisting modifies the spatial distribution of ring currents and their channel projections, and therefore changes the coefficients of the wavevector expansion of the net outgoing amplitude.

### *S1.2 Arc-length asymmetry and normal-incidence radiation*

When $\theta = 0$, an in-plane half-turn exchanges the two equal-length circular arcs of each ring, and any relative twist angle preserves this two-fold rotational symmetry. Under a half-turn, the target Γ-point mode is even whereas the tangential electric fields of zeroth-order normal-incidence plane waves are odd; the channel projection integrand therefore changes sign and integrates to zero over a full unit cell. Under a smooth single-mode phase gauge compatible with the half-turn, the outgoing coupling of the equal-arc structure satisfies $\mathbf{d}(-\boldsymbol{\kappa}) = -\mathbf{d}(\boldsymbol{\kappa})$, while the frequency of the same branch is an even function of the wavevector. At a fixed twist angle, expanding around the equal-arc Γ point in the arc-length asymmetry angle and in-plane wavevector gives

$$\mathbf{d}(\theta, \varphi, \boldsymbol{\kappa}) = \theta\mathbf{u}(\varphi) + \kappa_x\mathbf{v}_x(\varphi) + \kappa_y\mathbf{v}_y(\varphi) + O(\theta^2 + |\theta||\boldsymbol{\kappa}| + |\boldsymbol{\kappa}|^2). \tag{S1-3}$$

At normal incidence, measuring $\theta$ in radians in Eq. (S1-3) yields $\gamma_{\mathrm{r}} = \frac{\theta^2\|\mathbf{u}(\varphi)\|^2}{2} + o(\theta^2)$. Consider the unit-power x-polarized input Jones vector $\mathbf{e}_{\mathrm{in}}$ and substitute the steady-state modal amplitude from Eq. (S1-1) into the expression for the transmitted field. Let $h =$

$\gamma/(2\pi)$ be the pole half-width in ordinary frequency and $\varepsilon = (f - f_0)/h$ the normalized detuning. Approximating the smooth direct transmission field $\mathbf{c} = \mathbf{C}_{\mathrm{t}}\mathbf{e}_{\mathrm{in}}$ across a single resonance linewidth by its value at the center frequency gives the transmitted field $\mathbf{t}$ as

$$\mathbf{t} = \mathbf{c} + \frac{\mathbf{r}_{\mathrm{t}}}{\varepsilon + \mathrm{i}}, \qquad \mathbf{r}_{\mathrm{t}} = \frac{\mathrm{i}}{\gamma}\mathbf{d}_{\downarrow}\mathbf{b}_{\uparrow}{}^{\mathrm{T}}\mathbf{e}_{\mathrm{in}}. \tag{S1-4}$$

The transmitted power equals the sum of squared moduli of its two polarization components. Subtracting the direct background power $T_{\mathrm{bg}} = \|\mathbf{c}\|^2$ and expanding the interference cross term between background and resonant fields yields

$$\Delta\mathrm{T} = \frac{\|\mathbf{r}_{\mathrm{t}}\|^2}{1+\varepsilon^2} + 2\mathrm{Re}(\frac{\mathbf{c}^{\dagger}\mathbf{r}_{\mathrm{t}}}{\varepsilon+\mathrm{i}}) = \frac{A+B\varepsilon}{1+\varepsilon^2} \tag{S1-5}$$

$$A = \|\mathbf{r}_{\mathrm{t}}\|^2 + 2\mathrm{Im}(\mathbf{c}^{\dagger}\mathbf{r}_{\mathrm{t}}), B = 2\mathrm{Re}(\mathbf{c}^{\dagger}\mathbf{r}_{\mathrm{t}}) \tag{S1-6}$$

Here $A$ is the even-symmetric coefficient combining resonant power and on-resonance interference, and $B$ is the odd-symmetric interference coefficient setting the line-shape asymmetry. In Fig. S1a,b, the full-wave power spectra are fitted with the two line-shape terms and a background linear in frequency. If a dip minimum $-D$ ($D > 0$) occurs at a finite detuning, $D\varepsilon^2 + B\varepsilon + A + D = 0$ has a double root, and $B^2 = 4D(A + D)$ gives the dip depth $D_x = (\sqrt{A^2 + B^2} - A)/2$.

The full frequency width of the pole is $2h$. Converting its two half-width endpoints to vacuum wavelengths gives the equivalent pole full width in wavelength:

$$\Delta\lambda_{\mathrm{pole}} = \frac{c_0}{f_0 - h} - \frac{c_0}{f_0 + h} = \frac{2c_0 h}{{f_0}^2 - h^2} \tag{S1-7}$$

Taking $c_0 = 299792.458$ nm·THz, the equivalent pole linewidths for aligned-gap rings at $\theta = 6°$, $9°$, $15°$, and $20°$ are 1.222, 2.561, 6.986, and 12.346 nm, respectively, while the background-subtracted dip depth increases from 0.9271 to 0.9413 (Fig. S1a,b).

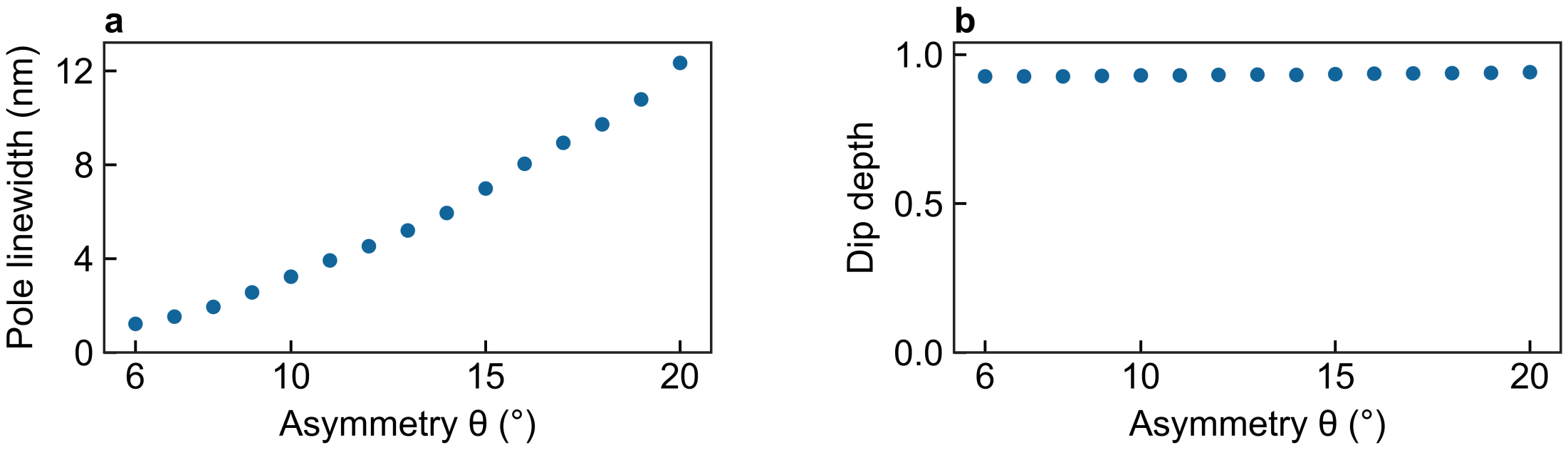

**Fig. S1.** Equivalent pole linewidth (a) and background-subtracted dip depth (b) under $x$-polarized incidence as functions of the arc-length asymmetry angle $\theta$ for aligned-gap rings.

Figure S2 shows 121 normal-incidence full-wave transmission spectra spanning different arc-length asymmetries and twist angles. Within the plotted 1550–1750 nm range, none of the 11 $x$-polarized spectra at $\theta = 0$ shows a discernible interior resonant dip. Breaking the equal-arc condition produces resonant dips across multiple twist angles, consistent with the normal-incidence radiation selection rule.

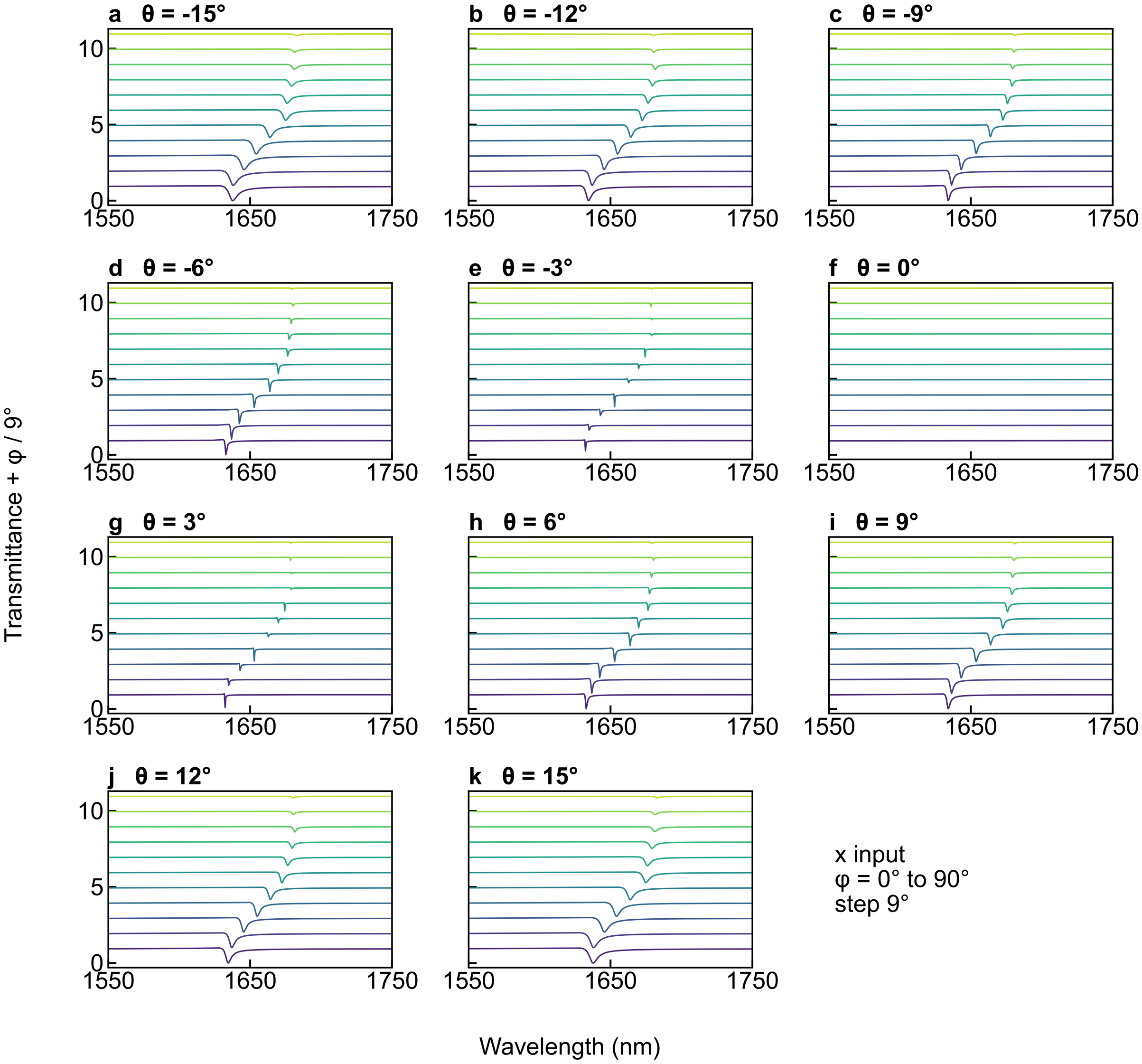

**Fig. S2.** Normal-incidence transmission spectra across arc-length asymmetry and twist angles. Each panel fixes $\theta$ at one value. Panels (a–k) span −15° to 15° in steps of 3°. In each panel, the 11 *x*-polarized spectra from bottom to top correspond to $\varphi = 0°$ to 90° in steps of 9°, vertically offset by $\varphi/9°$. All 121 spectra are plotted over 1550–1750 nm.

## S2 Full-wave outgoing complex fields and effective-field model

### *S2.1 Zeroth-order electromagnetic fields and traveling-wave separation*

On a unit-cell monitor plane in homogeneous air, let $\boldsymbol{\rho} = (x, y)$ denote the in-plane coordinates, $\mathcal{A} = p^2$ the unit-cell area, and $F$ any tangential electric- or magnetic-field component. Let $\mathbf{G}_{\text{rec}}$ denote a reciprocal-lattice vector. At a fixed in-plane wavevector, the field factors into a Bloch phase times a cell-periodic function. Multiplying by the inverse Bloch factor and integrating over one unit cell isolates the zeroth-order component via reciprocal-lattice orthogonality.

$$F(\boldsymbol{\rho}, z) = e^{i\mathbf{k}_{\parallel}\cdot\boldsymbol{\rho}} \sum_{\mathbf{G}_{\text{rec}}} F_{\mathbf{G}_{\text{rec}}}(z) e^{i\mathbf{G}_{\text{rec}}\cdot\boldsymbol{\rho}}, \qquad F_0 = \frac{1}{\mathcal{A}} \int_{\text{cell}} F\, e^{-i\mathbf{k}_{\parallel}\cdot\boldsymbol{\rho}}\, d^2\boldsymbol{\rho}. \tag{S2-1}$$

The zeroth-order tangential fields $\mathbf{e} = (E_{0x}, E_{0y})^{\mathsf{T}}$ and $\mathbf{h} = (H_{0x}, H_{0y})^{\mathsf{T}}$ from Eq. (S2-1) contain both forward- and backward-propagating waves. Define $k_0 = 2\pi f/c_0$, $k_z = \sqrt{k_0^2 - |\mathbf{k}_{\parallel}|^2} > 0$, and $c_z = k_z/k_0$. At nonzero in-plane wavevectors, let $\hat{\mathbf{u}} = \mathbf{k}_{\parallel}/|\mathbf{k}_{\parallel}|$ and

$\hat{\mathbf{v}} = \hat{\mathbf{z}} \times \hat{\mathbf{u}}$; tangential electric fields along $\hat{\mathbf{u}}$ and $\hat{\mathbf{v}}$ correspond to the TM and TE components, respectively, with projection operators

$$\mathbf{P} = \hat{\mathbf{u}}\hat{\mathbf{u}}^{\mathsf{T}} = \frac{\boldsymbol{\kappa}\boldsymbol{\kappa}^{\mathsf{T}}}{|\boldsymbol{\kappa}|^2}, \qquad \mathbf{P}_\perp = \mathbf{I} - \mathbf{P}, \qquad \mathbf{P}\mathbf{P}_\perp = 0. \tag{S2-2}$$

For propagation sign $\sigma = \pm 1$, Maxwell's equations give $\mathbf{H} = \mathbf{k} \times \mathbf{E}/(\mu_0\omega)$ and $\mathbf{k} \cdot \mathbf{E} = 0$. For a TE wave, the electric field lies entirely in the transverse plane and the transverse magnetic-field magnitude is $c_z|E_{\mathrm{TE}}|/Z_0$. For a TM wave, the longitudinal component is $E_z = -\mathbf{k}_\parallel \cdot \mathbf{e}/(\sigma k_z)$, the total electric-field magnitude is $|E_{\mathrm{TM,t}}|/c_z$, and the magnetic field lies in the transverse plane. Defining $\mathbf{j} = -\hat{\mathbf{z}} \times \mathbf{h} = (H_{0y}, -H_{0x})^{\mathsf{T}}$ yields the tangential admittance relations

$$\mathbf{Y} = \frac{1}{Z_0}\left(c_z\mathbf{P}_\perp + \frac{\mathbf{P}}{c_z}\right), \qquad \mathbf{j}_\sigma = \sigma Y\mathbf{e}_\sigma, \qquad \mathbf{Y}^{-1} = Z_0\left(\frac{\mathbf{P}_\perp}{c_z} + c_z\mathbf{P}\right). \tag{S2-3}$$

Combining $\mathbf{e} = \mathbf{e}_+ + \mathbf{e}_-$ and $\mathbf{j} = \mathbf{Y}(\mathbf{e}_+ - \mathbf{e}_-)$ gives

$$\mathbf{e}_\sigma = 1/2\,(\mathbf{e} + \sigma\mathbf{Y}^{-1}\mathbf{j}). \tag{S2-4}$$

On active monitor planes, choosing the plus sign on the upper side and the minus sign on the lower side extracts the traveling waves propagating away from the structure. For instance, the $x$ component under $\mathbf{Y}^{-1}$ reads $(\mathbf{Y}^{-1}\mathbf{j})_x = (Z_0/c_z)[(1 - k_x^2/k_0^2)H_{0y} + (k_xk_y/k_0^2)H_{0x}]$.

### *S2.2 Finite-window pole extraction and power normalization*

After source turn-off, multiple interior point probes record time series with the same oscillation frequency and decay rate for a given mode. The time series are demodulated and low-pass decimated, after which the matrix pencil method computes the generalized eigenvalues of adjacent delay matrices. For sampling interval $\Delta t$, the undemodulated eigenvalues take the form $z_\ell = \exp[(-\gamma_\ell - i\omega_\ell)\Delta t]$, so $-\log|z_\ell|/\Delta t$ gives the amplitude decay rate, while the frequency is recovered from the phase angle after restoring the demodulation shift. Across adjacent wavevectors, the same modal branch is tracked by frequency continuity and complex probe-amplitude overlap, while the outgoing polarization is obtained from the traveling waves on the monitor planes.

Let $\delta = \omega - \omega_0$, with $t_0$ denoting the source turn-off time and $T$ the end of the recording window. Taking the finite-time Fourier integral of the exponentially decaying signal and omitting a frequency-independent global phase gives the resonant line shape

$$h_0(\omega) = e^{i\delta t_0}\int_0^{T-t_0} e^{(-\gamma+i\delta)t}\,dt = e^{i\delta t_0}\frac{1-e^{(-\gamma+i\delta)(T-t_0)}}{\gamma-i\delta}. \tag{S2-5}$$

For $\gamma > 0$ and $T \to \infty$, Eq. (S2-5) approaches $\frac{\mathrm{e}^{\mathrm{i}\delta t_0}}{\gamma-\mathrm{i}\delta}$. Normalizing the Fourier spectrum of the source time signal by its maximum modulus within the fitting window to obtain $\hat{s}$, and normalizing $h_0/\hat{s}$ in the same manner, yields the dimensionless line shape $h$. Over the frequency samples within wavelength half-width $\Delta\lambda$, the two tangential components share the same pole and kernel function and are fitted separately by complex least squares:

$$e_{\sigma,j}(\omega) = b_{0j} + b_{1j}x + b_{2j}x^2 + R_jh(\omega), \qquad x = \frac{f-f_0}{f_0\,\Delta\lambda/\lambda_0}. \tag{S2-6}$$

Here the quadratic polynomial accounts for the slowly varying scattering background, and $R_j$ is the complex resonant coefficient of the $j$th tangential electric-field component, in the same units as the source-normalized outgoing electric field. Because both components share the same source, reference plane, and time-window normalization, $R_y/R_x$ preserves the amplitude ratio and phase difference of the outgoing modal polarization. The finite-window kernel has a finite limit at the complex pole of the infinite-duration response. The modulus of each fitted coefficient scales with the kernel normalization.

Under the same source normalization, tangential electric and magnetic fields are measured in V/m and A/m, the vacuum wave impedance $Z_0$ in $\Omega$, and the admittance matrix in S. From the time-averaged Poynting vector, the outgoing power per unit cell on one side is $\mathcal{A}\,\mathrm{Re}(\mathbf{e}_\sigma^\dagger \mathbf{Y}\mathbf{e}_\sigma)/2$, with normal-power weights $c_z$ and $1/c_z$ for the TE and TM electric-field intensities, respectively. Taking the positive square roots of these weights on the two orthogonal projectors in the laboratory tangential basis defines the dimensionless transformation matrix $W$:

$$\mathcal{P}_\sigma = \frac{\mathcal{A}}{2Z_0}\|\mathbf{W}\mathbf{e}_\sigma\|^2, \qquad \mathbf{W} = \sqrt{c_z}\,\mathbf{P}_\perp + \frac{\mathbf{P}}{\sqrt{c_z}}, \qquad \mathbf{W}^{-1} = \frac{\mathbf{P}_\perp}{\sqrt{c_z}} + \sqrt{c_z}\,\mathbf{P}. \tag{S2-7}$$

At the $\Gamma$ point, both power weights approach unity, so $\mathbf{W}(0) = \mathbf{W}^{-1}(0) = \mathbf{I}$ and $\mathbf{W} = \mathbf{I} + O(|\boldsymbol{\kappa}|^2)$. The common factor $\sqrt{\mathcal{A}/(2Z_0)}$ cancels upon normalizing the polarization direction.

The polarization direction in the power basis is obtained from the upper complex resonant coefficients $\mathbf{R}_\uparrow = (R_x, R_y)^\mathsf{T}$. The direction of $\mathbf{W}\mathbf{R}_\uparrow$ is that of $\mathbf{d}_\uparrow$ in Eq. (4) of the main text, up to an overall modal phase. Choosing the reference amplitude decay rate $\gamma_\mathrm{s} = 10^9\,\mathrm{s}^{-1}$, we calibrate the vector magnitude using the total decay rate extracted from the post-turn-off time series. At wavevectors where the upper outgoing field is nonzero, the dimensionless effective field is defined as

$$\mathbf{g} = \sqrt{\frac{2\gamma}{\gamma_\mathrm{s}}}\,\frac{\mathbf{W}\mathbf{R}_\uparrow}{\|\mathbf{W}\mathbf{R}_\uparrow\|}, \qquad \mathbf{e}_\mathrm{eff} = \mathbf{W}^{-1}\mathbf{g}, \qquad 2\gamma = \gamma_\mathrm{s}\|\mathbf{g}\|^2. \tag{S2-8}$$

Here $|g_j|^2/\|\mathbf{g}\|^2$ is the fraction of upper outgoing power in the $j$th power-normalized orthogonal component, and $\mathbf{e}_\mathrm{eff}$ preserves the component ratio and phase difference of the actual tangential electric field. The modulus of the effective field is calibrated by the total decay rate $\gamma = \gamma_\mathrm{r} + \gamma_\mathrm{i}$. For an isolated definite-parity mode with midplane mirror symmetry, the upper and lower sides each carry half of the radiated power; if internal loss vanishes, $\mathbf{g}$ differs from $\sqrt{2/\gamma_\mathrm{s}}\,\mathbf{d}_\uparrow$ only by a global phase.

Within the spectral band studied, symmetry decouples the $\Gamma$-point mode of the equal-arc structure from the zeroth-order radiation channels, so the odd-order expansion of the effective field satisfies $\mathbf{g}(0) = 0$.

### *S2.3 Extracting the polarization major axis from full-wave complex amplitudes*

Take $\boldsymbol{\kappa} = (0.03, 0.04)$ in the 60° configuration as an example. At 177.918373 THz, the monitor frequency closest to the pole, the upper zeroth-order tangential electric and magnetic fields under identical source normalization are $(0.129040 - 0.309700i,\ 0.269068 - 0.557879i)$ V/m and $(-0.00071908 + 0.00148163i,\ 0.00034584 - 0.00082375i)$ A/m, respectively. Equations (S2-3) and (S2-4) give the upward-propagating wave at this frequency as $(0.129436 - 0.309558i,\ 0.269779 - 0.557563i)$ V/m.

The interior probe time series yield $f_0 = 177.9198484$ THz and $\gamma = 2.4920221 \times 10^9\,\mathrm{s}^{-1}$, corresponding to a vacuum wavelength $\lambda_0 = 1684.9860$ nm and time-domain quality factor $Q = 224296$. Over 40 frequency samples within ±2 nm around this wavelength, Eq. (S2-6) separates the background and resonant responses; the upper complex resonant coefficients and the power transformation matrix at the pole frequency are

$$\mathbf{R}_\uparrow = \begin{pmatrix} -0.006146 - 0.160542i \\ -0.043346 - 0.597650i \end{pmatrix}, \qquad \mathbf{W} = \begin{pmatrix} 0.999715 & 0.000980 \\ 0.000980 & 1.000286 \end{pmatrix}. \tag{S2-9}$$

At the pole frequency, $c_z = 0.9979611$. Scaling the power-normalized complex direction via Eq. (S2-8) gives $\mathbf{g} = (-0.022245 - 0.579238i, -0.155935 - 2.150283i)^\mathsf{T}$ with squared norm $\|\mathbf{g}\|^2 = 4.9840442$, and transforming back to the tangential electric-field basis gives $\mathbf{e}_\mathrm{eff} = (-0.022099 - 0.577297i, -0.155869 - 2.149102i)^\mathsf{T}$. Evaluating the Stokes parameters from the intensity difference and mutual complex product of the two components and normalizing by the total tangential intensity (Eq. (S3-1)) yields $(s_1, s_2, s_3) = (-0.865871, 0.499977, -0.017075)$. The major-axis angle $\psi = \frac{1}{2}\mathrm{atan2}(s_2, s_1)$ is $74.9984^\circ$.

### *S2.4 Wavevector expansions of the effective complex field and resonant frequency*

At a fixed twist angle, let $X = \kappa_x/0.1$ and $Y = \kappa_y/0.1$. By two-fold rotational symmetry, the effective field is expanded in wavevector monomials of odd total degree and the resonant frequency in monomials of even total degree, where $M_{ij}$ are two-component complex coefficients and $F_{ij}$ are real coefficients in THz. Rescaling derivatives from the normalized coordinates to $\boldsymbol{\kappa}$ gives the first-order field matrix $\mathbf{A}$:

$$\mathbf{g} = \sum_{i+j\ \mathrm{odd}} M_{ij} X^i Y^j, \qquad f_{\mathrm{THz}} = \sum_{i+j\ \mathrm{even}} F_{ij} X^i Y^j, \qquad \mathbf{A} = 10\,[\,M_{10}\ \ M_{01}\,]. \tag{S2-10}$$

Because independent full-wave simulations carry arbitrary global phases, unit phase factors $\eta_j$ are introduced to align the complex directions across sample points. Let $B_j$ denote the row vector of all odd-degree monomials at sample $j$; residuals are weighted by the inverse effective-field modulus, with a lower bound on the denominator of $\sqrt{2 \times 10^5/10^9}$:

$$\min_{M,|\eta_j|=1} \sum_j w_j^2 \, \| B_j M - \eta_j \mathbf{g}_j^{\mathsf{T}} \|^2, \qquad w_j = \frac{1}{\max(\|\mathbf{g}_j\|, \sqrt{2 \times 10^5/10^9})}. \tag{S2-11}$$

The odd polynomial order is selected among degrees 3, 5, 7, and 9. After grouping half-turn-related wavevectors, we hold out three spatial subsets in turn for the 45° and 60° grids and one spatial subset for each of the remaining nine twist angles. Each candidate order is scored by the root-mean-square base-10 logarithm of the ratio between predicted and time-domain $Q$ on the held-out points, plus the square root of one minus the median power-basis polarization fidelity. Polarization fidelity is the squared modulus of the inner product between normalized complex vectors. After selecting the order with the minimum total score, we solve Eq. (S2-11) using all calibration points and fit the resonant frequency with a real even-order polynomial. With frequency expressed in Hz, the frequency, decay rate, and quality factor at nonzero-field points satisfy

$$f_0 = 10^{12} f_{\mathrm{THz}}\ \mathrm{Hz}, \quad \gamma = \frac{\gamma_{\mathrm{s}}}{2} \|\mathbf{g}\|^2, \quad Q = \frac{\omega_0}{2\gamma} = \frac{\pi f_0}{\gamma}. \tag{S2-12}$$

Table S1 lists the number of calibration samples and polynomial orders for the 11 twist angles. The effective field, pole frequency, and $Q$ can be reconstructed via Eqs. (S2-10)–(S2-12).

**Table S1.** Polynomial calibration parameters for the upper effective field and resonant frequency.

| Twist angle $\varphi$ (°) | Calibration points $N$ | Max field order $m$ | Max frequency order $n$ |
| --- | --- | --- | --- |
| 0 | 125 | 5 | 4 |
| 36 | 105 | 3 | 2 |
| 45 | 524 | 9 | 6 |
| 54 | 314 | 5 | 4 |
| 60 | 524 | 9 | 6 |
| 66 | 500 | 5 | 4 |
| 69 | 895 | 7 | 6 |
| 72 | 141 | 7 | 6 |
| 78 | 1014 | 7 | 6 |
| 84 | 150 | 9 | 6 |
| 90 | 715 | 5 | 4 |

Figure S3 compares spatially interpolated discrete full-wave $Q$ distributions with continuous effective-field reconstructions side by side. Both sets of maps show the high-$Q$ ridge rotating and bending with twist angle before forming local peaks on its two flanks. Figure S4 shows the polarization major axes around the $\Gamma$ point and within the positive off-$\Gamma$ high-$Q$ peak region over the same full-wave sampling range.

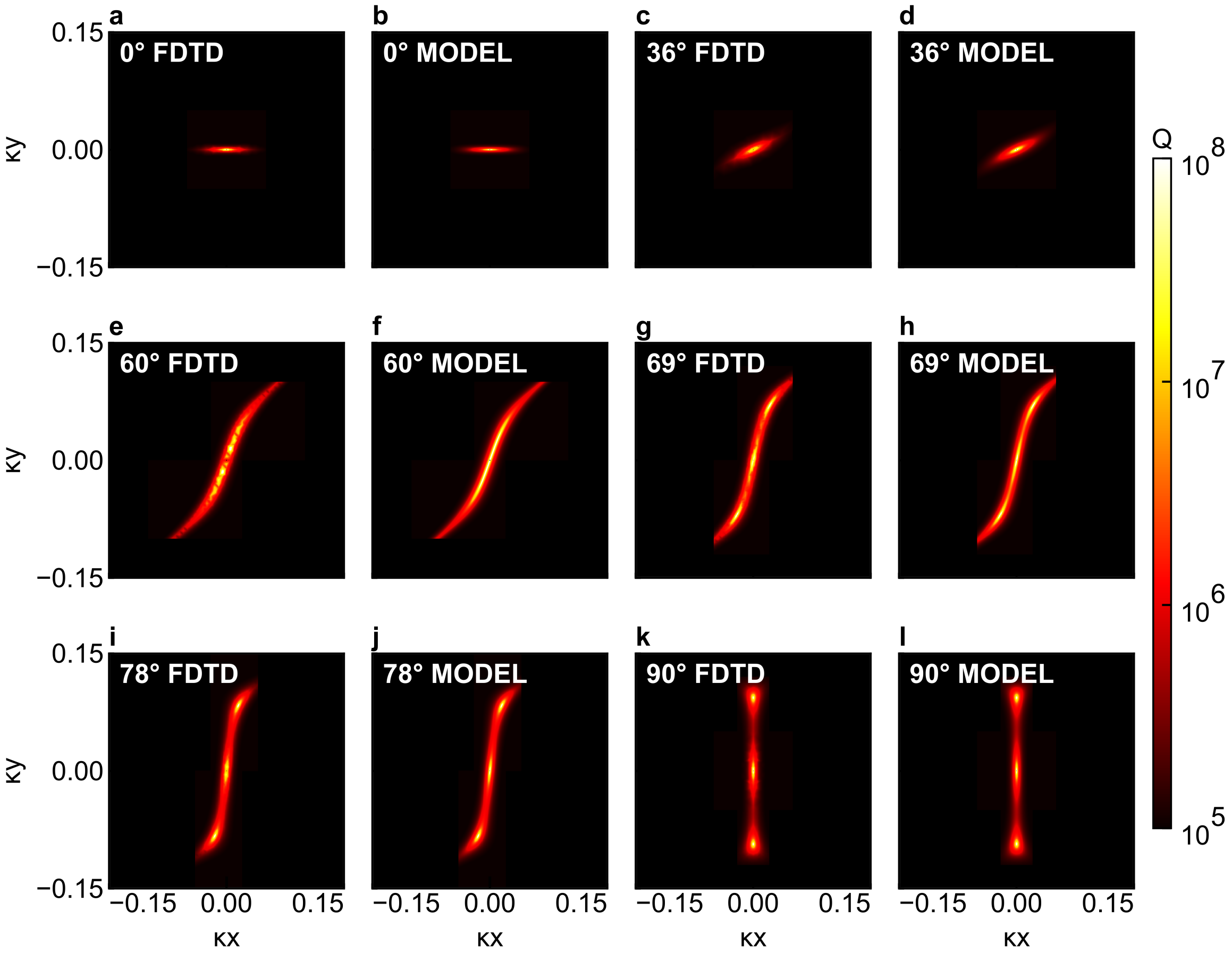

**Fig. S3.** Full-wave $Q$ distributions and model reconstructions for equal-arc double rings. Panels (a–l) are grouped in pairs for twist angles of 0°, 36°, 60°, 69°, 78°, and 90°, comparing spatial interpolation of full-wave samples (left, labeled "FDTD") with the two-dimensional complex-field model of the same configuration (right, labeled "MODEL"). Both wavevector coordinates span −0.15 to 0.15. The four order-of-magnitude anchor ticks on the colorbar are equally spaced, with $Q$ colored linearly between adjacent anchors. The 60° panel uses 524 upper-side samples extended by two-fold rotational symmetry; black includes both unsampled regions and the lowest color level.

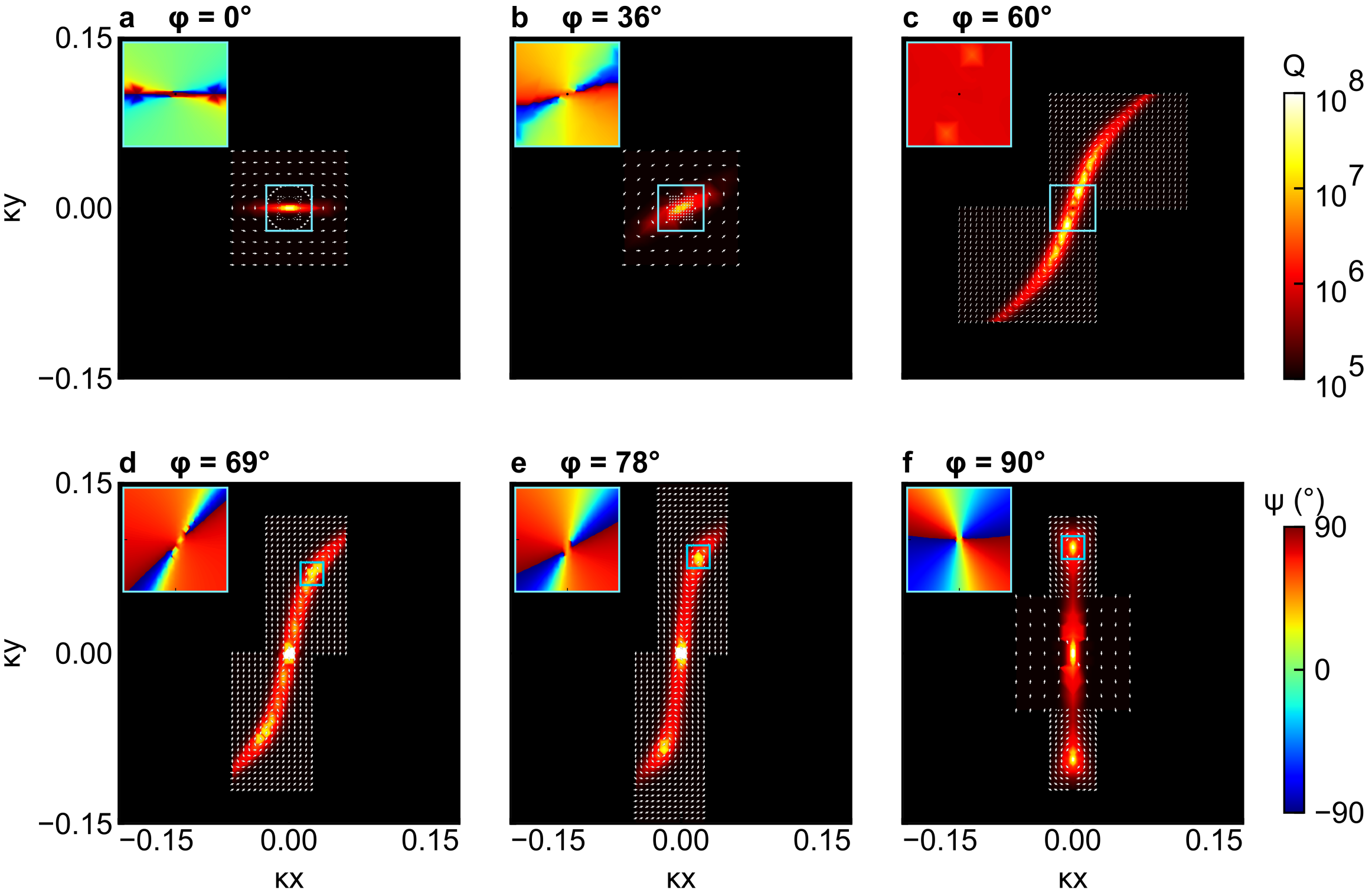

**Fig. S4.** Full-wave $Q$ distributions and local polarization major axes. Panels (a–f) follow the same twist-angle sequence as Fig. S3. Upper-left insets show the laboratory tangential electric-field major-axis angle $\psi$ within the cyan box, sharing a common polarization-angle colorbar. Panels (a–c) zoom into the Γ neighborhood over −0.02 to 0.02 in both coordinates, with $\psi$ interpolated from upper full-wave Stokes parameters; panels (d–f) zoom into positive off-Γ windows spanning −0.01 to 0.01 relative to each window center. Main panels use the $Q$ colorbar.

### *S2.5 Destructive radiative interference at finite wavevectors and outward shift of high-Q peaks*

Under the polynomial phase gauge fixed by Eq. (S2-11), we decompose the two-dimensional effective field as $\mathbf{g} = \mathbf{g}_1 + \mathbf{g}_h$, where $\mathbf{g}_1 = \mathbf{A}\boldsymbol{\kappa}$ and $\mathbf{g}_h$ contains $\mathbf{g}^{(3)}$ from Eq. (9) of the main text and all higher odd-order terms. Along a given direction, the norm of the first-order field is proportional to the wavevector radius, while the total decay rate at finite wavevectors is determined by the squared norm of the sum over all orders. Since $Q = \frac{\omega_0}{2\gamma}$, local minima of $\gamma/\omega_0$ within the two-dimensional calibration domain locate the off-Γ model peaks, whose radius is denoted by $r = |\boldsymbol{\kappa}|$:

$$\frac{2\gamma}{\gamma_{\mathrm{s}}} = \|\mathbf{g}_1\|^2 + \|\mathbf{g}_h\|^2 + 2\mathrm{Re}(\mathbf{g}_1^\dagger \mathbf{g}_h), \qquad R = \frac{\|\mathbf{g}_1 + \mathbf{g}_h\|}{\|\mathbf{g}_1\|}. \tag{S2-13}$$

At wavevectors where both the first-order and higher-order fields are nonzero, amplitude matching between the two contributions is measured by their norm ratio $\xi$, and their directional coherence by the normalized inner-product real part $\chi$:

$$\xi = \frac{\|\mathbf{g}_h\|}{\|\mathbf{g}_1\|}, \chi = \frac{\mathrm{Re}(\mathbf{g}_1{}^\dagger \mathbf{g}_h)}{\|\mathbf{g}_1\| \|\mathbf{g}_h\|} \tag{S2-14}$$

Dividing Eq. (S2-13) by the squared norm of the first-order field rearranges the squared residual amplitude ratio into the sum of two non-negative terms:

$$R^2 = 1 + \xi^2 + 2\xi\chi = (1 - \xi)^2 + 2\xi(1 + \chi) \tag{S2-15}$$

The first term vanishes when the two norms are equal, and the second vanishes when the two complex vectors are antiparallel in the common power basis. Strong cancellation at finite wavevectors requires both conditions to be nearly satisfied at the same point.

Taking the 66° model peak as an example, $\|\mathbf{g}_1\| = 1.288294$ and $\|\mathbf{g}_h\| = 1.286546$, with coherent cross term $-3.313152$. Along the respective peak directions of the six configurations at the common radius $r = 0.070$, the two fields are already nearly antiparallel ($\chi < -0.9994$), whereas $\xi$ decreases monotonically from 1.101 to 0.565 as the twist angle increases from 66° to 90°. Under this fitted gauge, the equal-norm position therefore shifts outward with twist, while both the peak location and the residual norm ratio $R$ remain invariant under smooth even-parity global phase transformations of the effective field. The discrete sample with maximum $Q$ along each full-wave ray likewise shifts outward with twist angle (Fig. S5c), and Fig. S5d plots the residual amplitude after cancellation at each model peak.

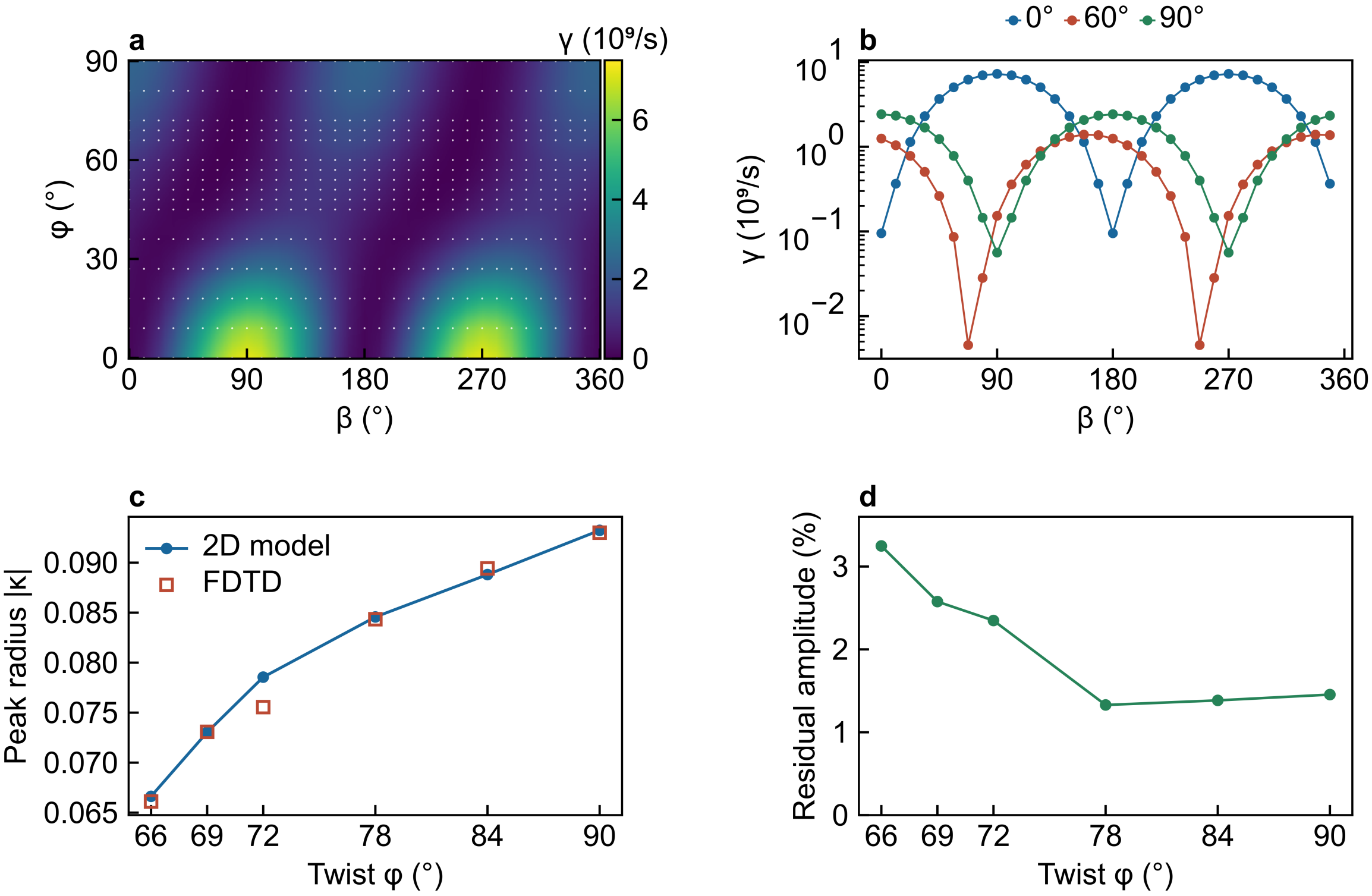

**Fig. S5.** Effect of coplanar twisting on near-Γ loss directionality and off-Γ high-$Q$ peaks. (a) Decay rate $\gamma$ along the $r = 0.01$ loop; white dots mark 512 full-wave nodes across 16 twist angles, and the background color is bilinearly interpolated between adjacent angles with periodic closure in azimuth. (b) Full-wave angular decay profiles at 0°, 60°, and 90°. (c) Peak radii from the model (labeled "2D model") compared with discrete full-wave peak positions ("FDTD"). (d) Residual amplitude after coherent superposition of first-order and higher-order fields at each model peak, normalized by the first-order field norm.

**Table S2.** Positive off-Γ high-$Q$ peaks and cancellation between first-order and higher-order fields. Azimuth $\beta$ is measured from the positive $\kappa_x$ axis. Model radius is the distance from Γ to the two-dimensional extremum, and the full-wave radius is the distance from Γ to the discrete sample with maximum time-domain $Q$ along the corresponding ray. Quantities $\xi$, $\chi$, and $R$ are evaluated at the model peak summit, and the last column gives the equal-norm radius along the same azimuth.

| $\varphi$ (°) | $\beta$ (°) | Model radius | Full-wave radius | $\xi$ | $\chi$ | $R$ (%) | $\xi = 1$ radius |
| --- | --- | --- | --- | --- | --- | --- | --- |
| 66 | 71.57 | 0.06663 | 0.06611 | 0.998644 | −0.999473 | 3.248 | 0.066676 |
| 69 | 73.28 | 0.07304 | 0.07308 | 0.999131 | −0.999668 | 2.577 | 0.073071 |
| 72 | 75.35 | 0.07855 | 0.07555 | 0.999264 | −0.999724 | 2.348 | 0.078581 |
| 78 | 79.77 | 0.08457 | 0.08434 | 0.999733 | −0.999912 | 1.330 | 0.084581 |
| 84 | 84.50 | 0.08881 | 0.08942 | 0.999731 | −0.999904 | 1.385 | 0.088819 |
| 90 | 90.00 | 0.09323 | 0.09300 | 0.999616 | −0.999894 | 1.455 | 0.093251 |

# S3 Topological transitions on a fixed loop and circular polarization singularities

## *S3.1 Circular-polarization decomposition and zero crossings across a fixed loop*

Take the laboratory tangential field $\mathbf{e}_{\mathrm{eff}} = (E_x, E_y)^{\mathrm{T}} = \mathbf{W}^{-1}\mathbf{g}$, omitting the scalar amplitude factor shared by both components. Over one optical cycle, the second-moment matrix of the electric-field vector is proportional to $\mathrm{Re}(\mathbf{e}_{\mathrm{eff}}\mathbf{e}_{\mathrm{eff}}{}^{\dagger})$, whose eigenvector associated with the larger eigenvalue gives the major axis of the polarization ellipse. Writing the total intensity as $S_0 = |E_x|^2 + |E_y|^2$, we define

$$S_1 = |E_x|^2 - |E_y|^2, \qquad S_2 = 2\mathrm{Re}(E_x^* E_y), \qquad S_3 = 2\mathrm{Im}(E_x^* E_y). \tag{S3-1}$$

The diagonal difference and off-diagonal element of this real matrix are $S_1$ and $S_2/2$, respectively. The major-axis angle satisfies $\psi = \frac{\arg Z}{2}$, where $Z = S_1 + iS_2$ and $\psi$ has period $\pi$. For $j = 1,2,3$, the normalized Stokes parameters are $s_j = \frac{S_j}{S_0}$. Using the main-text convention for the unnormalized circular components, we write

$$c_{\pm} = E_x \pm iE_y, \qquad E_x = \frac{c_+ + c_-}{2}, \qquad E_y = \frac{c_+ - c_-}{2i}. \tag{S3-2}$$

Expanding the product and squared moduli of the two circular components gives

$$Z = c_+ c_-^* = (E_x + iE_y)(E_x^* + iE_y^*) = S_1 + iS_2, \qquad |c_{\pm}|^2 = S_0 \mp S_3. \tag{S3-3}$$

Thus, the major-axis azimuth equals half the phase difference between the two circular components. When $S_0 > 0$ and $c_+ = 0$, $s_3 = +1$; when $c_- = 0$, $s_3 = -1$. Both cases represent pure circular polarization with $Z = 0$ and an undefined major axis. Along a counterclockwise closed loop $C$ on which $Z$ vanishes nowhere, setting $w_{\pm} = \frac{\Delta_C \arg c_{\pm}}{2\pi}$ gives the winding number $q_C$ and the local angular rate in Eqs. (5)–(8) of the main text:

$$q_C = \frac{\Delta_C \psi}{2\pi} = \frac{\Delta_C \arg Z}{4\pi} = \frac{w_+ - w_-}{2}, \qquad \frac{\partial \psi}{\partial \beta} = \frac{1}{2}\mathrm{Im}(\frac{\partial_\beta c_+}{c_+} - \frac{\partial_\beta c_-}{c_-}). \tag{S3-4}$$

Any point-by-point global phase cancels in $Z$. Full-wave winding numbers can therefore be computed directly from $Z$ at each sample by summing the principal-value phase differences $\arg(Z_{j+1}Z_j^*)$ sequentially around the closed loop, including the closing segment from the last point back to the first. When comparing the individual phase winding numbers of the two components, a smooth global gauge is adopted in the model, whereas local full-wave loops use the component remaining nonzero within the disk as phase reference.

The topological transitions examined here are defined by the polarization winding number on a specified finite loop in momentum space. Between adjacent twist-angle nodes of the upper-side model, the relative global phase is determined from the complex-field inner product $h = \sum_j \mathbf{g}_{\mathrm{L},j}^{\dagger}\mathbf{g}_{\mathrm{R},j}$ over the positive semicircle at $r = 0.01$. Multiplying the right-hand node by $\exp[-i\mathrm{arg}h]$, we linearly interpolate $\mathbf{g}$ and the frequency and map back to the tangential field via $\mathbf{W}^{-1}$. Critical twist angles $\varphi$ and crossing azimuths $\beta$ on the fixed loop satisfy $\mathrm{Re}c_{\pm}(\varphi,\beta) = \mathrm{Im}c_{\pm}(\varphi,\beta) = 0$ with the other circular component remaining nonzero at the crossing.

Figure S6a shows the minimum moduli $m_{\pm}(\varphi) = \min_{\beta}|c_{\pm}(\varphi,\beta)|$ over the positive semicircle. In the continuous model constructed from the 11 upper-side nodes, $c_+$ crosses zero at $(\varphi,\beta) = (59.4733°, 69.6172°)$ where $|c_-| = 0.04046$, and $c_-$ crosses zero at $(61.1666°, 72.2301°)$ where $|c_+| = 0.03934$. In-plane two-fold rotation maps each zero to the opposite wavevector. As the twist angle increases, the two C points in each pair cross the fixed circle outward at the same twist angle: $w_+$ first changes from +1 to −1, followed by $w_-$ changing from −1 to +1. By Eq. (S3-4), the loop major-axis winding number $q_C$ evolves sequentially from +1 through 0 to −1 (Fig. S6b,c).

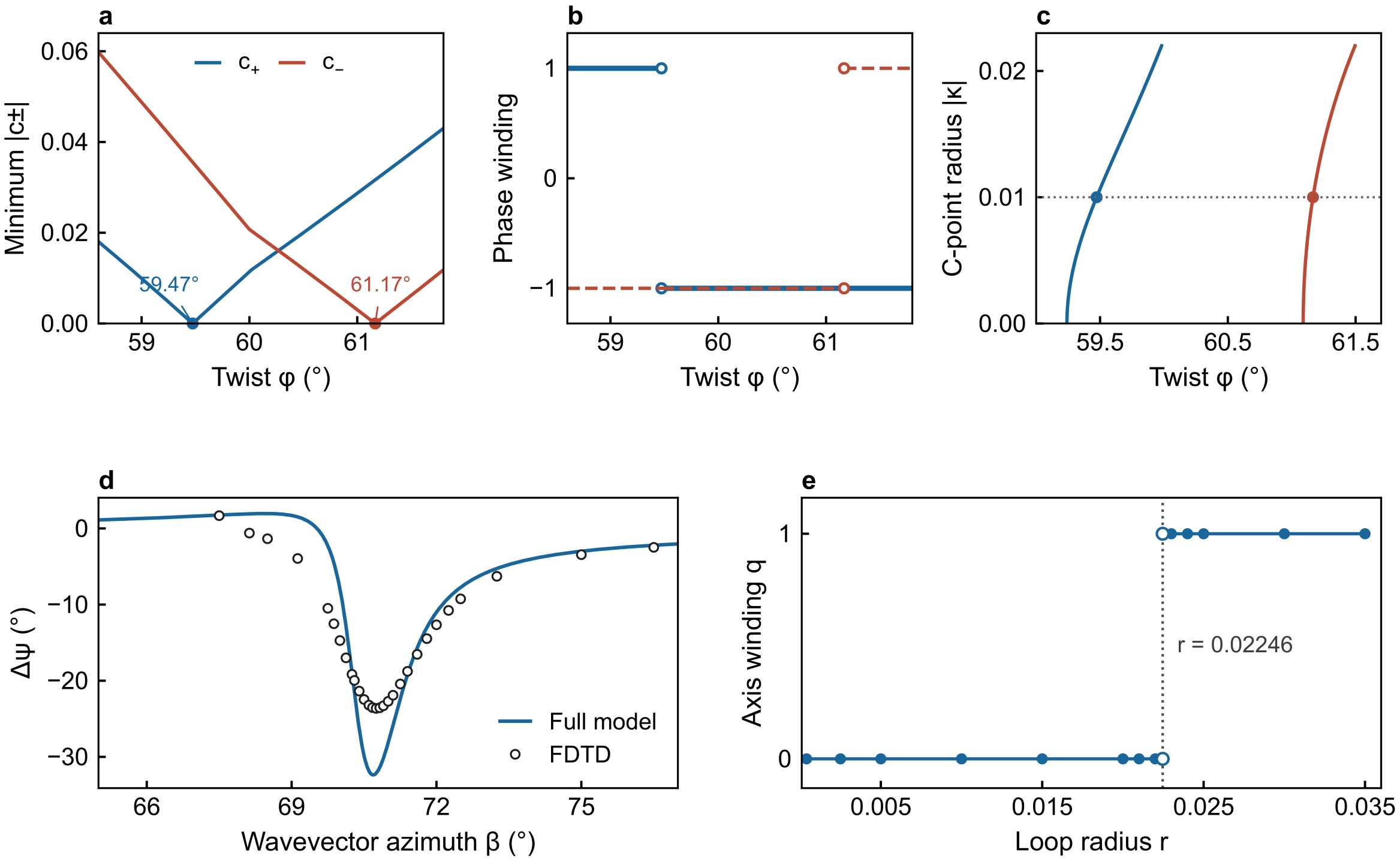

**Fig. S6.** Zero crossings of circular polarization components across the fixed loop and major-axis rotation at 60°. (a) Minimum moduli of the two circular components on the positive semicircle of radius 0.01, with filled circles marking complex zeros. (b) Phase winding numbers of the two components along the counterclockwise closed loop; open endpoints denote undefined winding at zero crossings. (c) Radial migration of the two C-point branches, with the horizontal dotted line marking the fixed loop radius. (d) Signed major-axis rotation $\Delta\psi$ relative to $\beta = 0°$ along the loop at 60°, comparing the full model (solid curve) with full-wave samples (open circles, labeled "FDTD"). (e) Major-axis winding number $q_C$ (labeled $q$) of the full model as a function of loop radius $r$, where the vertical dotted line marks the radius of a C-point pair.

Along the same $r = 0.01$ loop, 32-point full-wave fields yield polarization winding numbers of +1 at 0° and −1 at 90°, whereas an independent 65-point full-wave calculation for the 60° configuration between the two model crossings yields a winding number of 0.

Near the 71° azimuth in the 60° configuration, the major axis in both the full model and the full-wave field first rotates toward decreasing $\psi$ and then reverses direction (Fig. S6d). As the loop radius expands past $r \simeq 0.02246$, the integration circle crosses a pair of C points of topological index +1/2 each, and the full-model loop winding number jumps from 0 to +1; when the loop passes directly through the C points, the winding number is undefined (Fig. S6e).

### *S3.2 Flanking circular polarization singularities and topological charge redistribution*

Near an isolated zero of $c_{\pm}$, taking the non-vanishing circular component as phase reference defines $\rho_{\pm} = c_{\pm}/c_{\mp}$, from which we evaluate the local Jacobian of $(\mathrm{Re}\rho_{\pm}, \mathrm{Im}\rho_{\pm})$ with respect to $(\kappa_x, \kappa_y)$. For a non-degenerate zero, the sign of the determinant equals the phase winding number of the complex ratio around a small counterclockwise circle. By Eq. (S3-4), the topological index is $+1/2$ times that winding number for a positive-component zero and $-1/2$ times that winding number for a negative-component zero. Because an in-plane half-turn preserves local loop orientation, each root on the positive flank carries the same topological index as its partner at the opposite wavevector. Table S3 lists the model roots within the high-Q strip on the positive side. No off-Γ roots are detected within the strip at 0°, 36°, 45°, or 54°.

**Table S3.** Model C points of the tangential field within the high-*Q* strip on the positive side. Coordinates are dimensionless $(\kappa_x, \kappa_y)$; local small-circle integration around each root yields a topological index of +1/2.

| **Twist angle** | $c_- = 0, s_3 = -1$ | $c_+ = 0, s_3 = +1$ |
| --- | --- | --- |
| 60° | None | (0.007736, 0.021088) |
| 66° | (0.020096, 0.061859) | (0.021896, 0.064329) |
| 69° | (0.020136, 0.068814) | (0.021742, 0.070877) |
| 72° | (0.019427, 0.075800) | (0.020181, 0.075999) |
| 78° | (0.014601, 0.082631) | (0.015385, 0.083752) |
| 84° | (0.008171, 0.088079) | (0.008826, 0.088623) |
| 90° | (−0.000335, 0.092908) | (0.000311, 0.093455) |

Provided $Z$ is nonzero everywhere on both the outer boundary and the small central circle, the difference between their winding numbers equals the sum of topological indices of all C points lying between them. The central model circle in Fig. 3a of the main text has radius 0.0004. At 0° and 45°, the central winding number is +1 with no roots on either flank; at 60°, the central winding number is 0 with one +1/2 C point on each flank; and at 66°, 72°, and 90°, the central winding number is −1 with two +1/2 C points on each flank. All three distributions give an outer total winding number of +1. Each outer ellipse has its major axis aligned with the high-*Q* ridge, with semi-major axes of 0.030, 0.030, 0.035, 0.080, 0.090, and 0.105 across the six configurations and a common semi-minor axis of 0.005; along continuously interpolated model boundaries between them, both circular components remain nonzero throughout.

### *S3.3 Complex-field conditions for off-Γ high-Q peaks and C points*

At the positive off-Γ model peak (−0.00000344, 0.09323319) of the 90° configuration, both circular components remain nonzero and the linear-component phase difference $\Delta\varphi = \arg\left(\frac{E_y}{E_x}\right)$ is +4.34°. Their combined intensity is smaller than at either flanking C point, so the corresponding total decay rate is also lower (Table S4), whereas the negatively and positively handed C points are set by complex-amplitude zeros of the negative and positive circular components, respectively.

**Table S4.** Model tangential circular-component intensities and total decay rates at the positive off-Γ high-*Q* peak and flanking C points for the 90° configuration. Intensities follow the dimensionless effective-field scale of Section S2.

| **Location** | $\|c_+\|^2$ | $\|c_-\|^2$ | **Total decay rate** $\gamma$ $(10^6\ \mathrm{s}^{-1})$ |
| --- | --- | --- | --- |
| High-*Q* peak summit | 0.002054 | 0.002295 | 1.082 |
| Negatively handed C point | 0.009240 | 0 | 2.310 |
| Positively handed C point | 0 | 0.008268 | 2.067 |

At the highest-*Q* sample (0, 0.09300) of the original full-wave ray scan, the two circular-component intensities, expressed as fractions of their sum $|c_+|^2 + |c_-|^2$, are 56.25% and 43.75%, respectively. The phase difference of $E_y$ relative to $E_x$ is −9.87°.

Around the two candidate positions in the positive $\kappa_y$ peak region, we computed two 5 × 5 full-wave grids with step size 0.0001 and two 32-point small circles of radius 0.00024, totaling 114 directly solved wavevectors excluded from the global calibration set. Each point was recorded for 1 ps, and the upper tangential field was extracted using a complex-spectrum half-width of 12 nm. At the grid centers for the negatively and positively handed C-point candidates, $s_3$ reaches −0.999990 and +0.999442, with the weaker circular component accounting for only 0.00052% and 0.0279% of the total circular intensity, respectively. Along the counterclockwise small circles, the vanishing component $c_-$ changes phase by $-2\pi$ relative to $c_+$ at the negatively handed root, whereas $c_+$ changes phase by $+2\pi$ relative to $c_-$ at the positively handed root; the corresponding topological index is +1/2 in both cases (Fig. S7).

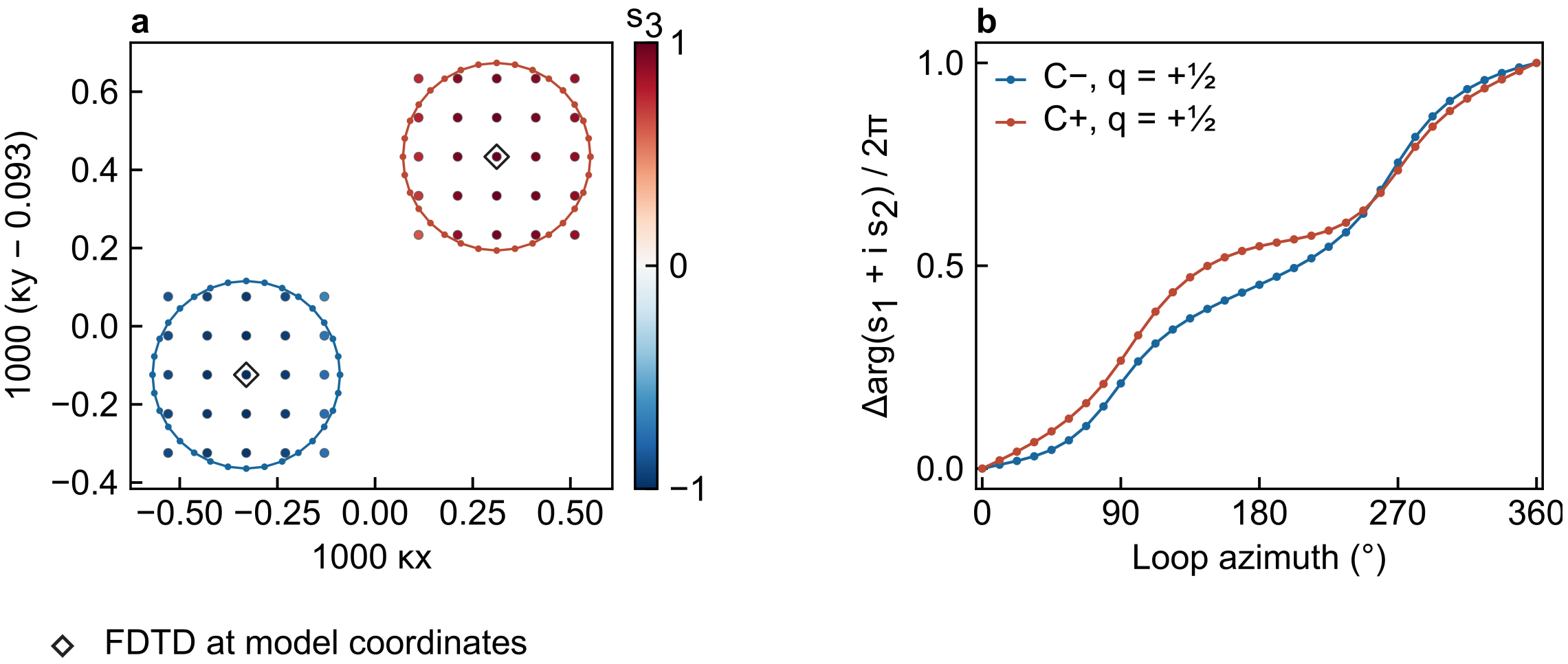

**Fig. S7.** Independent local full-wave loops in the positive $\kappa_y$ peak region at 90°. (a) Handedness $s_3$ across the two local grids and circle points, with open diamonds marking the candidate coordinates at the grid centers (labeled "FDTD at model coordinates"). (b) Cumulative Stokes phase $\frac{\Delta_C \arg Z}{2\pi}$ along both counterclockwise small circles. The final value is 1 for both loops, giving $q_C = +1/2$ (labeled $q$ in the legend).

Within each 5 × 5 grid, the 16 points with the smallest modulus of the circular-component complex ratio are fitted by complex least squares to a six-term local quadratic polynomial. Setting $(u, v) = (\boldsymbol{\kappa} - \boldsymbol{\kappa}_{\mathrm{ctr}})/10^{-4}$ gives

$$\rho_{\pm} = h_0 + h_1 u + h_2 v + h_3 u^2 + h_4 uv + h_5 v^2. \tag{S3-5}$$

Setting both the real and imaginary parts of the complex ratio to zero and transforming the partial derivatives of Eq. (S3-5) back to $\kappa_x, \kappa_y$ coordinates gives Jacobian determinants of $-9.86 \times 10^5$ and $+1.16 \times 10^6$ for the negatively and positively handed roots, respectively.

Local full-wave interpolation locates the roots at (−0.00032980, 0.09287250) and (0.00030237, 0.09342784), separated by $8.4145 \times 10^{-4}$, which differs by 0.65% from the global-model spacing of $8.4694 \times 10^{-4}$. Both roots lie on the equal-amplitude contour $|E_x| = |E_y|$, where the phase difference of $E_y$ relative to $E_x$ is −90° and +90°, respectively (Fig. S8). A 64-point outer circle of radius 0.003 centered at (0, 0.093) around the entire peak region gives $q_C = +1$, equal to the sum of indices of the two independent local loops; all 64 wavevectors on this outer circle are directly computed by full-wave simulations and also participate in the global model calibration.

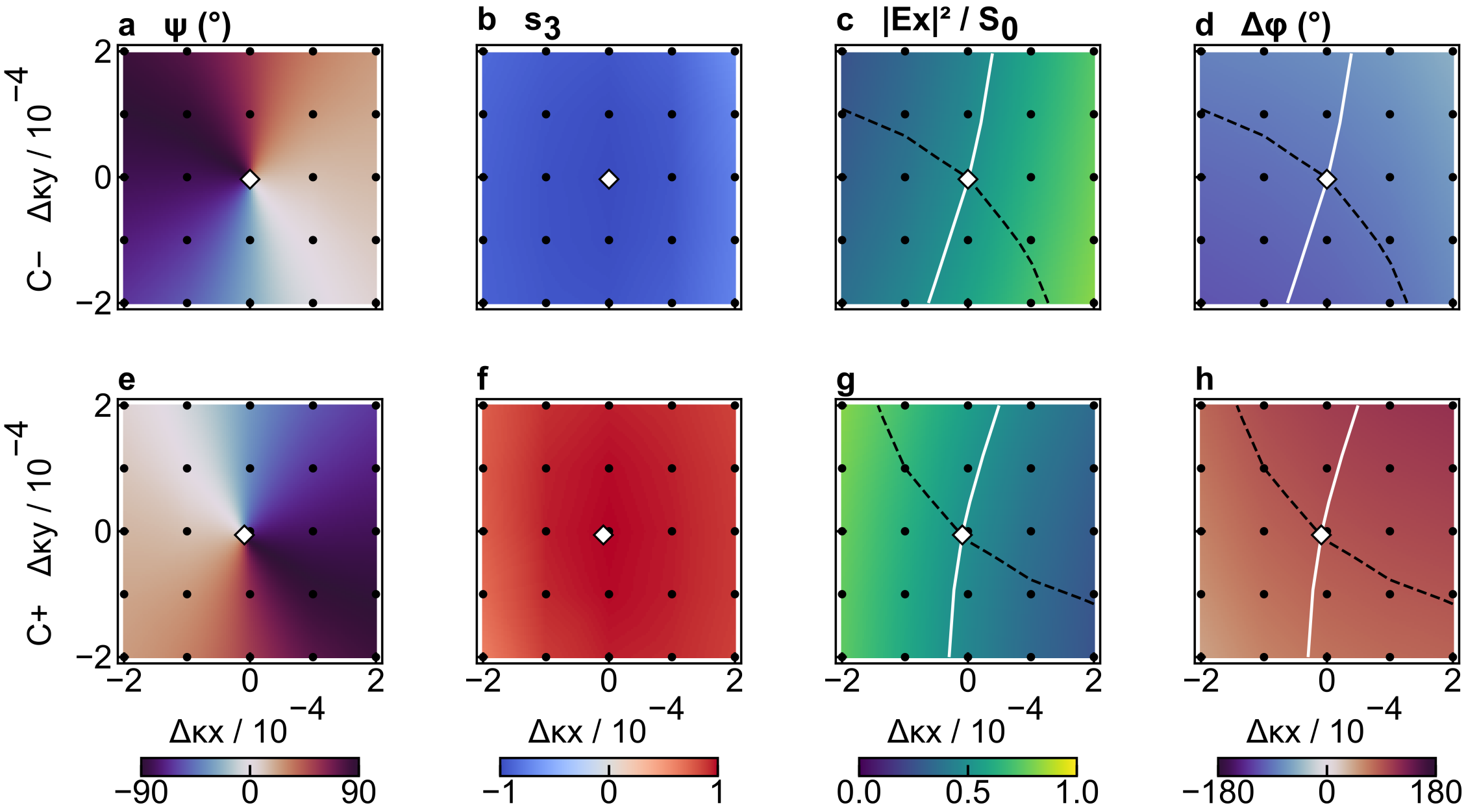

**Fig. S8.** Polarization distributions within the two independent full-wave grids at 90°. Panels (a–d) correspond to the negatively handed candidate (C−) and (e–h) to the positively handed candidate (C+), showing from left to right the major-axis angle $\psi$, normalized handedness $s_3$, x-component intensity fraction $\frac{|E_x|^2}{S_0}$, and phase difference $\Delta\varphi$. Coordinates indicate wavevector offsets relative to each grid center. Black dots mark simulated wavevectors, background color maps are interpolated from normalized Stokes parameters, solid white and dashed black curves mark the equal-amplitude and ±90° phase-difference conditions, respectively, and white diamonds mark the local quadratic-interpolation roots of the complex ratio.

## S4 Loss directionality and polarization major-axis rotation

### *S4.1 Intensity, phase, and winding sense of the shared circular-polarization maps*

Set $\boldsymbol{\kappa} = r\mathbf{n}$ with $\mathbf{n} = (\cos\beta, \sin\beta)^{\mathsf{T}}$. Near Γ, the effective field fitted from finite-wavevector samples expands as $\mathbf{g} = \mathbf{A}\boldsymbol{\kappa} + O(r^3)$. Since $\mathbf{W}^{-1} = \mathbf{I} + O(r^2)$, the tangential electric field shares the same first-order matrix as the effective field. Writing $\mathbf{A}$ in terms of its two columns $(\mathbf{A}_x, \mathbf{A}_y)$, with $A_{ij}$ denoting the entry in row $i$ and column $j$, gives

$$c_{\pm} = rL_{\pm} + O(r^3),\ L_{\pm} = a_{\pm}\cos\beta + b_{\pm}\sin\beta,\ a_{\pm} = A_{xx} \pm \mathrm{i}A_{yx},\ b_{\pm} = A_{xy} \pm \mathrm{i}A_{yy}. \tag{S4-1}$$

Arranging the real and imaginary parts of the two complex coefficients into rows defines two real linear maps from wavevector orientation to the complex plane:

$$\begin{pmatrix} \mathrm{Re}L_{\pm} \\ \mathrm{Im}L_{\pm} \end{pmatrix} = \mathbf{J}_{\pm}\mathbf{n}, \qquad \mathbf{J}_{\pm} = \begin{pmatrix} \mathrm{Re}a_{\pm} & \mathrm{Re}b_{\pm} \\ \mathrm{Im}a_{\pm} & \mathrm{Im}b_{\pm} \end{pmatrix}, \qquad D_{\pm} = \det\mathbf{J}_{\pm} = \mathrm{Im}(a_{\pm}^{*}b_{\pm}). \tag{S4-2}$$

Each matrix $\mathbf{J}_{\pm}$ maps the unit circle onto an origin-centered ellipse. The singular values of the matrix are the ellipse’s semi-axis lengths, and the semi-minor axis sets the minimum modulus of the circular component. The sign of the oriented area $\pi D_{\pm}$ fixes the winding sense of a non-degenerate ellipse (Fig. S9); if $D_{\pm} = 0$, the ellipse degenerates into a line segment or a point. Along a wavevector direction where the first-order term of only one circular component vanishes, the leading-order field tends to circular polarization while higher-order terms set the departure from pure circularity; if both first-order terms vanish simultaneously, the polarization along that direction is set by the lowest non-vanishing higher-order field.

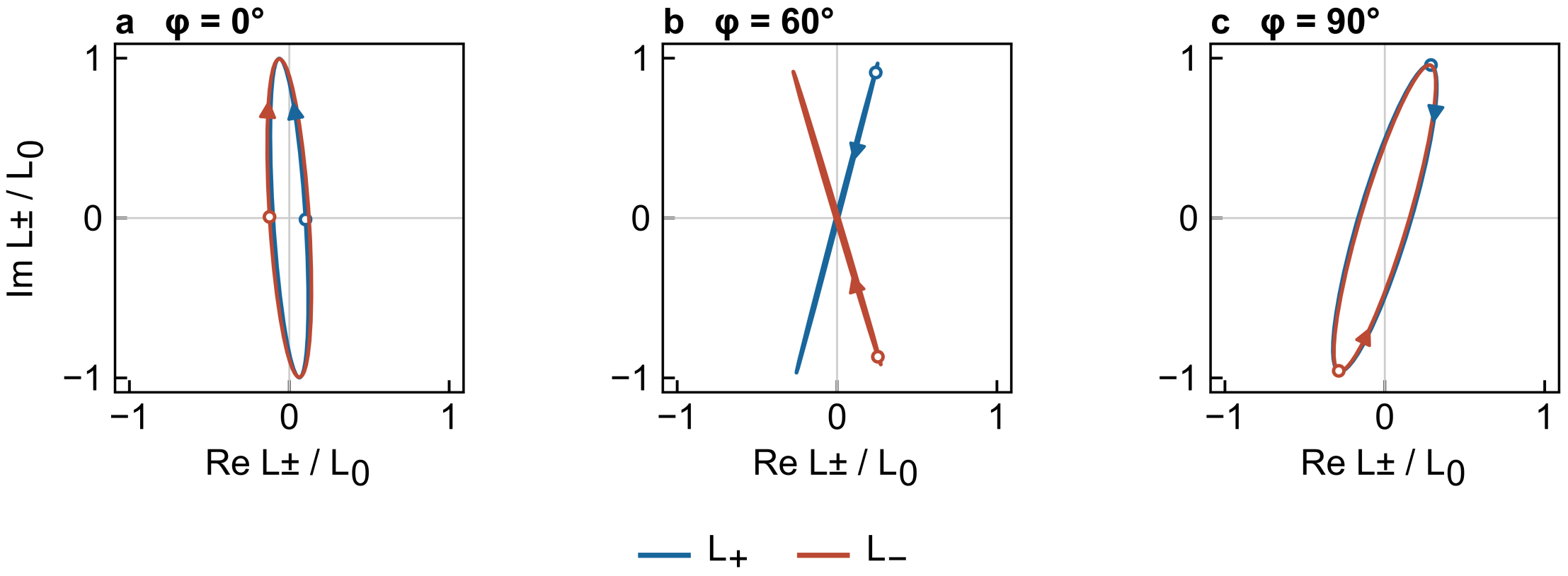

**Fig. S9.** Complex-plane trajectories of the first-order circular-polarization responses of the effective field. Panels (a–c) correspond to twist angles of 0°, 60°, and 90°. Open circles mark $\beta = 0$, and arrows indicate the direction of increasing $\beta$. Within each configuration, both components use the same normalization scale $L_0$. They are plotted with equal real and imaginary axis scales.

For the first-order tangential field, $Z/r^2 = L_+L_-^*$. Denoting by $Z(\cdot)$ the complex Stokes quantity evaluated for a tangential vector $\mathbf{e}$, expanding the product of the two circular components in double azimuth angles yields

$$
\begin{gathered}
Z/r^2 = z_0 + z_c \cos 2\beta + z_s \sin 2\beta + O(r^2), \\
z_0 = \frac{Z(\mathbf{A}_x)+Z(\mathbf{A}_y)}{2}, \quad z_c = \frac{Z(\mathbf{A}_x)-Z(\mathbf{A}_y)}{2}, \quad z_s = \frac{Z(\mathbf{A}_x+\mathbf{A}_y)}{2} - z_0.
\end{gathered}
\tag{S4-3}
$$

The center of this ellipse may be displaced from the origin, and the trajectory is traced twice as $\beta$ completes one full revolution; its net phase increment equals the difference between the phase increments of the two circular-component trajectories. Meanwhile, the sum of circular intensities satisfies $|L_+|^2 + |L_-|^2 = 2\|\mathbf{A}\mathbf{n}\|^2$. Because the quadratic form of the real wavevector $\boldsymbol{\kappa}$ with itself retains only the real symmetric part of $\mathbf{A}^\dagger\mathbf{A}$, we obtain

$$
2\gamma = r^2\mathbf{n}^{\mathsf{T}}\mathbf{G}\mathbf{n} + O(r^4), \qquad \mathbf{G} = \gamma_{\mathrm{s}}\mathrm{Re}(\mathbf{A}^\dagger\mathbf{A}) = \frac{\gamma_{\mathrm{s}}}{2}(\mathbf{J}_+^{\mathsf{T}}\mathbf{J}_+ + \mathbf{J}_-^{\mathsf{T}}\mathbf{J}_-). \tag{S4-4}
$$

The weak-leakage direction is the eigenvector of $\mathbf{G}$ associated with its smaller eigenvalue. For each individual circular component, the intensity is a quadratic form of the direction vector on $\mathbf{J}_{\pm}^{\mathsf{T}}\mathbf{J}_{\pm}$, whose minimum-eigenvalue eigenvector gives the wavevector azimuth corresponding to the semi-minor axis of the ellipse. Differentiating $L_{\pm} = a_{\pm}\cos\beta + b_{\pm}\sin\beta$ with respect to $\beta$ gives

$$
\mathrm{Im}\left({L_{\pm}}^*\partial_\beta L_{\pm}\right) = \cos^2\beta\,\mathrm{Im}({a_{\pm}}^*b_{\pm}) - \sin^2\beta\,\mathrm{Im}({b_{\pm}}^*a_{\pm}) = D_{\pm}. \tag{S4-5}
$$

At azimuths where $L_{\pm} \neq 0$, $\partial_\beta \arg L_{\pm} = \frac{D_{\pm}}{|L_{\pm}|^2}$. For any non-degenerate circular-polarization map with singular values $\sigma_{\max} \geq \sigma_{\min} > 0$, the circular-component modulus equals the semi-minor axis length when the wavevector lies along the right singular vector of $\sigma_{\min}$. Using $|D_{\pm}| = \sigma_{\max}\sigma_{\min}$ yields the maximum phase rotation rate of a single component:

$$\max_{\beta}|\partial_{\beta}\arg L_{\pm}| = \frac{|D_{\pm}|}{{\sigma_{\min}}^2} = \frac{\sigma_{\max}}{\sigma_{\min}}. \tag{S4-6}$$

This maximum equals the aspect ratio of the complex-plane ellipse. The sign of each determinant gives the phase rotation sense of the corresponding circular component, while the angular rate of the polarization major axis is half the difference between the two signed phase rotation rates:

$$\frac{\partial\psi}{\partial\beta} = \frac{1}{2}\left(\frac{D_+}{|L_+|^2} - \frac{D_-}{|L_-|^2}\right) + O(r^2). \tag{S4-7}$$

At azimuths dominated by the first-order field, whenever the semi-minor axes of the two ellipses correspond to nearby wavevector directions, the intensity sum in Eq. (S4-4) is suppressed within the same angular sector, while the sign of Eq. (S4-7) depends on the relative rotation rates of the two components at that azimuth.

### *S4.2 Weak-leakage direction and rapid-rotation angular width at 60°*

Because the fitted coefficients are parameterized in $X = \kappa_x/0.1$, $Y = \kappa_y/0.1$, dividing the linear coefficients in $X$ and $Y$ by 0.1 gives the first and second columns of $\mathbf{A}$, respectively. Under the fitted modal phase at 60°,

$$\begin{gathered}
\mathbf{A} = \begin{pmatrix} 42.47476 + 3.65679i & -15.08650 - 2.78255i \\ 151.87640 + 1.13824i & -53.02693 - 1.85162i \end{pmatrix}, \\
\mathbf{G}/\gamma_{\mathrm{s}} = \begin{pmatrix} 24885.21445 & -8706.61710 \\ -8706.61710 & 3050.62851 \end{pmatrix}.
\end{gathered} \tag{S4-8}$$

The eigenvalues of the latter matrix are 3.95116 and 27931.89180, with eigenvectors (0.33029, 0.94388) and (−0.94388, 0.33029). The first-order weak-leakage direction is therefore 70.71°, with a strong-to-weak loss ratio of $7.07 \times 10^3$. Holding $r = 0.01$ and extremizing $\gamma = \gamma_{\mathrm{s}}\|\mathbf{g}\|^2/2$ in the full model gives decay rates of $1.838 \times 10^5$ and $1.401 \times 10^9$ $\mathrm{s}^{-1}$ at 70.59° and 161.11°, respectively, corresponding to a strong-to-weak ratio of $7.62 \times 10^3$.

Combining the two rows of $\mathbf{A}$ according to Eq. (S4-1) gives the circular-component coefficients at 60°:

$$\begin{aligned}
(a_+, b_+) &= (41.33652 + 155.53319i,\ -13.23489 - 55.80947i), \\
(a_-, b_-) &= (43.61300 - 148.21961i,\ -16.93812 + 50.24438i).
\end{aligned} \tag{S4-9}$$

From Eq. (S4-9), the semi-major and semi-minor axes are 170.84 and 1.455 for the positive circular component and 163.34 and 1.955 for the negative component. Both determinants are negative, so both circular components wind clockwise. At their respective weakest azimuths of 70.39° and 71.07°, the ellipse aspect ratios give phase rotation rates of −117.45 and −83.57 rad/rad. Separated by 0.68°, both minima result from near cancellation between $a_{\pm}\cos\beta$ and $b_{\pm}\sin\beta$, with the first-order total-loss minimum at 70.71° lying between them.

At 70.33°, the phase rotation rates of the positive and negative components are −115.77 and −38.65 rad/rad, so the major-axis rotation rate is −38.56 rad/rad; at 71.23°, the two rates become −29.56 and −79.21 rad/rad, and the major-axis rotation rate reverses to +24.83 rad/rad (Fig. S10a,b). To quantify the angular width of this rapid back-and-forth rotation, let $\Phi_{\mathrm{abs}}(\beta) = \int_0^{\beta} |\partial_{\beta'}\psi|\, d\beta'$, extend its half-circle increment periodically with period π, and define

$$W_{1/2} = \min_{\beta_0, w \geq 0}\{w: \Phi_{\mathrm{abs}}(\beta_0 + w) - \Phi_{\mathrm{abs}}(\beta_0) \geq \Phi_{\mathrm{abs}}(\pi)/2\}. \tag{S4-10}$$

For discrete complex fields, $|\arg(Z_{j+1}Z_j^*)|/2$ is accumulated segment by segment and linearly interpolated to locate the shortest interval. At $r = 0.01$, the full model at 60° gives

69.90°–71.12° (width 1.22°), whereas the positive semicircle of the 65-point full-wave loop gives 69.27°–71.60° (width 2.33°). Both intervals contain the full-model weak-leakage direction of 70.59°, with the model showing tighter concentration. As the twist angle increases from 45° to 60°, the model angular width narrows from 26.12° to 1.22°, before broadening to 17.58° at 90° (Fig. S10c,d).

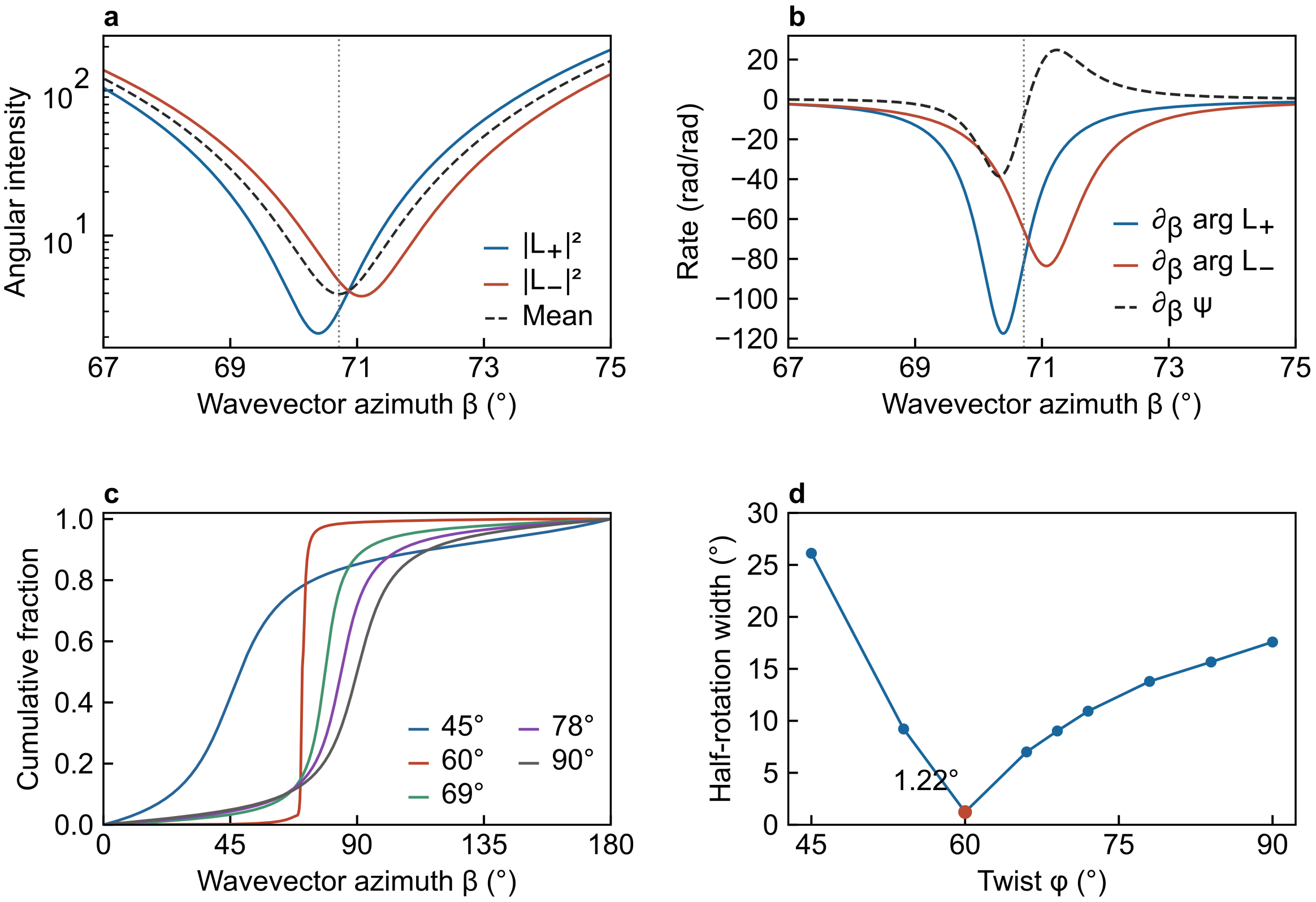

**Fig. S10.** Polarization rotation rates near the weak-leakage direction and half-circle rapid-rotation width. (a,b) Intensities of the two first-order circular components and their mean (a), together with their individual phase rotation rates and combined major-axis rotation rate (b) at 60°. The mean intensity equals the directional loss coefficient divided by $\gamma_{\mathrm{s}}$, and dotted vertical lines mark the weak-leakage direction. (c) Cumulative absolute rotation fraction over the positive semicircle of the $r = 0.01$ loop for five twist angles. (d) Minimum half-rotation width $W_{1/2}$ across nine twist angles; at 60°, the model width is 1.22°, compared with 2.33° from full-wave samples on the same semicircle.

## S5 Normal-incidence single-mode resonance and Jones matrix

### *S5.1 From single-mode decay to driven transmission*

Normal-incidence illumination excites the mode via $\mathbf{b}^{\mathsf{T}}\mathbf{s}_+$. Taking the upper-incidence to lower-transmission block of the steady-state scattering matrix $\mathbf{S}$ yields the transmission Jones matrix:

$$[\gamma - i(\omega - \omega_0)]a = \mathbf{b}^{\mathrm{T}}\mathbf{s}_+, \qquad \mathbf{s}_- = \mathbf{C}\mathbf{s}_+ + \mathbf{d}a \tag{S5-1}$$

$$\mathbf{S} = \mathbf{C} + \frac{\mathbf{d}\mathbf{b}^{\mathrm{T}}}{\gamma - i(\omega - \omega_0)}, \qquad \mathbf{J} = \mathbf{C}_{\mathrm{t}} + \frac{\mathbf{d}_{\downarrow}\mathbf{b}_{\uparrow}^{\mathrm{T}}}{\gamma - i(\omega - \omega_0)} \tag{S5-2}$$

With reciprocally paired power channels and consistent reference planes, the four-port matrix at $\Gamma$ satisfies $\mathbf{S} = \mathbf{S}^{\mathsf{T}}$. Equating the outer products $\mathbf{d}\mathbf{b}^{\mathsf{T}}$ and $\mathbf{b}\mathbf{d}^{\mathsf{T}}$ at the same simple pole implies that nonzero coupling vectors $\mathbf{b}$ and $\mathbf{d}$ are parallel. For a lossless direct background, writing the rate of change of stored energy as net incident power minus internal dissipation $2\gamma_{\mathrm{i}}|a|^2$ and matching purely incident, purely modal, and cross terms yields

$$\mathbf{C}^\dagger \mathbf{C} = I, \qquad \mathbf{d}^\dagger \mathbf{d} = 2\gamma_{\mathrm{r}}, \qquad \mathbf{b}^{\mathrm{T}} = -\mathbf{d}^\dagger \mathbf{C}, \qquad \gamma = \gamma_{\mathrm{r}} + \gamma_{\mathrm{i}}. \tag{S5-3}$$

A unitary background enforces identical norms for the incident and outgoing coupling vectors. One may therefore choose the modal phase such that $\mathbf{b} = \mathbf{d}$, so any nonzero transmission residue is a rank-one outer product of the outgoing and incident coupling vectors.

For a unit incident polarization $\mathbf{e}_{\mathrm{in}}$, minima of the transmitted power $\|\mathbf{J}\mathbf{e}_{\mathrm{in}}\|^2$ satisfy $2\mathrm{Re}[(\mathbf{J}\mathbf{e}_{\mathrm{in}})^\dagger(\partial_\omega \mathbf{J})\mathbf{e}_{\mathrm{in}}] = 0$, so the transmission dip wavelength depends simultaneously on the complex pole, direct background, and incident polarization. Pole $Q$ and time-domain $Q$ follow from Eq. (S1-2) and the time-domain decay rate in Section S2.2; for real-frequency spectra, taking the two crossings $\lambda_-$ and $\lambda_+$ at half prominence above the dip minimum defines the half-prominence apparent $Q$:

$$Q_{\mathrm{hp}} = \frac{\lambda_{\mathrm{dip}}}{\lambda_+ - \lambda_-} \tag{S5-4}$$

At fixed $\theta = 9^\circ$, the most prominent interior dip (prominence $\geq 0.005$) in each simulated transmission spectrum is evaluated via Eq. (S5-4) to obtain the apparent $Q$. As the twist angle increases from 0° to 90°, the $x$-polarized dip redshifts by 46.667 nm, its full width at half prominence narrows from 2.654 to 1.277 nm, and the apparent $Q$ increases from 615.8 to 1316.2. At 108°, the dip-minimum transmittances under $x$- and $y$-polarized incidence are 0.94821 and 0.00646, respectively: the two dip wavelengths remain close while interference between the direct background and resonant field sets the dip depths (Fig. S11 and Table S5).

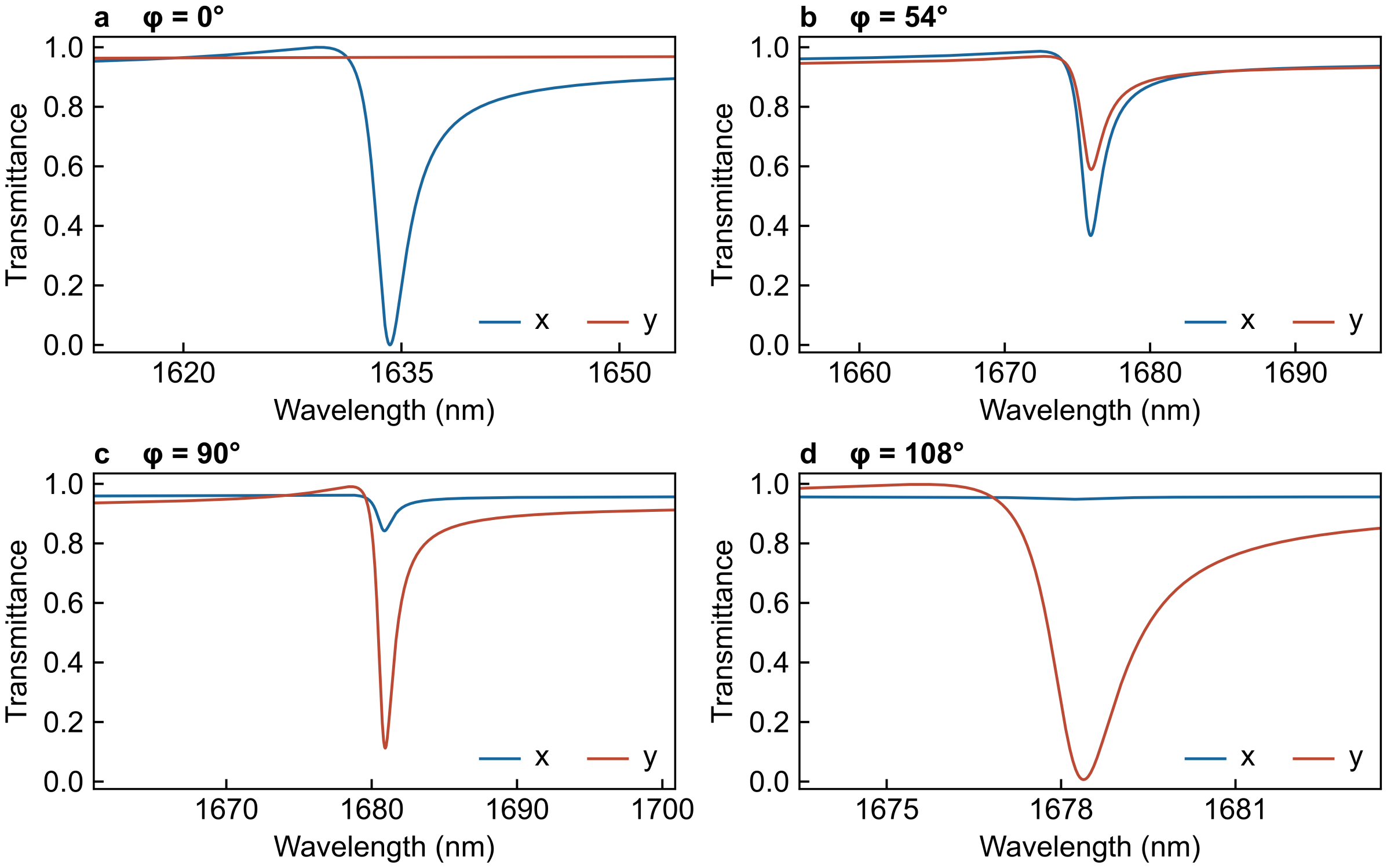

**Fig. S11.** Normal-incidence transmission spectra under two orthogonal linear polarizations. Panels (a–d) correspond to twist angles of 0°, 54°, 90°, and 108° at $\theta = 9^\circ$.

**Table S5.** Representative normal-incidence transmission dips under $x$- and $y$-polarized illumination at $\theta = 9°$. Each cell lists, in order, dip wavelength (nm), dip-minimum transmittance, full width at half prominence (nm), and apparent $Q$. A dash indicates no discernible dip in the corresponding power spectrum.

| $\varphi$ (°) | $x$-polarized input | $y$-polarized input |
| --- | --- | --- |
| 0 | 1634.214, 0.00001, 2.6537, 615.8 | — |
| 54 | 1675.916, 0.36718, 1.8191, 921.3 | 1675.946, 0.58914, 1.8522, 904.9 |
| 63 | 1679.159, 0.51990, 1.6874, 995.1 | 1679.189, 0.43558, 1.7201, 976.2 |
| 90 | 1680.881, 0.84194, 1.2770, 1316.2 | 1680.931, 0.11220, 1.3225, 1271.0 |
| 108 | 1678.200, 0.94821, 1.3653, 1229.1 | 1678.390, 0.00646, 1.3798, 1216.4 |

### *S5.2 Co-frequency complex Jones matrix, pole residues, and polarization conversion*

Pairs of normal-incidence simulations launch unit-amplitude $x$- and $y$-polarized waves from the same source plane with 0° initial phase and identical pulse parameters. Let $\lambda_{\Sigma}$ denote the wavelength of the most prominent interior dip in the summed power spectrum $T_x + T_y$. On the common frequency grid, the zeroth-order tangential outputs of the two runs form the column vectors for inputs $j \in \{x, y\}$, $\mathbf{e}_j = ({E_{0x}}^{(j)}, {E_{0y}}^{(j)})^{\mathrm{T}}$. Interpolating the corresponding power transmittances $T_j$ onto this grid, setting each column's positive real scale factor from off-resonance power ratios, and removing the phase accumulated across the common 6.75 μm air propagation distance gives

$$\alpha_j = \sqrt{\mathrm{median}\left(\frac{T_j}{\|\mathbf{e}_j\|^2}\right)}, \qquad \mathbf{J}(f) = e^{-2\pi \mathrm{i} f(6.75)/c_0}[\alpha_x \mathbf{e}_x \quad \alpha_y \mathbf{e}_y]. \tag{S5-5}$$

Here $f$ is in THz and $c_0 = 299.792458$ μm·THz. Within a local window of half-width at most 4 nm centered on $\lambda_{\Sigma}$ inside the simulated spectral range, let $\lambda_*$ be the sampled wavelength minimizing the Frobenius norm $\|\mathbf{J}\|_{\mathrm{F}}$. With $h = \gamma/(2\pi)$ denoting the ordinary-frequency half-width and $x$ the frequency detuning from the window center divided by the maximum absolute detuning in the window, the four complex spectra share a single pole while their smooth backgrounds are expanded to second order in $x$:

$$J_{ij}(f) = B_{ij,0} + B_{ij,1}x + B_{ij,2}x^2 + \frac{r_{ij}}{(f-f_0)/h+i}. \tag{S5-6}$$

The four complex coefficients of $\mathbf{r}_{\mathrm{J}}$ are fitted independently. Across the 25 dual-input complex spectra, the residue singular-value ratio $\sigma_2(r)/\sigma_1(r)$ ranges from $1.63 \times 10^{-7}$ to $4.29 \times 10^{-7}$, consistent with a rank-one single-mode outer product.

Equation (S5-2) has angular-frequency pole $\tilde{\omega} = \omega_0 - i\gamma$ and ordinary-frequency pole $\tilde{f} = f_0 - ih$. Writing the angular-frequency denominator as $-i(\omega - \tilde{\omega})$ and setting $\mathbf{b} = \mathbf{d}$ under the reciprocal phase convention yields

$$\mathbf{J} = \mathbf{C}_{\mathrm{t}} + \frac{\mathbf{R}_{\omega}}{\omega - \tilde{\omega}} = \mathbf{C}_{\mathrm{t}} + \frac{\mathbf{R}_f}{f - \tilde{f}}, \mathbf{R}_{\omega} = i\mathbf{d}_{\downarrow}{\mathbf{d}_{\uparrow}}^{\mathrm{T}} \tag{S5-7}$$

With ordinary frequency in Hz, $\mathbf{R}_f = \frac{\mathbf{R}_{\omega}}{2\pi}$. Comparison with Eq. (S5-6) gives $\mathbf{R}_f = h\mathbf{r}_{\mathrm{J}}$, where the coefficient matrix $\mathbf{r}_{\mathrm{J}}$ has size 2 × 2 and its product with the input polarization $\mathbf{e}_{\mathrm{in}}$ gives the resonant numerator $\mathbf{r}_{\mathrm{t}}$ in Eq. (S1-4). Defining $\eta_{\uparrow}$ and $\eta_{\downarrow}$ as the fractions of total radiated power entering the upper and lower sides, the power normalization of Eq. (S5-3) gives

$$\eta_{\sigma} = \frac{\|\mathbf{d}_{\sigma}\|^2}{2\gamma_{\mathrm{r}}}, \eta_{\uparrow} + \eta_{\downarrow} = 1, \|\mathbf{R}_f\|_F = \frac{\|\mathbf{d}_{\downarrow}\|\|\mathbf{d}_{\uparrow}\|}{2\pi} = \frac{\gamma_{\mathrm{r}}}{\pi}\sqrt{\eta_{\uparrow}\eta_{\downarrow}} \tag{S5-8}$$

Here $\sigma$ labels the upper or lower side. Absolute calibration takes the upper and lower structure–air interfaces as reference planes, using zeroth-order outgoing fields from independent dipole excitations to obtain $\eta_{\uparrow}$, $\eta_{\downarrow}$, and the unit complex directions on each side, whose outer product $\mathbf{U}_{\mathrm{res}}$ has unit Frobenius norm. Refitting the shared pole of the calibrated complex spectra on these reference planes and projecting the unconstrained residue onto $\mathbf{U}_{\text{res}}$ gives the radiative half-width:

$$\mathbf{U}_{\text{res}} = \hat{\mathbf{d}}_{\downarrow}\hat{\mathbf{d}}_{\uparrow}^{\mathrm{T}}, \mathbf{R}_{f,\text{proj}} = \text{tr}(\mathbf{U}_{\text{res}}^{\dagger}\mathbf{R}_{f,\text{free}})\mathbf{U}_{\text{res}}, \frac{\gamma_{\text{r}}}{2\pi} = \frac{\|\mathbf{R}_{f,\text{proj}}\|_F}{2\sqrt{\eta_{\uparrow}\eta_{\downarrow}}} \tag{S5-9}$$

When frequency is measured in THz, both the fitted residue and the half-width from Eq. (S5-9) are in THz, and multiplying the half-width by $2\pi \times 10^{12}$ converts it to $\gamma_{\text{r}}$ ($\text{s}^{-1}$). Across six twist angles at $\theta = 9°$, the *y*-polarized power fraction of the upper modal field increases in lockstep with the *y*-input dip-depth fraction (Fig. S12a). At 18° and 81°, the single-mode model calibrated from other twist angles reproduces the deep *x*-input and *y*-input dips, respectively (Fig. S12b,c).

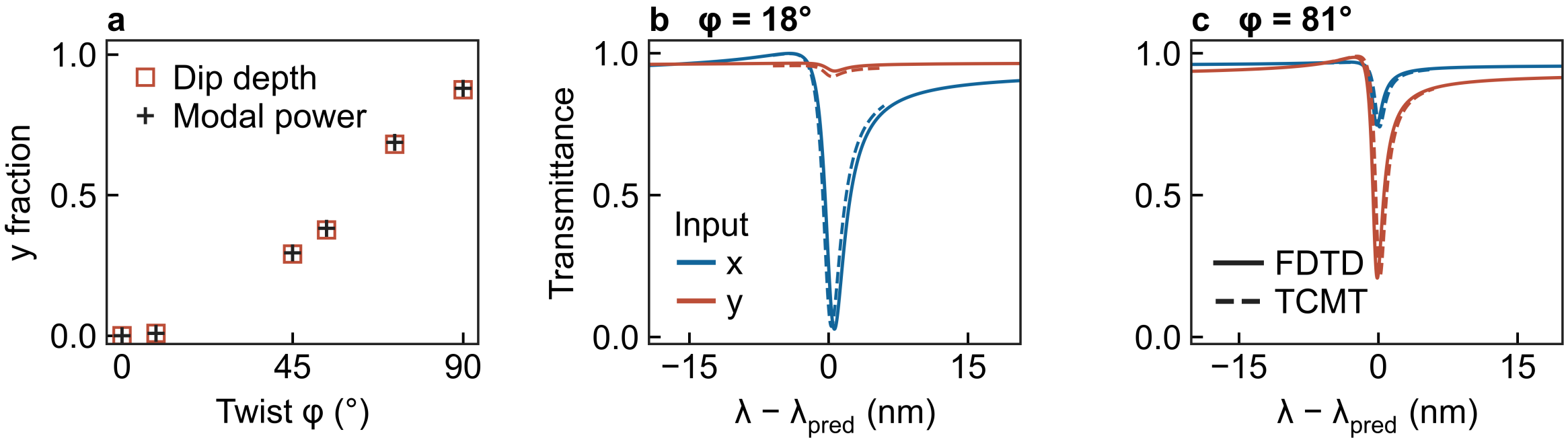

**Fig. S12.** Normal-incidence polarization coupling and single-mode line-shape reconstruction. (a) Upper modal *y*-polarized power fraction ("Modal power") and *y*-input dip-depth fraction ("Dip depth") across six twist angles. (b,c) Full-wave transmission spectra (solid curves, "FDTD") and single-mode reconstructions (dashed curves, "TCMT") at 18° and 81°. Detuning is referenced to each predicted pole wavelength $\lambda_{\text{pred}}$; full-wave windows span 40 nm, and model reconstructions cover approximately ±6 nm around the pole.

The driven transmission matrix contains both background and resonant contributions. At $\lambda_*$, the singular value decomposition is $\mathbf{J} = U\text{diag}(\sigma_1, \sigma_2)V^{\dagger}$ with $\sigma_1 \geq \sigma_2 \geq 0$. The matrix maps a unit input $\mathbf{v}_j$ to $\sigma_j\mathbf{u}_j$. General cross-polarized transmission follows from the coherent superposition of both singular channels, for example

$$T_{x \rightarrow y} = \left|\sigma_1 u_{1y} v_{1x}^* + \sigma_2 u_{2y} v_{2x}^*\right|^2. \tag{S5-10}$$

If the singular states at both ports are linearly polarized with coincident input and output principal axes, one may choose the shared real unit vectors $\mathbf{n} = (\cos\psi, \sin\psi)^{\mathsf{T}}$ and $\mathbf{m} = (-\sin\psi, \cos\psi)^{\mathsf{T}}$. Denoting the output-to-input phase difference along each axis by $\delta_j$, so that $\tau_j = \sigma_j\exp(i\delta_j)$, expanding $\mathbf{J} = \tau_1\mathbf{n}\mathbf{n}^{\mathsf{T}} + \tau_2\mathbf{m}\mathbf{m}^{\mathsf{T}}$ gives $(\tau_1 - \tau_2)\sin\psi\cos\psi$ for both off-diagonal entries, whence

$$T_{x \rightarrow y} = T_{y \rightarrow x} = \frac{\sin^2(2\psi)}{4}[\sigma_1^2 + \sigma_2^2 - 2\sigma_1\sigma_2\cos(\delta_1 - \delta_2)]. \tag{S5-11}$$

When the strong and weak singular values satisfy $\sigma_2 \ll \sigma_1$ and the dominant singular states at both ports are nearly linear with almost collinear major axes, the leading term reduces to $\sigma_1^2 \sin^2(2\psi)/4$. When the strong axis lies near the lattice diagonal, its projections onto $x$ and $y$ become nearly equal and the cross-polarized transmittance increases (Fig. S13).

For the 54° configuration, both column power-calibration factors equal 1.002414 and the common comparison wavelength is 1675.925876 nm. With rows corresponding to output $x, y$ and columns to input $x, y$,

$$\mathbf{J} = \begin{bmatrix} 0.033360 + 0.374346i & -0.037689 - 0.474521i \\ -0.042939 - 0.473395i & 0.048112 + 0.600209i \end{bmatrix}. \tag{S5-12}$$

The squared modulus of the (2, 1) element gives $T_{x \to y} = 0.225947$, and the squared modulus of the (1, 2) element gives $T_{y \to x} = 0.226591$. The eigenvalues of $\mathbf{J}^\dagger \mathbf{J}$ are 0.956351 and $3.9371 \times 10^{-8}$, which give $\sigma_1 = 0.977932$ and $\sigma_2 = 0.0001984$. Taking the dominant input vector $\mathbf{v}_1 = (-0.619640, 0.784846 - 0.007962i)^{\mathsf{T}}$ and evaluating $\mathbf{u}_1 = \mathbf{J}\mathbf{v}_1/\sigma_1$ gives $(-0.055249 - 0.617718i, 0.070707 + 0.781264i)^{\mathsf{T}}$. From the complex Stokes quantities of the two states, the input and output major axes lie at −51.710° and −51.670°, respectively; substituting the output major axis and strong-channel power 0.956351 into the single-axis approximation gives a cross-polarized transmittance of 0.226358.

At 63°, $\lambda_* = 1679.178879$ nm. The two off-diagonal elements of the full-wave matrix are $J_{yx} = -0.046531 - 0.483558\mathrm{i}$ and $J_{xy} = -0.039897 - 0.485270\mathrm{i}$, whose squared moduli of 0.235993 and 0.237079 are the largest among all 26 twist angles in the main text. Here the strong-channel power is 0.955597, the input and output major axes are −42.462° and −42.397°, and substituting the output major axis and strong-channel power into the single-axis approximation gives 0.236932.

Coplanar twisting also rotates the weak input channel: near their respective Γ-point resonances at $\theta = 9°$, the weak-input polarization ellipse major axes for $\varphi = 18°$ and 90° lie at 9.72° (1643.0 nm) and 69.84° (1681.2 nm).

**Table S6.** Absolute cross-polarized transmittances and dominant-singular-value output major-axis angles at the common comparison wavelength $\lambda_*$. Angles are referenced to the $x$ axis modulo 180°.

| $\varphi$ (°) | $\lambda_*$ (nm) | $T_{x \to y}$ | $T_{y \to x}$ | $\psi$ (°) |
| --- | --- | --- | --- | --- |
| 0 | 1634.2088 | $7.03 \times 10^{-8}$ | $7.04 \times 10^{-8}$ | 89.985 |
| 54 | 1675.9259 | 0.225947 | 0.226591 | −51.670 |
| 63 | 1679.1789 | 0.235993 | 0.237079 | −42.397 |
| 90 | 1680.9309 | 0.097596 | 0.098707 | −19.938 |
| 108 | 1678.3750 | 0.006200 | 0.006519 | −4.607 |

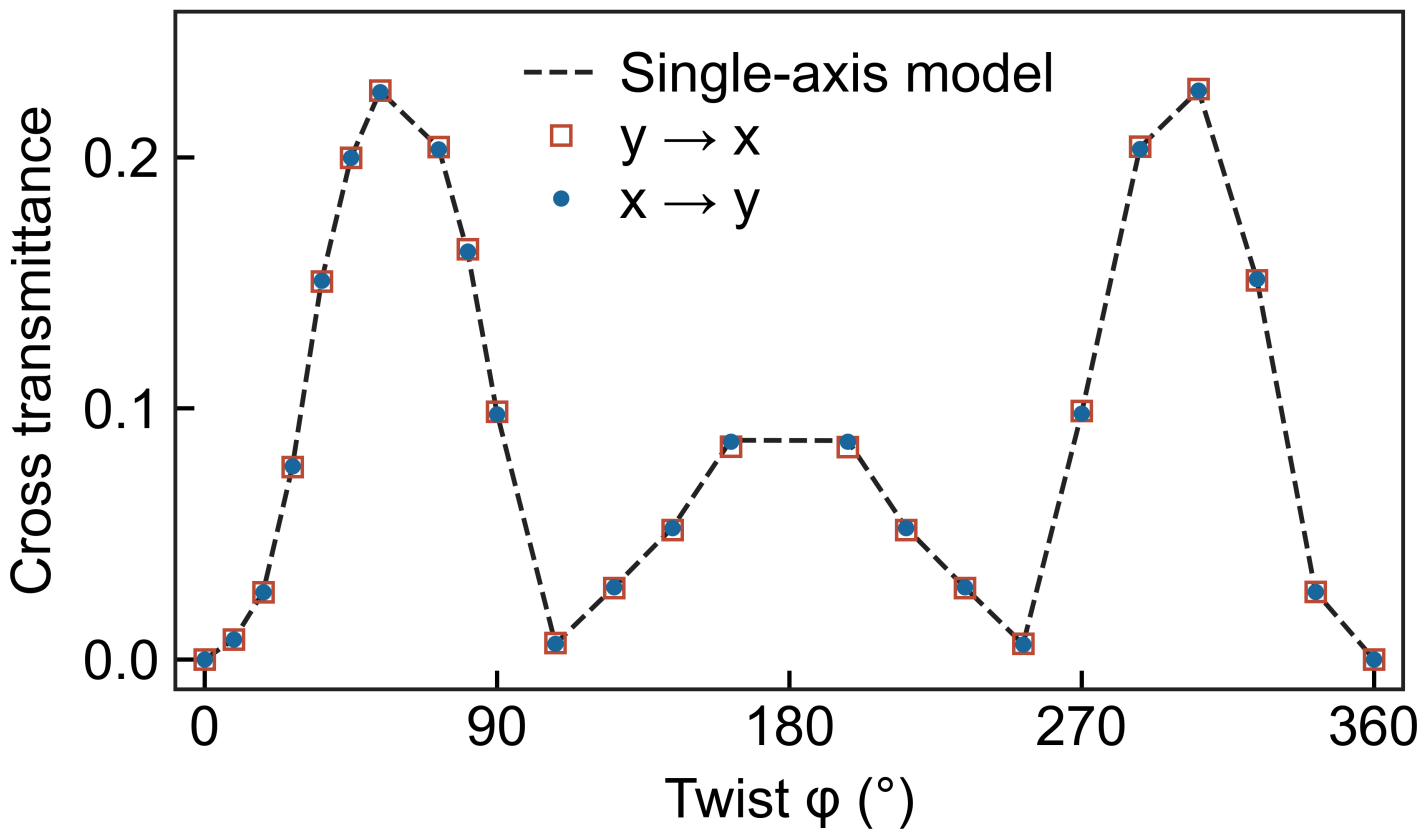

**Fig. S13.** Cross-polarized transmittances across 24 configurations at their respective common comparison wavelengths $\lambda_*$. Symbols denote full-wave results, and the dashed curve is computed from the strong-channel power and output major-axis angle via the single-axis approximation ("Single-axis model").

### *S5.3 Mirror-symmetry-constrained angular-harmonic reconstruction*

Structures at $\varphi$ and $-\varphi$ are mirror images across the mirror-symmetry axis of the outer ring, so the x-polarized dip frequency and the strong-channel power $P_1 = {\sigma_1}^2$ at $\lambda_*$ are even under reflection. To describe spectral width and polarization axis jointly, set $f_x = \frac{c_0}{\lambda_{\mathrm{dip},x}}$, let $Q_{\mathrm{hp},x}$ be its half-prominence apparent quality factor, and let $\rho = \psi + \pi/2$ be the weak-axis azimuth. Unwrapping $2\rho$ continuously across the 16 calibration angles from 0° to 180°, dividing by 2, and fixing the axial representative at 0° forms the real vector

$$H(\varphi) = \sqrt{\frac{f_x(\varphi)}{f_x(0)}\frac{Q_{\mathrm{hp},x}(0)}{Q_{\mathrm{hp},x}(\varphi)}}, \qquad (h_x, h_y)_{\mathrm{obs}} = H(\cos\rho, \sin\rho). \tag{S5-13}$$

Here $H^2$ gives the equivalent linewidth scale relative to the 0° configuration, and the direction of $\mathbf{h}$ gives the weak transmission axis. With this sign convention, $h_x$ is even and $h_y$ is odd under mirror reflection. Expanding the dip frequency, strong-channel power, and $\mathbf{h}$ in angular harmonics and fitting across the same calibration angles by ordinary least squares determines the coefficients in Table S7 ($\varphi$ in radians inside trigonometric functions, *the fitted x-polarized dip frequency* $F$ *in THz, and* $P_1$ *dimensionless*):

$$F(\varphi) = \sum_{n=0}^{4} c_n \cos(n\varphi), \qquad P_1(\varphi) = \sum_{n=0}^{4} d_n \cos(n\varphi). \tag{S5-14}$$

$$h_x(\varphi) = \sum_{n=0}^{3} a_n \cos(n\varphi), \qquad h_y(\varphi) = \sum_{n=1}^{3} b_n \sin(n\varphi). \tag{S5-15}$$

**Table S7.** Angular-harmonic reconstruction coefficients for Fig. 4c–f, calibrated using 16 twist angles from 0° to 180°. Column headers indicate harmonic order.

| Coefficient | Order 0 | Order 1 | Order 2 | Order 3 | Order 4 |
| --- | --- | --- | --- | --- | --- |
| $c_n$ *(THz)* | 180.146898 | 0.103037 | 2.211854 | 0.315569 | 0.580203 |
| $d_n$ | 0.956181 | 0.005527 | 0.002592 | 0.000661 | 0.002111 |
| $a_n$ | 0.308126 | 0.587435 | 0.110643 | −0.022866 | — |
| $b_n$ | — | 0.762595 | −0.165705 | 0.110497 | — |

Let $D_H = {h_x}^2 + {h_y}^2$. The dip wavelength in nm is recovered from $F$ in THz using $c_0 = 299792.458$ nm·THz, and the half-prominence apparent $Q$ from the angular variation of $D_H$, anchored to $Q_{\mathrm{hp},x}(0) = 615.8283$ from the 0° full-wave power spectrum together with the fitted $F(0)$ and $D_H(0)$. Since the strong transmission axis is orthogonal to $\mathbf{h}$, substituting the reconstructed strong-channel power into Eq. (15) of the main text gives

$$\lambda_{\mathrm{mod}} = \frac{c_0}{F}, \quad Q_{\mathrm{hp,mod}} = Q_{\mathrm{hp},x}(0)\frac{F}{F(0)}\frac{D_H(0)}{D_H}, \quad \psi_{\mathrm{mod}} = \arg(h_x + ih_y) - \frac{\pi}{2} \ (\mathrm{mod}\ \pi). \tag{S5-16}$$

$${T_{x\to y}}^{\mathrm{mod}} = {T_{y\to x}}^{\mathrm{mod}} = P_1 \frac{{h_x}^2 {h_y}^2}{{D_H}^2}. \tag{S5-17}$$

# S6 Polarization-selective spatial filtering and joint wavelength–azimuth retrieval

## *S6.1 Angular-spectrum transfer under fixed linear polarization*

Take $\theta = 9°$, $\varphi = 18°$, and $\lambda = 1643.0$ nm. Zeroth-order traveling waves from independent P- and S-polarized excitations are propagated in air to the shared $z = 0$ reference plane. Arranging the incident and transmitted power amplitudes of each run as the columns of $\mathbf{B}_{\mathrm{in}}$ and $\mathbf{B}_{\mathrm{out}}$, respectively, gives the power-basis Jones matrix $\mathbf{J}_{\mathrm{p}} = \mathbf{B}_{\mathrm{out}}{\mathbf{B}_{\mathrm{in}}}^{-1}$. Because both sides of the structure are air, incident and transmitted fields share the same admittance transformation $\mathbf{W}$. For a fixed laboratory linear polarization $\mathbf{e}_{\mathrm{in}}$ and a scalar angular spectrum $F_{\mathrm{in}}(\boldsymbol{\kappa})$, the incident angular spectrum is $\tilde{\mathbf{E}}_{\mathrm{in}}(\boldsymbol{\kappa}) = \mathbf{e}_{\mathrm{in}}F_{\mathrm{in}}(\boldsymbol{\kappa})$. The laboratory-frame angular-spectrum transfer is

$$\mathbf{J}_{\parallel}(\boldsymbol{\kappa}, \lambda) = \mathbf{W}^{-1}\mathbf{J}_{\mathrm{p}}\mathbf{W}, \qquad \tilde{\mathbf{E}}_{\mathrm{out}}(\boldsymbol{\kappa}) = \mathbf{J}_{\parallel}(\boldsymbol{\kappa}, \lambda)\tilde{\mathbf{E}}_{\mathrm{in}}(\boldsymbol{\kappa}). \tag{S6-1}$$

At Γ, the weak and strong singular values of $\mathbf{J}_{\mathrm{p}}$ are 0.021977 and 0.977983. We use fixed linear polarizations at 9.72° and 99.72° along the major axes of the two right singular states for all angular-spectrum components of the E-shaped pattern. We normalize both incident beams to equal total power (Fig. S14).

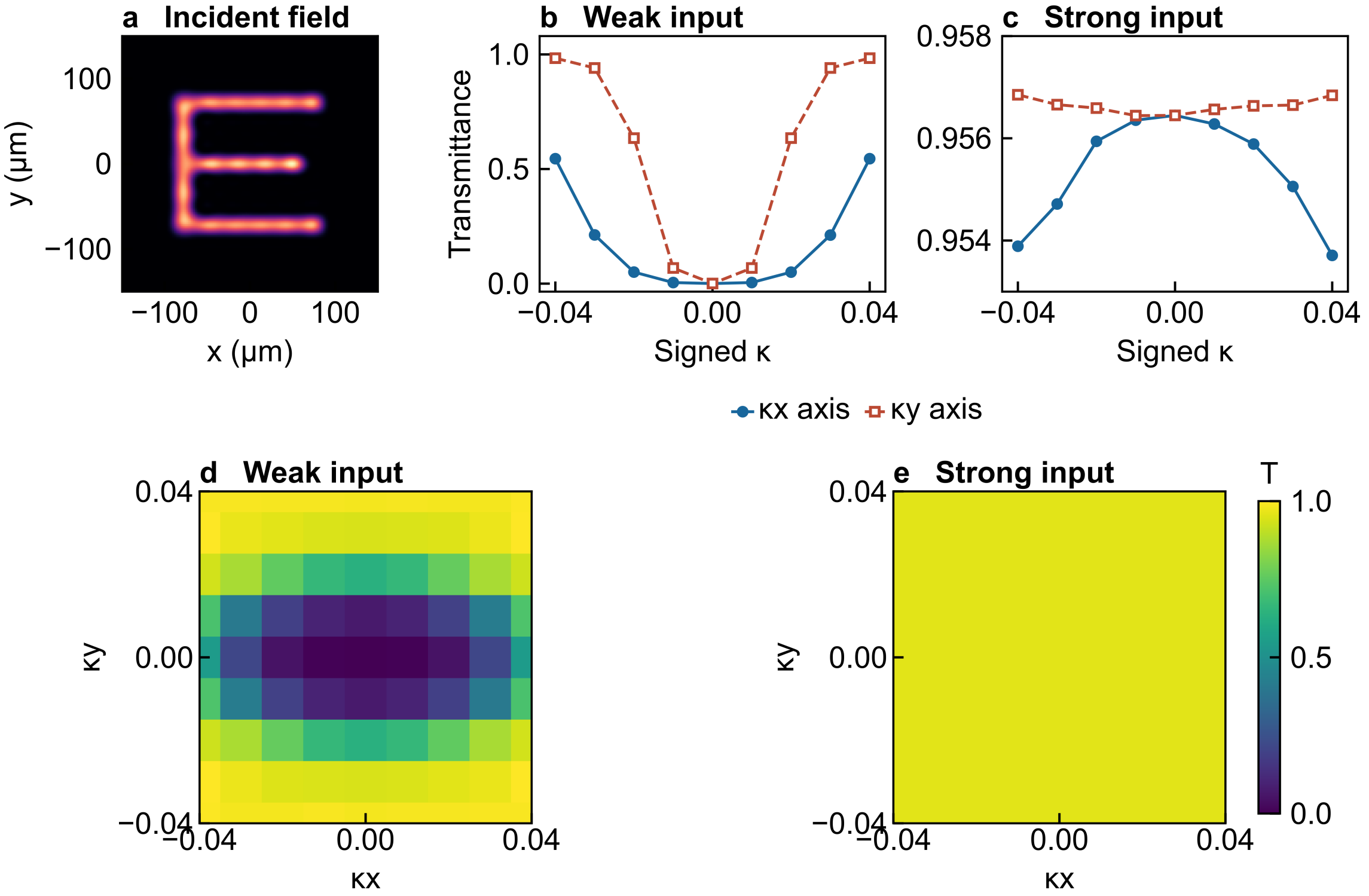

**Fig. S14.** Band-limited incident field and polarization-selective transmission. (a) Intensity of the band-limited E-shaped incident beam. (b,c) Transmittance along the two lattice axes under fixed weak-axis ("Weak input") and strong-axis ("Strong input") linear polarizations, plotted on distinct vertical scales. (d,e) Total transmittance across the $9 \times 9$ full-wave wavevector nodes for weak-axis and strong-axis inputs; each color tile corresponds to one node, and both panels share the same transmittance colorbar.

Within a 528 μm × 528 μm square discretized on $256 \times 256$ points, we define a binary E-shaped amplitude 180 μm wide and 168 μm high, compute its two-dimensional Fourier transform, and retain the angular spectrum within $|\kappa_x|, |\kappa_y| \leq 0.04$. Over this region, each complex element of $\mathbf{J}_{\mathrm{p}}$ is bilinearly interpolated from $9 \times 9$ full-wave nodes spaced by 0.01. Expressing the angular spectrum through Fourier series coefficients gives the tangential complex field on the observation plane $\mathbf{r}_{\parallel}$ as

$$\mathbf{E}_{\mathrm{out}}(\mathbf{r}_{\parallel}) = \sum_{\boldsymbol{\kappa}} \tilde{\mathbf{E}}_{\mathrm{out}}(\boldsymbol{\kappa}) \exp[i(2\pi/p)\boldsymbol{\kappa} \cdot \mathbf{r}_{\parallel}]. \tag{S6-2}$$

The total beam transmittance is obtained from the normal-power sums over the orthogonal plane waves in the angular spectrum. The overlap $\eta$ is obtained from the complex-field inner product between the output and band-limited incident fields over the 528 μm × 528 μm real-space plane:

$$T_{\mathrm{beam}} = \frac{\sum_{\boldsymbol{\kappa}} |F_{\mathrm{in}}|^2 \|\mathbf{J}_{\mathrm{p}} \mathbf{W} \mathbf{e}_{\mathrm{in}}\|^2}{\sum_{\boldsymbol{\kappa}} |F_{\mathrm{in}}|^2 \|\mathbf{W} \mathbf{e}_{\mathrm{in}}\|^2}, \qquad \eta = \frac{|\langle \mathbf{E}_{\mathrm{in}}, \mathbf{E}_{\mathrm{out}} \rangle|^2}{\|\mathbf{E}_{\mathrm{in}}\|^2 \|\mathbf{E}_{\mathrm{out}}\|^2}. \tag{S6-3}$$

Under weak-axis incidence, the $\Gamma$-point transmittance is $4.865 \times 10^{-4}$; at (0, 0.02) and (0.02, 0), it rises to 0.6349 and 0.05015, which accentuates horizontal stroke edges varying along $y$. Under strong-axis incidence, the transmittance at all 81 nodes lies within 0.9537–0.9569. For the same band-limited E-shaped beam, weak and strong inputs give $(T_{\mathrm{beam}}, \eta) =$ (0.28868, 0.51215) and (0.95638, 0.99986), respectively.

### *S6.2 Triangulated calibration surface in four-dimensional observation space*

Fixing $\theta = 6°$, geometric twist angle $\varphi = 63°$, and $|\boldsymbol{\kappa}| = 0.03$ under laboratory $y$-polarized incidence, we target incident azimuths $\beta$ over 180°–270° and wavelengths $\lambda$ over 1678.2–1680.2 nm. From the transmitted tangential field, we compute $s_1, s_2, s_3$ using the normalization in Section S3.1 and divide the summed power of the two zeroth-order output polarizations by the incident power to obtain $T$. We take $(s_1, s_2, s_3, T)$ as an equally weighted dimensionless observation vector.

Five azimuths spaced by 22.5° and 11 wavelengths spaced by 0.2 nm form 40 rectangles across 55 calibration nodes; splitting every rectangle along the same diagonal produces 80 triangular facets in four-dimensional observation space. Denoting the observation vertices and parameter pairs on a facet by $\mathbf{z}_j$ and $(\beta_j, \lambda_j)$, we find for each test observation $\mathbf{z}$ the nearest point on the closed triangle and its barycentric weights, and read out both parameters from the facet with the smallest four-dimensional Euclidean distance:

$$\min_{u_j \ge 0, \sum_j u_j = 1} \left\| \mathbf{z} - \sum_{j=1}^{3} u_j \, \mathbf{z}_j \right\|^2, \qquad (\hat{\beta}, \hat{\lambda}) = \sum_{j=1}^{3} u_j \, (\beta_j, \lambda_j). \tag{S6-4}$$

For the held-out point (191.25°, 1678.4 nm), for instance, the four-dimensional observation is (−0.93552, −0.06588, 0.34707, 0.96921). The vertices of the nearest triangular facet correspond to the parameter pairs (202.5°, 1678.2 nm), (202.5°, 1678.4 nm), and (180°, 1678.4 nm) with barycentric weights 0.024990, 0.539848, and 0.435162, which give 192.70885° and 1678.39500 nm via Eq. (S6-4).

Sampling the same 11 wavelengths at the four midpoints between adjacent calibration azimuths yields 44 held-out test points. Whereas the three normalized Stokes parameters give only the relative amplitude and phase between the two tangential components, total transmittance also retains overall intensity and distinguishes observations with similar polarization states but different transmitted powers. Adding $T$ lowers the mean absolute azimuthal error of joint inversion from 5.01° to 3.47° and the mean absolute wavelength error from 0.01099 to 0.00904 nm (Table S8).

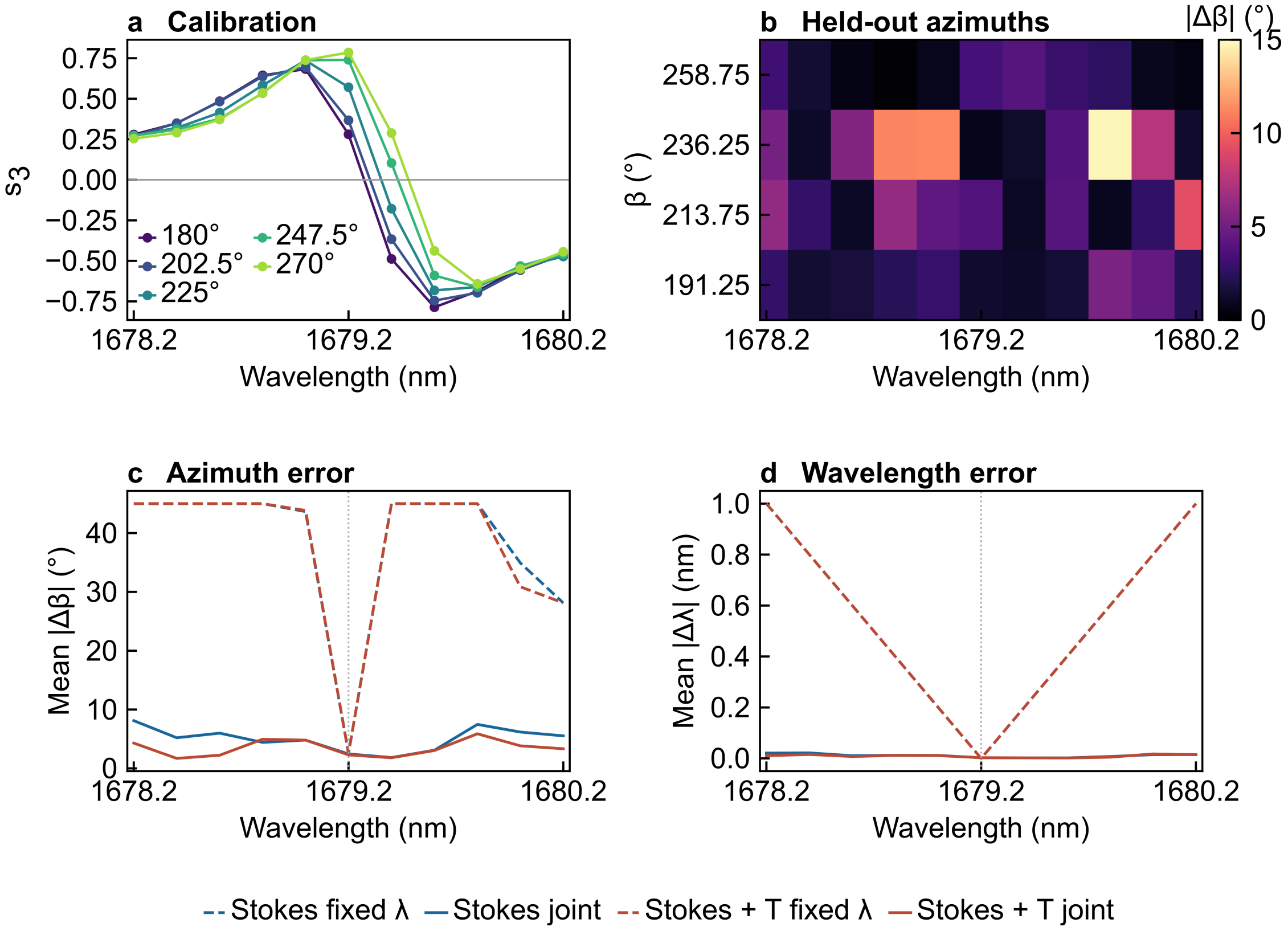

**Fig. S15.** Joint calibration and held-out errors for unequal-arc double rings. (a) Full-wave $s_3$ across five calibration azimuths, each at 11 operating wavelengths. (b) Azimuthal errors across four held-out azimuths at the same 11 wavelengths, with geometric twist angle fixed at 63°. (c,d) Mean absolute azimuthal error and mean absolute wavelength error over the four held-out azimuths at each true wavelength. Solid curves denote joint inversion ("joint") and dashed curves denote the single-wavelength control ("fixed $\lambda$"); colors distinguish results using the three Stokes parameters alone ("Stokes") versus together with transmittance ("Stokes + T").

**Table S8.** Azimuthal and wavelength errors across 44 held-out azimuth test points. The fixed-wavelength baseline estimates azimuth from the 1679.2 nm calibration polyline, taking the difference between 1679.2 nm and the true wavelength as the wavelength error. MAE denotes mean absolute error.

| Calibration and test scheme | Points | Azimuth MAE / max (°) | Wavelength MAE / max (nm) |
| --- | --- | --- | --- |
| Four observables, fixed-wavelength baseline | 44 | 38.22 / 78.75 | 0.54545 / 1.0000 |
| Three Stokes parameters, joint inversion | 44 | 5.01 / 16.60 | 0.01099 / 0.06563 |
| Four observables, joint inversion | 44 | 3.47 / 14.72 | 0.00904 / 0.05199 |